\documentclass[11pt,a4paper]{article}
\usepackage[margin=26mm,top=25mm,bottom=27mm]{geometry}
\usepackage[T1]{fontenc}
\usepackage{lmodern,microtype}
\usepackage{amsmath,amssymb,amsthm,mathtools,booktabs}
\usepackage{tikz}
\usetikzlibrary{arrows.meta,calc,positioning,backgrounds}
\usepackage[font=small,labelfont=bf]{caption}
\usepackage{placeins}
\usepackage{hyperref}
\definecolor{ink}{RGB}{28,47,65}
\definecolor{edgeblue}{RGB}{21,85,133}
\definecolor{teal}{RGB}{0,105,95}
\definecolor{rust}{RGB}{164,68,17}
\definecolor{quiet}{RGB}{77,89,99}
\hypersetup{pdftitle={Mobile constraint logic and token sliding on outerplanar graphs},
  pdfauthor={Amer E. Mouawad and Sebastian Siebertz},hidelinks}
\providecommand{\doi}[1]{\href{https://doi.org/#1}{\nolinkurl{doi:#1}}}
\newtheorem{theorem}{Theorem}
\newtheorem{corollary}[theorem]{Corollary}
\newtheorem{lemma}[theorem]{Lemma}
\newcommand{\TS}{\textnormal{\textsc{Token Sliding}}}
\newcommand{\MCL}{\textnormal{\textsc{Mobile Constraint Logic}}}
\newcommand{\HW}{\textnormal{$H$-\textsc{Word Reachability}}}
\newcommand{\PSPACE}{\ensuremath{\mathsf{PSPACE}}}

\newcommand{\secref}[1]{Section~\ref{sec:#1}}
\newcommand{\figref}[1]{Figure~\ref{fig:#1}}
\newcommand{\lemref}[1]{Lemma~\ref{lem:#1}}
\newcommand{\thmref}[1]{Theorem~\ref{thm:#1}}
\newcommand{\corref}[1]{Corollary~\ref{cor:#1}}
\tikzset{
  vertex/.style={circle,draw=ink,fill=white,inner sep=0pt,minimum size=5pt,line width=.6pt},
  sel/.style={vertex,fill=teal,draw=teal,minimum size=6pt},
  token/.style={vertex,fill=ink,minimum size=6pt},
  agent/.style={circle,draw=rust,inner sep=0pt,minimum size=12pt,line width=1.1pt},
  ordinary/.style={draw=ink,line width=.58pt},
  weighted/.style={draw=edgeblue,line width=1.42pt},
  arr/.style={draw=edgeblue,line width=.8pt,-{Latex[length=2.2mm,width=2mm]}},
  move/.style={draw=quiet,semithick,-{Latex[length=2mm]}},
  lab/.style={font=\small,text=ink},
  tag/.style={font=\small\sffamily,text=quiet}
}
\title{Mobile constraint logic and token sliding\\on outerplanar graphs}
\author{Amer E.~Mouawad\\[3pt]
  {\small American University of Beirut, Lebanon}
  \and
  Sebastian Siebertz\\[3pt]
  {\small University of Bremen, Germany}}
\date{}

\colorlet{sea}{teal}
\colorlet{blue}{edgeblue}
\colorlet{red}{rust}
\definecolor{gold}{HTML}{E78A20}
\definecolor{faint}{HTML}{A9BFCA}
\newcommand{\illustration}[3]{%
  \begin{figure}[!htbp]\centering
  #3\par
  \caption{#2}\label{fig:#1}\end{figure}}

\newcommand{\pairtitles}[2]{\noindent\makebox[.49\linewidth]{\small\bfseries #1}%
  \makebox[.49\linewidth]{\small\bfseries #2}\par\smallskip}

\newcommand{\good}[1]{\textcolor{sea}{\textbf{#1}}}
\newcommand{\bad}[1]{\textcolor{red}{\textbf{#1}}}

\begin{document}
\maketitle
\begin{abstract}
We prove that \TS{} is \PSPACE-complete on outerplanar graphs of
pathwidth at most five. This resolves the open problem of determining
the complexity of \TS{} on graphs of treewidth two. Since reachability
on trees takes linear time, the treewidth threshold for hardness is
two unless $\mathsf P=\PSPACE$. Along the way we introduce \MCL{},
an intermediate problem that we believe to be of independent interest.
In this problem a single agent reverses edges as it walks, paying at
one end and collecting a refund at the other.
\end{abstract}


\section{Introduction}\label{sec:intro}

Place indistinguishable tokens on pairwise nonadjacent vertices
of a graph. A slide moves one token to a neighbouring vertex
while keeping all tokens pairwise nonadjacent. Given two such
placements, \TS{} asks whether slides can transform one into
the other.

How small can the treewidth be and still allow hardness?
On trees Demaine et al.~\cite{trees} decide reachability in
linear time. This covers treewidth at most one. In a forest
check each component separately, since no token can leave it.

Wrochna~\cite{wrochna} proved
\PSPACE-completeness on graphs of bounded bandwidth.
Van der Zanden~\cite{vanderzanden} obtained hardness
even for planar graphs of bounded bandwidth and maximum degree
three. Bounded bandwidth implies bounded treewidth. These results
left open the very next case after forests. Bousquet~\cite{bousquet-hdr}
conjectured a polynomial-time algorithm at treewidth two.

\begin{theorem}\label{thm:main}
\TS{} is \PSPACE-complete on graphs of treewidth at most two,
even on outerplanar graphs.
\end{theorem}

Thus the threshold is two unless $\mathsf P=\PSPACE$. Our graphs
have pathwidth at most five (\corref{five}). They admit an
\emph{outerplane} drawing, with no crossings and every vertex on
the outer face.

\subsection{Moving free space}\label{sec:results}

A four-vertex path holds at most two tokens. If it holds just one,
it has a free place. Moving a token between paths transfers
a free place the other way. We use the location of these
places to represent an agent.

\newcommand{\lockdrawing}[2]{%
 \edef\occupants{#2}
 \coordinate (x) at (-3,0); \coordinate (y) at (3,0);
 \foreach \v/\xx/\yy in {X1/-2/3.15,X2/-3.32/3.65,X3/-4.5/3.32,
  X4/-5.16/2.33,X5/-5.05/1.18,X6/-4.34/.24,
  B1/0/1.48,B2/.49/2.94,B3/.05/4,B4/-1.12/4.23,
  Y1/1.6/3.42,Y2/2.86/3.94,Y3/4.11/3.71,Y4/5/2.75,
  Y5/5.17/1.54,Y6/4.43/.64}
  \coordinate (\v) at (\xx,\yy);
 \draw[ordinary] (x)--(y) (x)--(B1);
 \foreach \i in {1,3,4,6}\draw[quiet!85,thin] (x)--(X\i) (y)--(Y\i);
 \foreach \i in {1,...,4}{
   \ifnum#1=2 \draw[rust,thick] (X1)--(B\i);
   \else \draw[quiet!85,thin] (X1)--(B\i);\fi}
 \draw[edgeblue,line width=1.3pt] (X6)--(X5)--(X4)--(X3)--(X2)--(X1);
 \draw[teal,line width=1.3pt] (B4)--(B3)--(B2)--(B1)--(Y1)--(Y2)--(Y3)--(Y4)--(Y5)--(Y6);
 \ifnum#1=0
   \foreach \v in {X1,X2,X3,X4,X5,X6,B1,B2,B3,B4,Y1,Y2,Y3,Y4,Y5,Y6,x,y}
    \node[vertex,minimum size=4.6pt] at (\v){};
   \foreach \v in \occupants \node[token,minimum size=5.8pt] at (\v){};
 \else
   \tikzset{lockdot/.style={circle,draw=ink,fill=white,inner sep=0pt,
    minimum size=13pt,line width=.55pt,font=\scriptsize}}
   \foreach \s/\n/\col in {X/6/edgeblue,B/4/teal,Y/6/teal}
    \foreach \i in {1,...,\n}\node[lockdot,draw=\col,text=\col] at (\s\i){$\s_{\i}$};
   \foreach \v in {x,y}\node[lockdot] at (\v){$\v$};
   \foreach \s/\i in \occupants {
    \def\lc{teal}\if X\s\def\lc{edgeblue}\fi
    \ifnum#1=2 \if X\s\ifnum\i=1 \def\lc{rust}\fi\fi\fi
    \node[lockdot,draw=\lc,fill=\lc,text=white] at (\s\i){$\s_{\i}$};}
 \fi}
\newcommand{\lockpanel}[4]{%
 \begin{tikzpicture}[x=.655cm,y=.655cm]
 \lockdrawing{#1}{#2}
 \node[lab] at (0,5.17) {\textbf{#3}};
 \node[lab] at (0,-.82) {#4};
 \end{tikzpicture}}
\newcommand{\neutraldots}{X/2,X/5,B/2,B/4,Y/2,Y/5}
\newcommand{\leftdots}{X/2,X/5,B/2,B/4,Y/2,Y/4,Y/6}
\newcommand{\rightdots}{X/2,X/4,X/6,B/2,B/4,Y/2,Y/5}

\begin{figure}[!htbp]
\centering
\begin{tikzpicture}[x=.44cm,y=.44cm]
\foreach \dx/\i/\titletext/\dotslist in {
0/1/{(a) $y$ blocked}/{X2,X5,B2,B4,Y2,Y4,Y6},
12/2/{(b) Both ports clear}/{X2,X5,B2,B4,Y2,Y5},
24/3/{(c) $x$ blocked}/{X2,X4,X6,B2,B4,Y2,Y5}}{
 \begin{scope}[shift={(\dx,0)}]
 \node[lab] at (0,5.35){\titletext};
 \foreach \p/\xx in {x/-3,y/3}{
   \draw[ordinary] (\xx,0)--(\xx,-3.45);
   \foreach \j in {1,...,3}\node[vertex] at (\xx,{-1.15*\j}){};
   \node[lab] at ({1.34*\xx},-.62){$\p$};}
 \lockdrawing{0}{\dotslist}
 \ifnum\i<3 \foreach \j in {1,3}\node[token] at (3,{-1.15*\j}){};\fi
 \ifnum\i>1 \node[token] at (-3,-3.45){};\fi
 \ifnum\i=3 \node[token] at (-3,-1.15){};\fi
 \ifnum\i=1
   \foreach \j in {4,6}\node[token,fill=rust,draw=rust] at (Y\j){};
   \node[font=\scriptsize,inner sep=.5pt,fill=white] at (-.55,2.66){$B_2$};
   \node[font=\scriptsize,inner sep=.5pt,fill=white] at (.48,.8){$B_1$};
 \fi
 \ifnum\i=3 \foreach \j in {4,6}\node[token,fill=rust,draw=rust] at (X\j){};\fi
 \end{scope}}
\end{tikzpicture}
\caption{One move of the agent from $x$ to $y$. Each vertical path includes
its top vertex, called a port. The path counts are $(0,2)$, $(1,2)$
and $(2,0)$. Filled dots are tokens. The orange pair blocks a port.}\label{fig:paths}
\end{figure}
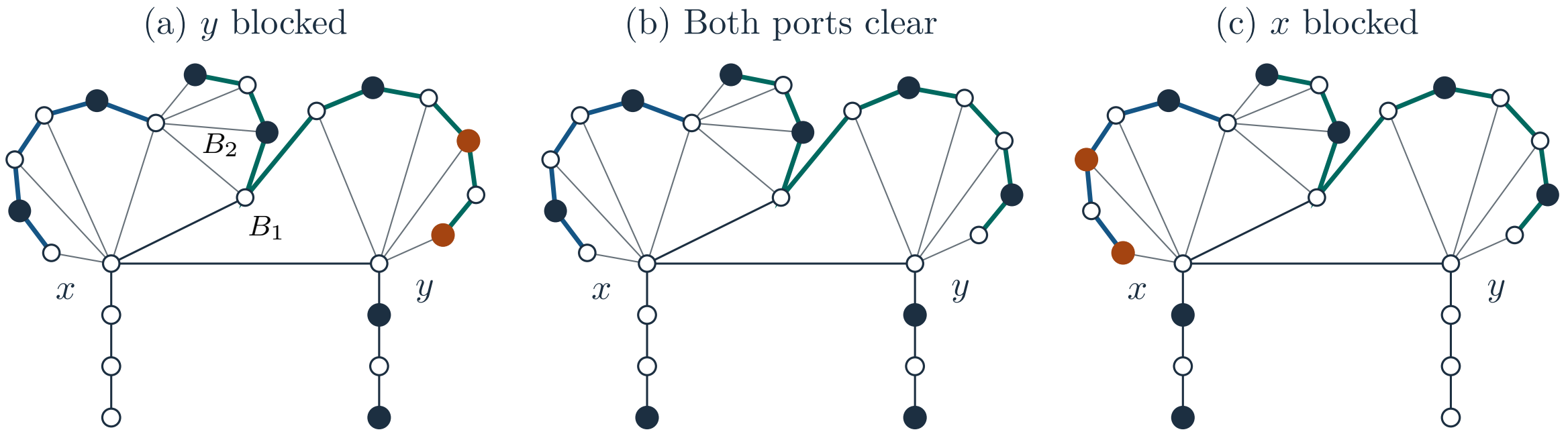

In \figref{paths}(a) the agent is on the left, where there are
two free places. Why can't it simply move right? The two orange
tokens both see $y$. Even sliding one of them onto $y$ would
leave it adjacent to the other. The graph above $xy$ acts as an
\emph{interlock}. Represent its state by an arrow towards the
clear end $x$.

Slide $B_2\to B_1\to x$ and continue to the bottom of the left
path. This spends one free place. The orange tokens still block
$y$, but the vacancy at $B_2$ lets us rearrange the green path
into (b). We spell out these slides in \secref{loading}.

Slide the nearer right token through $y,x$ to the first vertex
below $x$. The last free place moves right. The interlock takes
the last right token and blocks $x$ as in (c), reversing the arrow.

\paragraph{From slides to one move.}
The free places act as a budget. The cost of opening the interlock is the number of free places
its tokens fill. The refund is the number of places freed by
closing it from the other end. Those two numbers can differ.
With costs $3$ and $5$, a budget of $4$ becomes $4-3+5=6$.
A budget of $2$ fails at the very first payment.

We abstract this operation as \MCL{} (MCL). In Hearn and
Demaine's \emph{Nondeterministic Constraint Logic}
(NCL)~\cite{hearn-demaine}, one may reverse any edge provided
the required inflows are preserved. In MCL an agent must stand
at the head of the edge to reverse it. The agent may occupy a
vertex only when every incident arrow points towards it.
It pays the departure cost, crosses the edge, reverses it and
collects the arrival cost. Ordinary edges carry no arrows and
can be traversed for free between available vertices.

\subsection{The two reductions}

We first prove hardness for this single agent. We then show
that arbitrary token slides can do no more than the agent can.
\[
 \HW{}\ \longrightarrow\ \MCL{}\ \longrightarrow\ \TS{} .
\]

\paragraph{How can a walk check a word?}
In Wrochna's \HW{} problem~\cite{wrochna}, consecutive letters
must follow arcs of a fixed digraph $H$. A move changes one letter.
If we let the agent rewrite a word and check the result afterwards,
what prevents it from changing several letters?

Before changing $121$ to $101$, the agent records $1\square1$
in a second row. It checks the old word against this partial
copy on the way forward and the new word against the same copy on
the way back. The unchanged positions are forced by the two
checks. The blank is the one position at which the words may differ.

A word is a path through successive copies of the alphabet.
Switches in one row select its arcs. Switches in the other mark
the vertices to be preserved. A crossing must verify that the
selected arcs join end to end. The difficulty is that a payment
can test only a lower bound. We charge more for earlier steps,
so every arc that starts too early incurs an extra charge that
no later arc can cancel. A second difficulty is that the agent
might edit a switch instead of reading it. We make the same
writing move affordable at an end and a dead end during a check.

\begin{theorem}\label{thm:mcl}
MCL is \PSPACE-complete on outerplanar graphs of bandwidth at
most six, even with unary costs and budgets and with the weighted
edges forming vertex-disjoint paths on the outer face of an
outerplane drawing.
\end{theorem}

\paragraph{How do many tokens simulate one agent?}
An interlock has two paths. Extra tokens on one path block a
port. To transfer a token between the paths we must empty a
whole stretch of one of them. We choose its length so that the
arrow cannot change before the interlock has released its load.

The free places may now be scattered across the graph. To find
the agent, add the same amount $A$ to every budget and every cost.
This preserves the test $Q\ge c$. Choose $A$ larger than any
possible budget. Opening an interlock then requires a strict
majority of the free places. Following that majority one slide
at a time recovers a single legal walk.

\begin{theorem}\label{thm:sim}
MCL with unary costs and budgets on outerplane graphs whose
weighted edges lie on the outer face reduces in polynomial time
to \TS{} on outerplanar graphs.
\end{theorem}

Together the two theorems give the hardness in \thmref{main}.
The reductions can be read independently. After the rules in
\secref{model}, readers interested in the simulation can go
directly to \secref{simulation}. Only the pathwidth refinement
uses the layout of the first reduction.

\subsection{Width bounds}

A \emph{tree decomposition} assigns a bag of vertices to each node of a tree.
Every edge must have both ends in a common bag, and the nodes whose bags contain a given vertex must form a nonempty connected subtree.
The width is the largest bag size minus one.
Minimizing over all such trees gives the \emph{treewidth}.
Restricting the tree to a path gives the \emph{pathwidth}.

To see why outerplanar graphs have treewidth at most two, triangulate each biconnected block with at least three vertices.
Use the triangles as bags (\figref{width}), joining two bags when their triangles share a diagonal.
These adjacencies form a tree, since each diagonal splits the polygon in two.
The triangles at any vertex occur consecutively around it and hence form a connected subtree.
Use a two-vertex bag for each bridge and a singleton for each isolated vertex.
Join the block decompositions at bags containing the shared cut vertex, then connect the trees of distinct components arbitrarily.

The \emph{bandwidth} is the least~$b$ for which a linear ordering places the ends of each edge at distance at most~$b$.
Sliding a window of $b+1$ vertices along this ordering gives a path decomposition of width at most~$b$.
Thus
\[
 \text{treewidth}\ \le\ \text{pathwidth}\ \le\ \text{bandwidth}.
\]

The bound of six in \thmref{mcl} concerns the graph on which the
agent walks. Subdividing its weighted edges lets us restrict the
costs to one and two while keeping pathwidth at most four
(\corref{small}). For \TS{} we use the original graph.
Adding the interlocks creates vertices of unbounded degree and
hence loses the bandwidth bound. We can, however, process the
interlocks one at a time in a path decomposition with at most
six vertices per bag (\corref{five}).

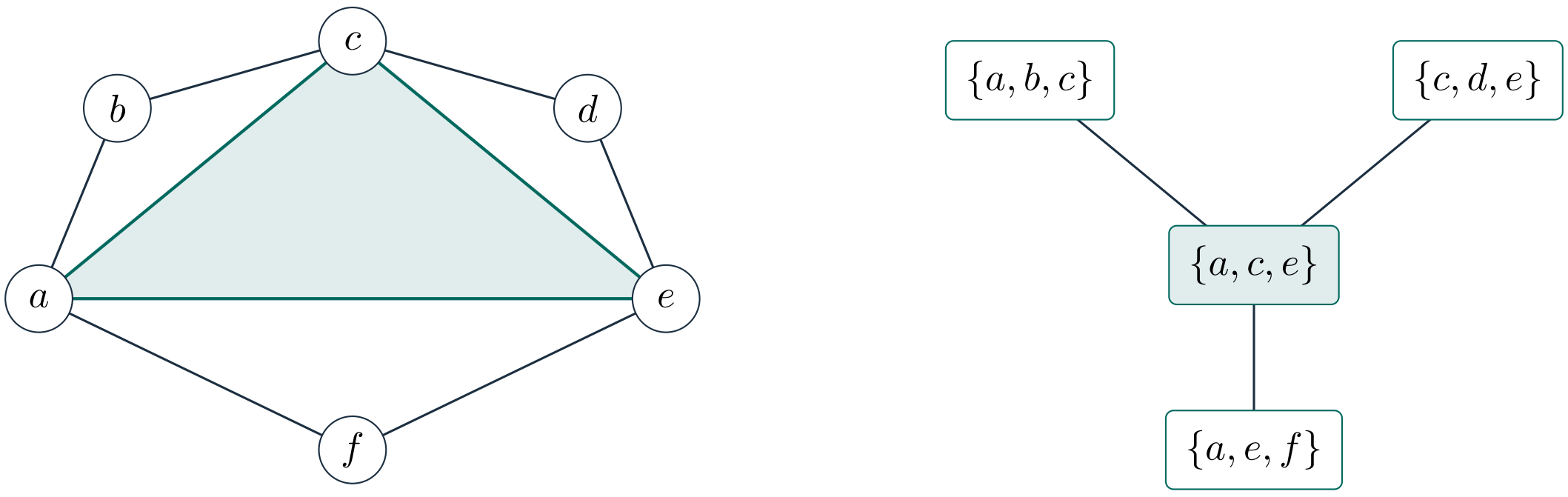
\illustration{width}{A triangulated outerplane graph and a tree
decomposition of width two. The shaded triangle corresponds to
the central bag. The bags containing $a$ form a connected subtree.}{
\begin{tikzpicture}[font=\small]
\foreach \v/\xx/\yy in {a/0/0,b/.7/1.7,c/2.8/2.3,d/4.9/1.7,e/5.6/0,f/2.8/-1.35}
  \coordinate (\v) at (\xx,\yy);
\fill[teal!12](a)--(c)--(e)--cycle;
\draw[ordinary](a)--(b)--(c)--(d)--(e)--(f)--cycle;
\draw[teal,thick](a)--(c)--(e)--cycle;
\foreach \v in {a,b,c,d,e,f}
  \node[circle,fill=white,draw=ink,inner sep=1pt,minimum size=6mm] at (\v){$\v$};
\begin{scope}[xshift=10.85cm]
\foreach \v/\xx/\yy in {m/0/.3,l/-2/1.95,r/2/1.95,s/0/-1.35}
 \coordinate (\v) at (\xx,\yy);
\draw[ordinary](l)--(m)--(r) (m)--(s);
\foreach \v/\bag/\col in {l/{a,b,c}/white,r/{c,d,e}/white,m/{a,c,e}/teal!12,s/{a,e,f}/white}
 \node[draw=teal,rounded corners=2pt,fill=\col,inner sep=5pt] at (\v){$\{\bag\}$};
\end{scope}
\end{tikzpicture}}

\paragraph{Which bounds are used where?}
The bandwidth ordering bounds the distance between the ends of
each edge of the agent's graph. It need not survive substitution
of a large graph for an edge. In the last reduction we instead
control how many vertices we must remember while passing through
one interlock. This is why we give the bags explicitly in
\secref{small} and \secref{five}.

\subsection{Related work}

Hearn and Demaine~\cite{hearn-demaine} used nondeterministic constraint logic to prove hardness of deciding whether some sequence of slides moves a specified token.

\paragraph{Token jumping.}
In \emph{token jumping}, introduced by Kami{\'n}ski, Medvedev and
Milani{\v c}~\cite{KMM}, a token may jump to any unoccupied vertex
provided the resulting placement is independent.
Wrochna~\cite[Proposition~5 of the preprint]{wrochna} proved
\PSPACE-completeness on graphs of bounded bandwidth even when both
independent sets are maximum. In this case every jump is a slide.
Indeed, if the new vertex were nonadjacent to the removed vertex,
we could add it to the original set to obtain a larger independent set.

\paragraph{Width thresholds.}
Bousquet~\cite{bousquet-hdr} asked for explicit upper
bounds on bandwidth, pathwidth and treewidth sufficient for
\PSPACE-completeness of token sliding and token jumping.
Bousquet, Deschamps, Mary, Mouawad and Pierron~\cite{tape} also highlighted this question.
Abbas, Hamieh, Mouawad and Slim~\cite{abbas-width4} proved NP-hardness for both sliding and jumping at treewidth four.

\paragraph{The treewidth-two question.}
A natural first step beyond trees was to study cactus graphs.
In 2016 Hoang and Uehara~\cite{cactus} proposed a polynomial-time
algorithm for this class. Francis and Prabhakaran later found a
counterexample to Lemma~6 of that paper, as documented by
Hoang~\cite{cactus-note}. To our knowledge, the complexity of
\TS{} on cactus graphs remains open~\cite{blockgraphs}.
In his 2018 thesis,
Hoang~\cite{hoang} suggested studying series-parallel
graphs.
In 2022 Bartier, Bousquet and Mouawad~\cite{galactic} asked whether \TS{} admits a polynomial-time algorithm on outerplanar graphs and on triangulated outerplanar graphs. 
Unless $\mathsf P=\PSPACE$, \thmref{main} answers the outerplanar question negatively and refutes the sliding part of the  conjecture.
The triangulated case remains open.

\paragraph{Algorithms.} Francis and Prabhakaran~\cite{blockgraphs} extended polynomial-time solvability from trees to block graphs.
On planar graphs, Bartier, Bousquet and Mouawad~\cite[Theorem~1.2 of the conference version]{galactic} gave a fixed-parameter algorithm in the number of tokens.
Here that number is part of the input.
For general surveys about the reconfiguration framework see~\cite{survey-param,ito-reconf,survey-nishimura,survey-heuvel}.

\section{Mobile constraint logic}\label{sec:model}

\subsection{Moves and configurations}

Let $G=(V,E)$ be a finite simple graph. The edges in a set $\mathcal{E}\subseteq E$ are \emph{weighted}. Each $e=xy\in \mathcal{E}$ has a positive integer cost at each end, denoted by $c(e,x)$ and $c(e,y)$. The remaining edges are \emph{ordinary} and stay undirected.

An orientation $\sigma$ assigns an arrow to each weighted edge. A vertex is \emph{available} if every incident weighted edge points towards it. A configuration $(\sigma,x,Q)$ places an agent at an available vertex $x$ with a nonnegative integer budget $Q$. The rules for moving from $x$ to a neighbour $y$ depend on their edge.
\begin{itemize}
\item On an \emph{ordinary edge} $xy$, the agent may move if $y$ is available. The orientation and budget stay unchanged.
\item On a \emph{weighted edge} $e=xy$, the arrow necessarily points from $y$ to $x$. The move is legal if and only if $Q\ge c(e,x)$ and every other weighted edge at $y$ points towards $y$. The agent pays $c(e,x)$, reverses $e$, moves to $y$ and recovers $c(e,y)$. Its new budget is
\begin{equation}\label{eq:pay}
 Q'=Q-c(e,x)+c(e,y).
\end{equation}
\end{itemize}
Both moves are reversible. In particular, $Q^\prime\ge c(e,y)$ after a weighted move. In MCL we ask whether a given start configuration can reach a given target configuration.

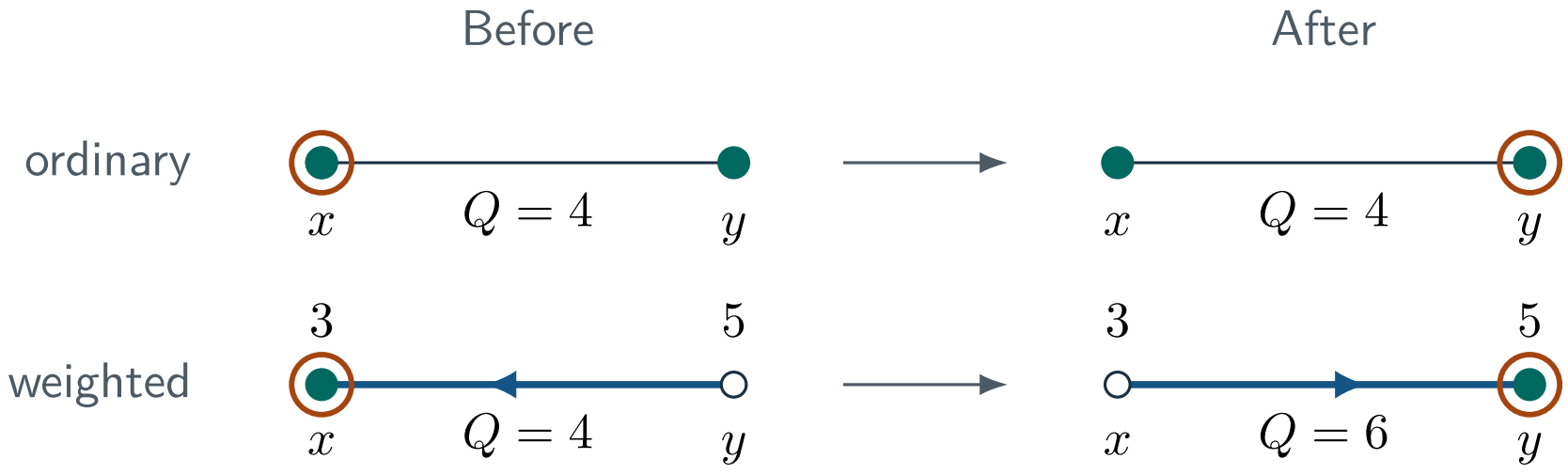
\begin{figure}[!htbp]
\centering
\begin{tikzpicture}[font=\small,label distance=3pt]
\foreach \X/\what in {0/Before,5.6/After}{
 \node[tag] at (\X+1.45,.95) {\what};
 \draw[ordinary] (\X,0)--(\X+2.9,0);
 \draw[weighted] (\X,-1.56)--(\X+2.9,-1.56);
 \foreach \d/\lab/\cost in {0/x/3,2.9/y/5}{
  \node[sel,label=below:$\lab$] at (\X+\d,0){};
  \node[vertex,label=below:$\lab$,label=above:$\cost$] at (\X+\d,-1.56){};
 }}
\foreach \X/\Y in {0/0,8.5/0,0/-1.56,8.5/-1.56}{
  \node[sel] at (\X,\Y){}; \node[agent] at (\X,\Y){};}
\draw[arr] (2.05,-1.56)--(1.15,-1.56);
\draw[arr] (6.45,-1.56)--(7.35,-1.56);
\foreach \Y in {0,-1.56}{\draw[move] (3.67,\Y)--(4.83,\Y);}
\node[anchor=east,tag] at (-.78,0){ordinary};
\node[anchor=east,tag] at (-.78,-1.56){weighted};
\foreach \X/\Y/\Q in {1.45/0/4,7.05/0/4,1.45/-1.56/4,7.05/-1.56/6}
 \node[below=2pt] at (\X,\Y) {$Q=\Q$};
\end{tikzpicture}
\caption{The ring marks the agent and filled vertices are available. In both moves the agent travels from $x$ to $y$. On the weighted edge it moves against the arrow and reverses it. The budget becomes $4-3+5=6$.}\label{fig:rules}
\end{figure}

The refund in \figref{rules} comes too late to help pay the $3$.
Affordability alone does not suffice either. The other arrows at
the destination must allow the agent to enter (\figref{availability}). As in motion planning
through stateful gadgets~\cite{gadgets,gadgets-general}, changing a
local state requires the agent's presence. The budget lets that
change affect a distant move.

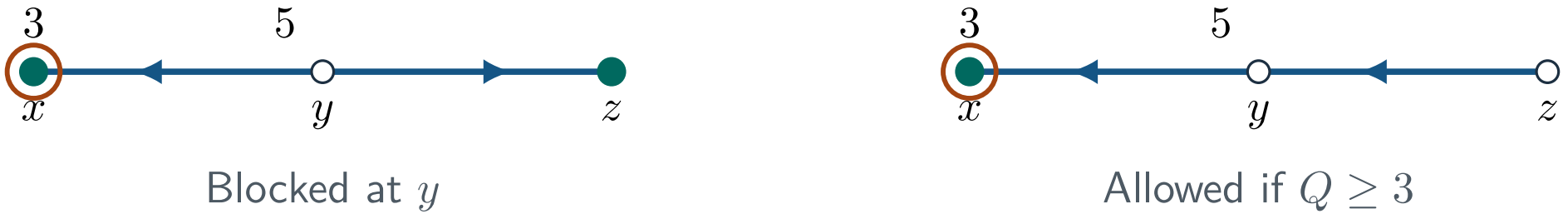
\illustration{availability}{The first reversal is impossible even
with ample budget. After reversing $xy$, the arrow on $yz$ would
still point away from $y$. In the second graph this obstruction
is gone.}{
\begin{tikzpicture}[font=\small]
\foreach \dx/\i/\t in {0/0/{Blocked at $y$},7.45/1/{Allowed if $Q\ge3$}}{
 \begin{scope}[shift={(\dx,0)}]
 \draw[weighted](0,0)--(4.6,0);
 \draw[arr](1.5,0)--(.8,0);
 \ifnum\i=0 \draw[arr](3.1,0)--(3.8,0);
 \else \draw[arr](3.8,0)--(3.1,0);\fi
 \foreach \a/\v in {0/x,2.3/y,4.6/z}\node[vertex,label=below:$\v$]at(\a,0){};
 \node[sel]at(0,0){};\node[agent]at(0,0){};
 \ifnum\i=0 \node[sel]at(4.6,0){};\fi
 \node[above=4pt]at(0,0){$3$};\node[above=4pt]at(2,0){$5$};
 \node[tag]at(2.3,-.95){\t};
 \end{scope}}
\end{tikzpicture}}

\subsection{Weighted paths and budgets}\label{sec:potential}

Orient a weighted path towards one vertex. If the path is a
component of the weighted edges, this is its only available
vertex. A weighted step carries this vertex along with the
agent. On leaving by an ordinary edge, the agent leaves the
path pointing to its last position (\figref{remember}).

\newcommand{\wed}[2]{%
 \draw[weighted] (#1)--(#2);
 \draw[arr] ($(#1)!.23!(#2)$)--($(#1)!.65!(#2)$);}
\begin{figure}[!htbp]
\centering
\begin{tikzpicture}[font=\small]
\foreach \dx/\stage/\heading in {0/0/{Start at $a$},5.2/1/{Reverse $ba$},10.4/2/{Leave at $b$}}{
 \begin{scope}[xshift=\dx cm]
 \coordinate (a) at (0,0); \coordinate (b) at (1.95,0);
 \coordinate (c) at (3.9,0); \coordinate (d) at (1.95,-1.12);
 \draw[ordinary] (b)--(d);
 \ifnum\stage=0 \wed{b}{a}\else\wed{a}{b}\fi \wed{c}{b}
 \foreach \v in {a,b,c}{\node[vertex,label=above:{$\v$}] at (\v) {};}
 \node[sel] at (d){};\node[right=6pt] at (d){$d$};
 \ifnum\stage=0 \node[sel] at (a){};\node[agent] at (a){};
 \else \node[sel] at (b){};
 \ifnum\stage=1 \node[agent] at (b){};\else \node[agent] at (d){};\fi\fi
 \node[tag] at (1.95,1.07){\heading};
 \end{scope}}
\end{tikzpicture}
\caption{The weighted path $abc$ stores the position of its filled
dot. The ordinary step to $d$ moves only the ring. The next time
the agent approaches along $db$, it can tell that $b$ is available.}
\label{fig:remember}
\end{figure}
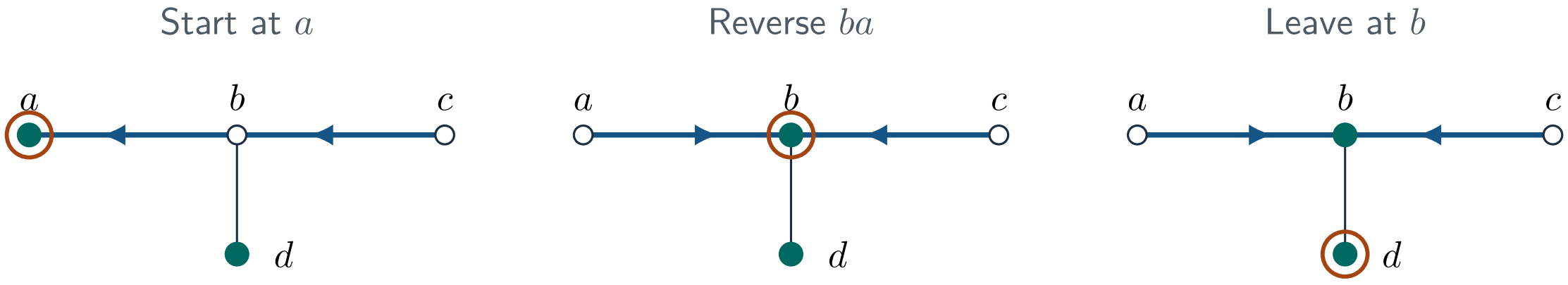

\paragraph{A conserved quantity.}
The difference between the larger cost and the cost at the
arrowhead drops by two in \figref{rules}, exactly offsetting the
gain in budget. For each weighted edge $e$ with current head $h_e$, put
\[
 m_e=\max_{v\in e}c(e,v),\qquad d_e=m_e-c(e,h_e).
\]
A reversal changes $Q$ and $d_e$ by opposite amounts and leaves
every other $d_f$ fixed. Ordinary moves change none of them. Hence
\begin{equation}\label{eq:conservation}
 C=Q+\sum_{e\in \mathcal{E}}d_e
\end{equation}
is constant. Restoring the arrows always restores the budget.

\illustration{balance}{One budget shared by two weighted edges.
The ordinary step from $y$ to $z$ leaves the arrows in place.
The second reversal costs two and returns one.}{
\begin{tikzpicture}[x=1.35cm,y=1cm,font=\small]
\foreach \i/\ag/\q/\d/\e in {0/0/4/2/0,1/1/6/0/0,2/2/6/0/0,3/3/5/0/1}{
 \begin{scope}[shift={(0,-1.18*\i)}]
 \draw[ordinary](1,0)--(2,0);
 \ifnum\i=0 \wed{1,0}{0,0}\else \wed{0,0}{1,0}\fi
 \ifnum\i=3 \wed{2,0}{3,0}\else \wed{3,0}{2,0}\fi
 \foreach \v in {0,...,3}\node[vertex]at(\v,0){};
 \ifnum\i=0 \node[sel]at(0,0){};\else\node[sel]at(1,0){};\fi
 \ifnum\i=3 \node[sel]at(3,0){};\else\node[sel]at(2,0){};\fi
 \node[agent] at (\ag,0){};
 \node at(5,0){$\q$};\node at(6.4,0){$\d$};\node at(7.8,0){$\e$};\node[teal]at(9.3,0){$6$};
 \end{scope}}
\foreach \x/\l in {0/{x:3},1/{y:5},2/{z:2},3/{w:1},5/Q,6.4/d_{xy},7.8/d_{zw},9.3/C}
 \node at(\x,.62){$\l$};
\end{tikzpicture}}
The labels above the four vertices give the costs on their
respective weighted edges. In the first row of \figref{balance}
the edge $xy$ has $d_{xy}=5-3=2$. On reversing it the budget
rises by two and $d_{xy}$ falls to zero. At the last step
$d_{zw}$ increases to one, so the budget falls to five.
In particular $C$ bounds every budget along the walk.

Once the start is fixed,~\eqref{eq:conservation} gives a unique
budget for each orientation. A shortest walk visits at most
$|V|2^{|\mathcal{E}|}$ configurations. Storing one configuration and a
counter up to this bound takes polynomial space even for binary
costs. Nondeterministic search and Savitch's theorem~\cite{savitch}
give membership in \PSPACE.

The two reductions use different consequences of these observations.
In \secref{zigzag} we store a bit on a weighted path. When the
agent leaves by an ordinary edge, the dot stays at the last
vertex visited on the path. In \secref{simulation} we use $C$
to bound the space needed to represent a budget.

\begingroup
\tikzset{
 point/.style={circle,draw=quiet,fill=white,inner sep=0pt,minimum size=7mm,font=\normalsize},
 on/.style={point,draw=sea,line width=1.2pt,text=white,fill=sea},
 flaw/.style={point,draw=red,line width=1.2pt,text=white,fill=red},
 arr/.style={draw=faint,line width=.85pt,-{Latex[length=2.1mm,width=1.65mm]}},
 yes/.style={draw=sea,line width=1.9pt,-{Latex[length=2.9mm,width=2.15mm]}},
 no/.style={draw=red,line width=1.9pt,-{Latex[length=2.9mm,width=2.15mm]}},
 key/.style={font=\small\sffamily,text=quiet},
 word/.style={font=\large\bfseries\sffamily,text=sea}}
\newcommand{\fullgraph}[2]{%
\begin{tikzpicture}[x=.527cm,y=.77cm,font=\scriptsize]
\foreach \i in {0,...,29}{
 \pgfmathsetmacro{\y}{.45*pow(-1,\i)}
 \coordinate (t\i) at (\i,\y);
 \ifnum\i>0\pgfmathtruncatemacro{\prev}{\i-1}\draw[ink,thin](t\prev)--(t\i);\fi}
\foreach \name [count=\i] in {0\to1,m_1,0\to2,m_2,0\to3,m_3,
  2\to4,m_4,1\to5,{-},3\to5,m_5,2\to6,m_6,5\to7,m_7,
  4\to8,{-},6\to8,m_8,5\to9,m_9,7\to10,{-},8\to10,{-},9\to10,{-}}{
  \pgfmathsetmacro{\sy}{pow(-1,\i+1)}
  \begin{scope}[shift={(\i,0)},yscale=\sy]
  \pgfmathtruncatemacro{\gap}{(\i==10)||(\i==18)||(\i==24)||(\i==26)||(\i==28)}
  \ifnum\gap=1
    \draw[blue,thick](-1,.45)--(0,1.1)--(1,.45);
    \draw[fill=white](0,1.1)circle(.61mm);
    \node[text=quiet] at (0,2.01){$-$};
  \else
    \coordinate (u) at (-.76,.76);\coordinate (p) at (-.58,1.1);
    \coordinate (U) at (-.31,1.46);\coordinate (V) at (.31,1.46);
    \coordinate (v) at (.76,.76);
    \draw[blue,thick](-1,.45)--(u)--(p)--(U) (1,.45)--(v)--(V);
    \draw[ink,thin](u)--(v)--(p)--(V)--(U);
    \foreach \a in {u,p,U,V,v}\draw[fill=white](\a)circle(.53mm);
    \def\active{0}\xdef\markedindex{0}
    \foreach \bit in {#2}{\ifnum\bit=\i\xdef\markedindex{\i}\fi}
    \ifnum\markedindex=\i\def\active{1}\fi
    \ifnum\active=1
     \ifnum#1=0\def\selected{V}\else\def\selected{U}\fi
     \fill[sea!20](\selected)circle(1.61mm);
     \fill[sea](\selected)circle(.8mm);
     \node[text=sea] at (0,2.01){$\name$};
    \else
     \ifnum#1=0\fill[ink](v)circle(.77mm);\else\fill[ink](u)circle(.77mm);\fi
     \node[text=quiet] at (0,2.01){$\name$};
    \fi
  \fi
  \end{scope}}
\foreach \i in {0,...,29}\draw[fill=white](t\i)circle(.62mm);
\ifnum#1=0
\fill[ink](t0)circle(.85mm)(t1)circle(.85mm);\draw[red,thick](t1)circle(1.65mm);
\else
\fill[ink](t28)circle(.85mm)(t29)circle(.85mm);\draw[red,thick](t28)circle(1.65mm);
\fi
\end{tikzpicture}}

\section{From words to mobile constraint logic}\label{sec:zigzag}
\subsection{A path and a partial copy}\label{sec:rows}

We prove \thmref{mcl}. We first decide what the agent must check,
then design a graph on which completing a walk forces those checks.
The example throughout is the single change $121\to101$.

For a digraph $H$ with alphabet $V(H)$, an \emph{$H$-word}
is a sequence of letters in which each consecutive pair is an arc
of $H$. A move changes one letter and must leave an $H$-word.
Wrochna~\cite{wrochna} proved that for
some fixed $H$ it is \PSPACE-complete to decide whether two given
$H$-words of the same length are connected by such moves. We use
a smaller $H$, shown in \figref{words}, to illustrate the construction.

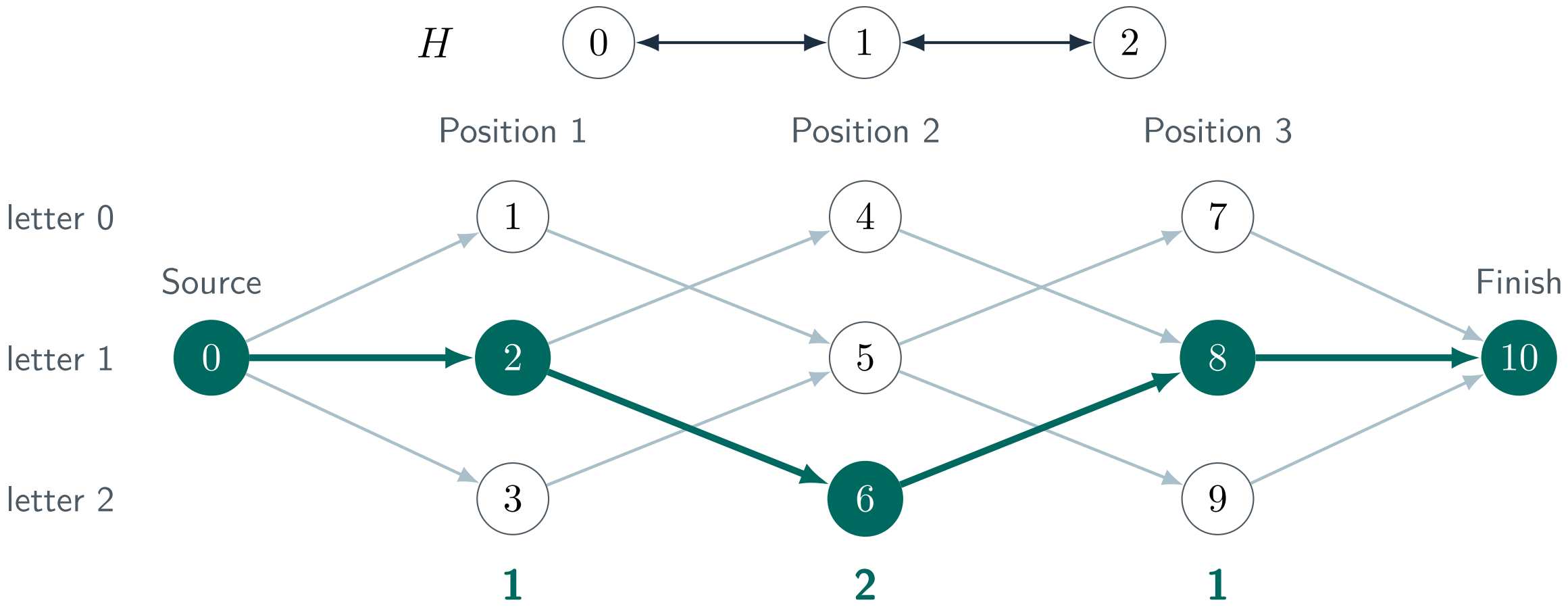
\illustration{words}{Top, the example alphabet graph. Below, its copies
between three successive positions. The highlighted path spells $121$.}{
\begin{tikzpicture}
\node[font=\large] at (-1.6,0){$H$};
\foreach \x/\d in {0/0,2.6/1,5.2/2}\node[point] (l\d)at(\x,0){\d};
\draw[ink,thick,{Latex}-{Latex}](l0)--(l1);\draw[ink,thick,{Latex}-{Latex}](l1)--(l2);
\end{tikzpicture}
\par\medskip
\begin{tikzpicture}[x=.908cm,y=1cm]
\node[key] at (3.9,2.23){Position 1};
\node[key] at (7.7,2.23){Position 2};
\node[key] at (11.5,2.23){Position 3};
\node[key] at (.65,.75){Source};
\node[on] (v0) at (0.65,0){0};
\node[point] (v1) at (3.9,1.38){1};
\node[on] (v2) at (3.9,0){2};
\node[point] (v3) at (3.9,-1.38){3};
\node[point] (v4) at (7.7,1.38){4};
\node[point] (v5) at (7.7,0){5};
\node[on] (v6) at (7.7,-1.38){6};
\node[point] (v7) at (11.5,1.38){7};
\node[on] (v8) at (11.5,0){8};
\node[point] (v9) at (11.5,-1.38){9};
\node[key] at (14.75,.75){Finish};
\node[on] (v10) at (14.75,0){10};
\node[key] at (-.98,1.38){letter 0};
\node[key] at (-.98,-1.38){letter 2};
\node[key] at (-.98,0){letter 1};
\draw[arr](v7)--(v10);
\draw[arr](v9)--(v10);
\draw[yes](v8)--(v10);
\draw[arr](v0)--(v1);
\draw[arr](v0)--(v3);
\draw[arr](v1)--(v5);
\draw[arr](v2)--(v4);
\draw[arr](v3)--(v5);
\draw[arr](v4)--(v8);
\draw[arr](v5)--(v7);
\draw[arr](v5)--(v9);
\draw[yes](v0)--(v2);
\draw[yes](v2)--(v6);
\draw[yes](v6)--(v8);
\node[word] at (3.9,-2.22){1};
\node[word] at (7.7,-2.22){2};
\node[word] at (11.5,-2.22){1};
\end{tikzpicture}}

In general let $q=|V(H)|$ and let $n\ge1$ be the word length.
Make $n$ columns, one copy of the alphabet per column.
Number their $N=nq$ vertices from $1$ to $N$, column by column.
Join the source $0$ to every vertex in the first column, copy
the arcs of $H$ between successive columns, and join the last
column to the finish $T=N+1$. We call this the \emph{word graph}.
Its source-to-finish paths correspond exactly to the $H$-words.

\paragraph{Reading the path in \figref{words}.}
Read the row of each highlighted vertex between the source and
the finish. The numbers \emph{inside} the circles are addresses.
They distinguish different occurrences of a letter. For example,
the first and last $1$ have addresses $2$ and $8$.

\par\medskip
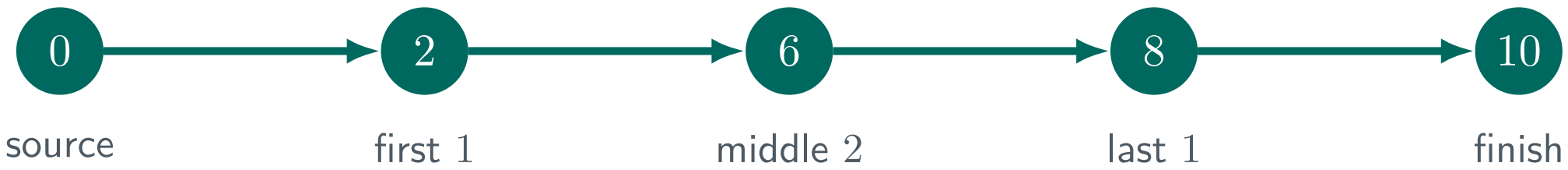
\centerline{\begin{tikzpicture}[x=3.1cm]
\foreach \j/\addr/\val in {0/0/source,1/2/first $1$,2/6/middle $2$,3/8/last $1$,4/10/finish}{
\node[on](a\j) at (\j,0){\addr};\node[key] at(\j,-.82){\val};}
\draw[yes](a0)--(a1);\draw[yes](a1)--(a2);\draw[yes](a2)--(a3);\draw[yes](a3)--(a4);
\end{tikzpicture}}\par\medskip

Each arc of this graph will have an on/off switch in a different graph, the
MCL instance. The switches that are on select the arcs of a path.
How can we let the agent replace this path one letter at a time?

\paragraph{The second row.}
Changing $121$ to $101$ replaces $2\to6\to8$ by $2\to4\to8$.
Two switches must turn off and two others must turn on.
Halfway through the edit there need not be a path at all.
Checking only the finished path would let us change many letters.

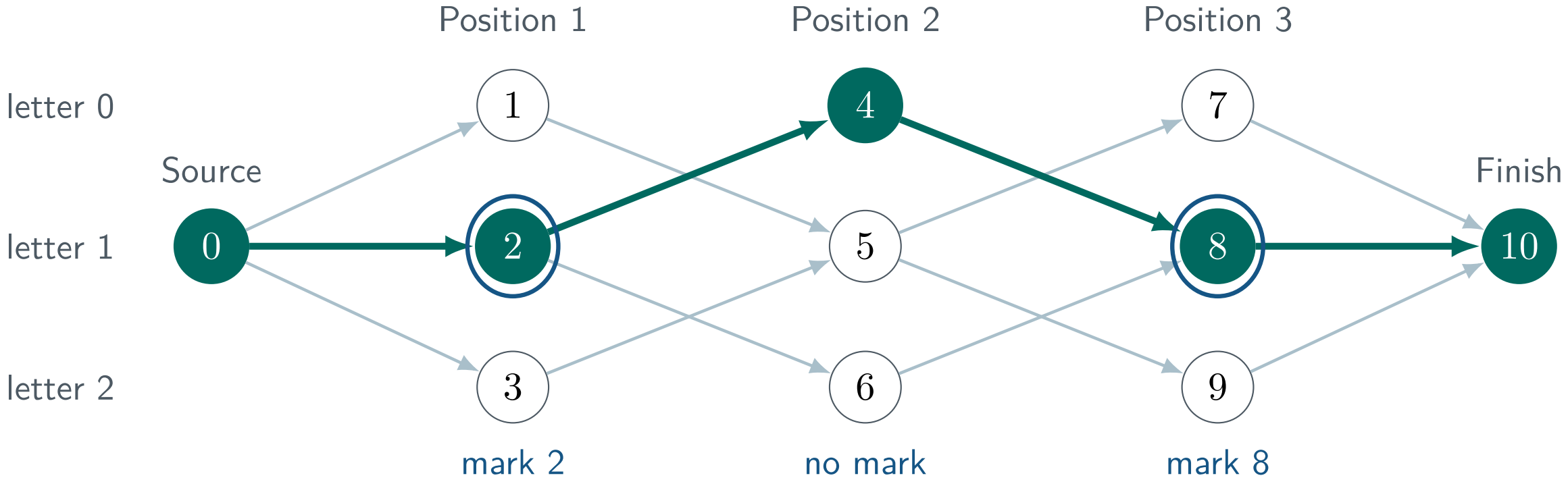
\illustration{marks}{The new path for $101$. The blue rings
record the two addresses that must survive the change.}{
\begin{tikzpicture}[x=.908cm,y=1cm]
\node[key] at (3.9,2.23){Position 1};
\node[key] at (7.7,2.23){Position 2};
\node[key] at (11.5,2.23){Position 3};
\node[key] at (.65,.75){Source};
\node[on] (v0) at (0.65,0){0};
\node[point] (v1) at (3.9,1.38){1};
\node[on] (v2) at (3.9,0){2};
\node[point] (v3) at (3.9,-1.38){3};
\node[on] (v4) at (7.7,1.38){4};
\node[point] (v5) at (7.7,0){5};
\node[point] (v6) at (7.7,-1.38){6};
\node[point] (v7) at (11.5,1.38){7};
\node[on] (v8) at (11.5,0){8};
\node[point] (v9) at (11.5,-1.38){9};
\node[key] at (14.75,.75){Finish};
\node[on] (v10) at (14.75,0){10};
\node[key] at (-.98,1.38){letter 0};
\node[key] at (-.98,-1.38){letter 2};
\node[key] at (-.98,0){letter 1};
\draw[arr](v7)--(v10);
\draw[arr](v9)--(v10);
\draw[yes](v8)--(v10);
\draw[arr](v0)--(v1);
\draw[arr](v0)--(v3);
\draw[arr](v1)--(v5);
\draw[arr](v2)--(v6);
\draw[arr](v3)--(v5);
\draw[arr](v5)--(v7);
\draw[arr](v5)--(v9);
\draw[arr](v6)--(v8);
\draw[yes](v0)--(v2);
\draw[yes](v2)--(v4);
\draw[yes](v4)--(v8);
\draw[line width=1.2pt,blue] (v2) circle (.49);
\draw[line width=1.2pt,blue] (v8) circle (.49);
\node[font=\small\sffamily,text=blue] at (3.9,-2.11){mark 2};
\node[font=\small\sffamily,text=blue] at (7.7,-2.11){no mark};
\node[font=\small\sffamily,text=blue] at (11.5,-2.11){mark 8};
\end{tikzpicture}}

\paragraph{Remember the positions that must stay fixed.}
The upper row of switches selects arcs. A second row has one
switch per letter vertex. Turning it on \emph{marks} that vertex.
In \figref{marks} the marks at $2$ and $8$ mean $1\square1$. In particular, a blank
at the middle position means that \emph{all three} switches for
$4,5,6$ are off. There is no separate blank symbol.

The agent can walk along the lower row from the left end to write
marks, and along the upper row from the right end to change arcs.
The following is the behaviour we will enforce. A crossing reads
both rows without editing them.
\begin{center}\small
\begin{tabular}{@{}lcc@{}}
\toprule
Action & Selected arcs & Marks\\\midrule
Start at the left & $0\to2\to6\to8\to10$ & $\square\square\square$\\
Mark the fixed positions, cross right & $0\to\textcolor{blue}{2}\to6\to\textcolor{blue}{8}\to10$ & $1\square1$\\
Change the arcs, cross left & $0\to\textcolor{blue}{2}\to4\to\textcolor{blue}{8}\to10$ & $1\square1$\\
Erase the marks & $0\to2\to4\to8\to10$ & $\square\square\square$\\
\bottomrule
\end{tabular}
\end{center}

Call a selection \emph{valid} if its arcs form a source-to-finish
path, at least $n-1$ vertices are marked, and every mark lies on
that path.

We check the same marks on both crossings. Since each path
visits just one vertex per column, the two paths must agree
in every marked column, hence in at least $n-1$ columns.
Conversely, for any legal edit we can mark the $n-1$ unchanged
positions and use those marks for both checks.

In our example the nine mark switches are grouped by position.
The one at address $2$ represents the first letter $1$ and
the one at $8$ represents the last letter $1$.
\[
  \underbrace{010}_{1,2,3}\quad
  \underbrace{000}_{4,5,6}\quad
  \underbrace{010}_{7,8,9}
  \qquad\longleftrightarrow\qquad 1\square1 .
\]
We now turn validity into a sequence of numerical tests. Only
after we know which tests we need will we build the switches.

\subsection{Checking a path using only lower bounds}\label{sec:scan}

\paragraph{A false start that a length test misses.}
Keep the marks at $2$ and $8$. Replace $6\to8$ in the path
for $121$ by $5\to7$ (\figref{broken}). Both arcs have length two, where the
length of $a\to b$ is $b-a$.
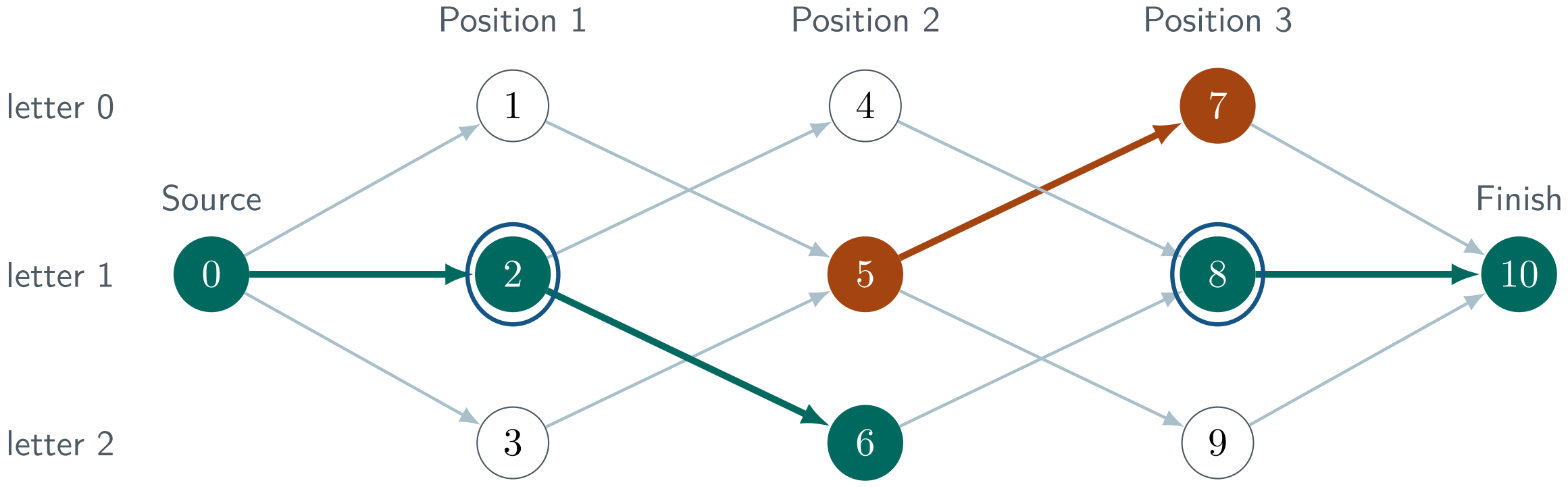
\illustration{broken}{The selected arcs have the right total length.
The red arc starts at $5$ although the preceding arc ends at $6$.}{
\begin{tikzpicture}[x=.908cm,y=1cm]
\node[key] at (3.9,2.5){Position 1};
\node[key] at (7.7,2.5){Position 2};
\node[key] at (11.5,2.5){Position 3};
\node[key] at (.65,.75){Source};
\node[on] (v0) at (0.65,0){0};
\node[point] (v1) at (3.9,1.65){1};
\node[on] (v2) at (3.9,0){2};
\node[point] (v3) at (3.9,-1.65){3};
\node[point] (v4) at (7.7,1.65){4};
\node[flaw] (v5) at (7.7,0){5};
\node[on] (v6) at (7.7,-1.65){6};
\node[flaw] (v7) at (11.5,1.65){7};
\node[on] (v8) at (11.5,0){8};
\node[point] (v9) at (11.5,-1.65){9};
\node[key] at (14.75,.75){Finish};
\node[on] (v10) at (14.75,0){10};
\node[key] at (-.98,1.65){letter 0};
\node[key] at (-.98,-1.65){letter 2};
\node[key] at (-.98,0){letter 1};
\draw[arr](v7)--(v10);
\draw[arr](v9)--(v10);
\draw[yes](v8)--(v10);
\draw[arr](v0)--(v1);
\draw[arr](v0)--(v3);
\draw[arr](v1)--(v5);
\draw[arr](v2)--(v4);
\draw[arr](v3)--(v5);
\draw[no](v5)--(v7);
\draw[arr](v5)--(v9);
\draw[arr](v6)--(v8);
\draw[yes](v0)--(v2);
\draw[yes](v2)--(v6);
\draw[arr](v4)--(v8);
\draw[line width=1.2pt,blue] (v2) circle (.49);
\draw[line width=1.2pt,blue] (v8) circle (.49);
\end{tikzpicture}}

A paid step can ask only whether the budget is \emph{at least}
a specified amount. Try the following test with a counter $h$
starting at zero. Read the selected arcs in order of their
arrival address $b$. For each $a\to b$, require $h\ge a$,
then add $b-a$ to $h$. If we started exactly at $a$, we land at $b$.
\begin{center}
\begin{tabular}{@{}lccc@{}}
\toprule
Arc & Test & Length & New counter\\\midrule
$0\to2$ & $0\ge0$ & 2 & 2\\
$2\to6$ & $2\ge2$ & 4 & 6\\
\bad{$5\to7$} & \bad{$6\ge5$} & 2 & \bad{8}\\
$8\to10$ & $8\ge8$ & 2 & 10\\\bottomrule
\end{tabular}
\end{center}

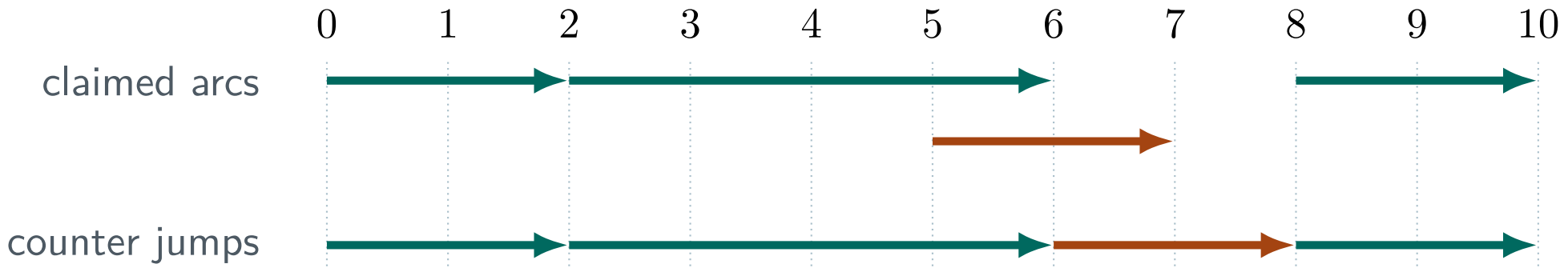
\illustration{miss}{At the third arc the actual jump starts
one address too late. The claimed walk has a gap before the last
arc even though both rows end at $10$.}{
\begin{tikzpicture}[x=1cm,y=.85cm,font=\small]
\foreach \i in {0,...,10}{\draw[faint,densely dotted](\i,.18)--(\i,-1.84);
\node at(\i,.55){$\i$};}
\foreach \h/\t in {0/{claimed arcs},-1.6/{counter jumps}}{
 \node[anchor=east,key] at(-.42,\h){\t};
 \foreach \a/\b in {0/2,2/6,8/10}\draw[yes](\a,\h)--(\b,\h);}
\draw[no](5,-.59)--(7,-.59);
\draw[no](6,-1.6)--(8,-1.6);
\end{tikzpicture}}

The counter visits both marked addresses and finishes at $10$.
Even checking that we used one arc between each pair of
successive columns would miss the error.

The third arc illustrates the problem (\figref{miss}). It claims to go from
$5$ to $7$, but the counter goes from $6$ to $8$. Crucially,
$h\ge a$ allows the actual jump to start too late, never too
early. We can exploit this asymmetry by charging more for
earlier steps.

Give the unit steps out of addresses $0,1,\ldots,9$ prices
$10,9,\ldots,1$. Charge an arc for the steps it claims to cover.
For example, $2\to6$ costs $8+7+6+5=26$ (\figref{prices}).
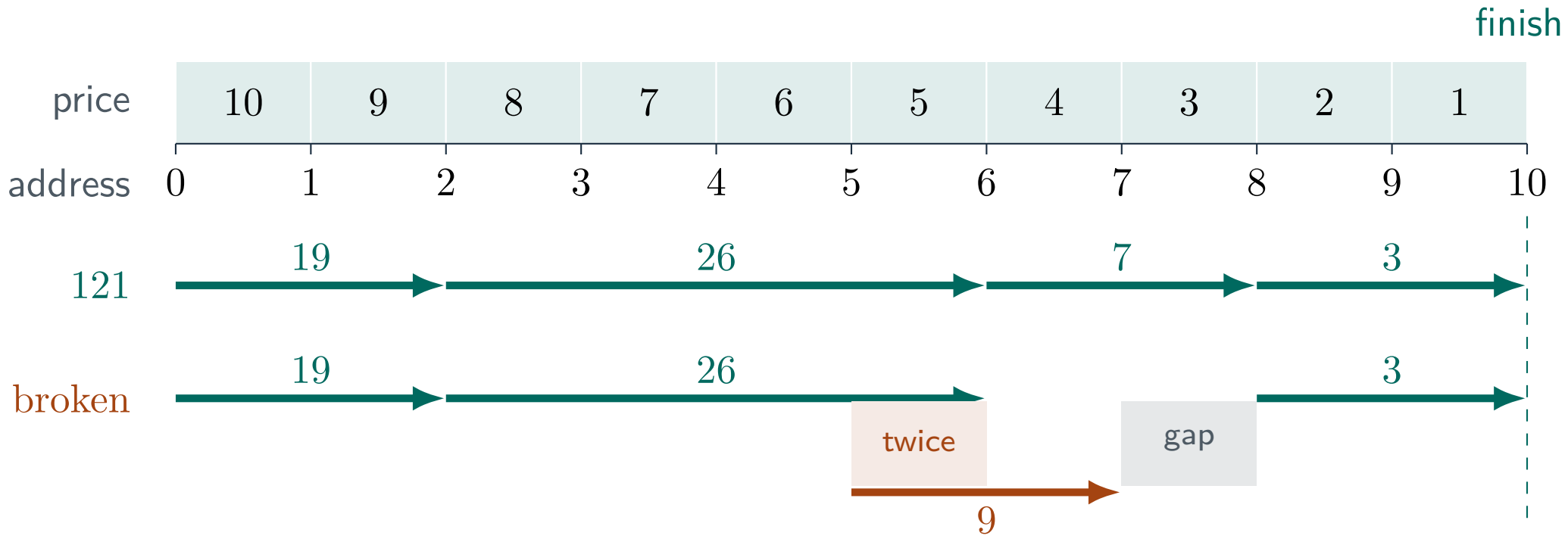
\illustration{prices}{The broken selection counts the step out of $5$
twice and skips the step out of $7$. Their prices differ by two.}{
\begin{tikzpicture}[x=1.18cm,y=.72cm,font=\small]
\foreach \i in {0,...,9}{
 \pgfmathtruncatemacro{\n}{10-\i}
 \filldraw[draw=white,fill=sea!12] (\i,0)rectangle++(1,1);
 \node at(\i+.5,.5){$\n$};}
\foreach \i in {0,...,10}{\draw[ink](\i,0)--++(0,-.13);\node[below]at(\i,-.13){$\i$};}
\draw[ink](0,0)--(10,0);
\node[anchor=east,key]at(-.22,.5){price};
\node[anchor=east,key]at(-.22,-.47){address};
\draw[sea,dashed](10,-.88)--(10,-4.63);
\node[anchor=west,text=sea,font=\small\sffamily]at(9.5,1.48){finish};
\foreach \a/\b/\n in {0/2/19,2/6/26,6/8/7,8/10/3}{
\draw[yes](\a,-1.72)--(\b,-1.72);
\node[above,sea]at({(\a+\b)/2},-1.72){$\n$};}
\node[anchor=east,sea]at(-.22,-1.72){$121$};
\draw[yes](0,-3.09)--(2,-3.09);\draw[yes](2,-3.09)--(6,-3.09);
\node[above,sea]at(1,-3.09){$19$};\node[above,sea]at(4,-3.09){$26$};
\fill[red!11](5,-3.13)rectangle(6,-4.15);
\fill[quiet!14](7,-3.13)rectangle(8,-4.15);
\node[red,font=\scriptsize\sffamily] at (5.5,-3.6){twice};
\node[quiet,font=\scriptsize\sffamily] at (7.5,-3.6){gap};
\draw[no](5,-4.23)--(7,-4.23);\node[below,red]at(6,-4.23){$9$};
\draw[yes](8,-3.09)--(10,-3.09);\node[above,sea]at(9,-3.09){$3$};
\node[anchor=east,red]at(-.22,-3.09){broken};
\end{tikzpicture}}
The path for $121$ costs $19+26+7+3=55$. Every unit step occurs
once. The broken selection pays $9$ for $5\to7$ in place of the
$7$ that $6\to8$ would cost. Its total is $57$. We will refuse
to start if the price exceeds $55$.

\paragraph{Could we save money by omitting an arc?}
Omitting $2\to6$ saves $26$. But then $h=2$ when the next
arc $6\to8$ requires $h\ge6$. We need both the initial price
limit and the tests along the way.

\paragraph{How do we check the marks?}
Visit addresses in order. At address $b$, first read all selected
arcs ending at $b$. If $b$ is marked, now require $h\ge b$.
Here is the counter just after the arcs at each address.
\begin{center}\small
\begin{tabular}{@{}l*{10}{c}@{}}
\toprule
Address $b$ & 1 & \good{2} & 3 & 4 & 5 & 6 & 7 & \good{8} & 9 & 10\\\midrule
Counter for $121$ & 0 & \good{2} & 2 & 2 & 2 & 6 & 6 & \good{8} & 8 & 10\\
Counter for $101$ & 0 & \good{2} & 2 & 4 & 4 & 4 & 4 & \good{8} & 8 & 10\\\bottomrule
\end{tabular}
\end{center}
Both paths pass at $2$ and $8$. A mark at $4$ would fail on
$121$, since the counter is still at $2$. On a genuine path
the counter is at the last visited address at most $b$. Thus
it passes the test at $b$ precisely if the path visits $b$.

\paragraph{Why the lower bounds force exact starts.}
In the general word graph set
\[
 \pi(t)=\max\{T-t,0\},\qquad
 w(a,b)=\sum_{t=a}^{b-1}\pi(t),\qquad F=w(0,T)=\frac{T(T+1)}2 .
\]
Here $F$ is the price of a complete path. Let $W$ be the sum
of $w(a,b)$ over the selected arcs, whether or not they join.

\paragraph{The scan.}
Require $W\le F$ and set $h=0$. Visit $b=1,\ldots,T$ in order.
\begin{enumerate}
\item For each selected arc $a\to b$, in increasing order of $a$,
require $h\ge a$ and then increase $h$ by $b-a$.
\item If $b$ is marked, require $h\ge b$. Leave $h$ unchanged.
\end{enumerate}
Finally require $h\ge T$. We count the marks separately below.

\begin{lemma}[Exact starts]\label{lem:scan}
The scan succeeds exactly when the selected arcs form a path from
$0$ to $T$ containing every marked vertex. On success $h=T$ and $W=F$.
\end{lemma}
\begin{proof}
Compare the price charged for $a\to b$ with the price of
the actual jump from $h$ to $h+b-a$ (\figref{shiftprice}).
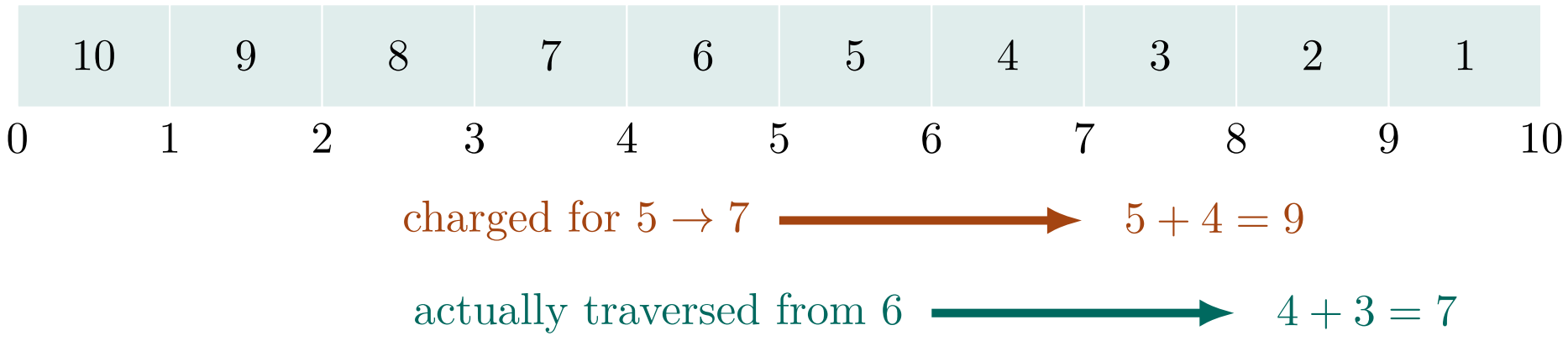
\illustration{shiftprice}{The jump has the same length in both rows.
A late start makes its actual price strictly smaller.}{
\begin{tikzpicture}[x=1.2cm,y=.81cm,font=\small]
\foreach \i in {0,...,9}{
 \pgfmathtruncatemacro{\n}{10-\i}
 \filldraw[draw=white,fill=sea!12] (\i,0)rectangle++(1,1);
 \node at(\i+.5,.5){$\n$};}
\foreach \i in {0,...,10}\node[below]at(\i,0){$\i$};
\draw[no](5,-1.1)--(7,-1.1);
\node[anchor=east,text=red]at(4.92,-1.1){charged for $5\to7$};
\node[anchor=west,text=red]at(7.15,-1.1){$5+4=9$};
\draw[yes](6,-2)--(8,-2);
\node[anchor=west,text=sea]at(8.15,-2){$4+3=7$};
\node[anchor=east,text=sea]at(5.93,-2){actually traversed from $6$};
\end{tikzpicture}}
Since $h\ge a$, each charged step is at least as expensive as
its actual counterpart. If $h>a$, the first comparison is strict
because $a<T$. This holds even when the counter overshoots $T$,
since all steps beyond $T$ have price zero.

The actual jumps start at zero and follow one another without
gaps. If the scan succeeds they cover every step up to $T$. Thus
\[
             F=\text{total price of actual jumps}\le W\le F.
\]
Every comparison must be an equality. A late start would
make one comparison strict, and no later jump could compensate
for it. Thus the initial price bound forces every jump to start at
$h=a$ and end at $b$. The arcs join end to end and finish at
$T$, since no arc ends later. At each mark the last visited
address is at most $b$, so the test forces a visit to $b$.
Conversely, the arcs of a path are read in path order, charge
each unit step once and pass every test for marks on the path.
\end{proof}

\paragraph{Counting marks with the same score.}
The last letter of a word in our example can have address $7$,
$8$ or $9$. At the common finish all paths end at $10$ and cost
exactly $55$. This gives us a place to check the number of marks.

Start with the credit $F-W$. Reject if it is negative.
Give the counter $M$ units for each unit step, and add one unit
when we read a mark, \emph{after} its test. After $y$ marks
the score is
\[
 S=Mh+\underbrace{F-W+y}_{\text{unused credit and marks}} .
\]
There can be at most $F$ unused units and $N$ marks, so take
$M=F+N+1$. After the initial test,
\[
 0\le F-W+y<M,\qquad S\ge Md\ \Longleftrightarrow\ h\ge d
 \quad(d\in\mathbb Z).
\]
Thus no combination of unused credit and marks can buy even
one missing step (\figref{scale}). Here are the instructions for a switch set to
one. A zero contributes nothing, tests $S\ge0$ and has gain zero.
\begin{center}
\begin{tabular}{@{}lrrr@{}}
\toprule
Switch & Initial contribution & Required score & Gain after test\\\midrule
Arc $a\to b$ & $-w(a,b)$ & $Ma$ & $M(b-a)$\\
Mark at $b$ & $0$ & $Mb$ & $1$\\\bottomrule
\end{tabular}
\end{center}
Add the initial contributions to $F$ before starting.
At the finish require $S\ge MT+n-1$.

\begin{lemma}[Validity test]\label{lem:valid}
The score tests succeed precisely for valid selections.
\end{lemma}
\begin{proof}
The final test implies $h\ge T$. By \lemref{scan} the arcs form
a path containing the marks, $W=F$ and $h=T$. The final score is
therefore exactly $MT+y$. It reaches the threshold precisely
when $y\ge n-1$. Conversely a valid path passes the scan and
its marks supply the required last $n-1$ units.
\end{proof}

For $121$ we have $M=55+9+1=65$. Reaching the finish accounts
for $650$ units. The two marks bring the score to $652$, exactly
the final threshold. With just one mark, the very same path
would fail the last payment. Thus a single comparison checks
both that we reached the finish and that we kept enough marks.

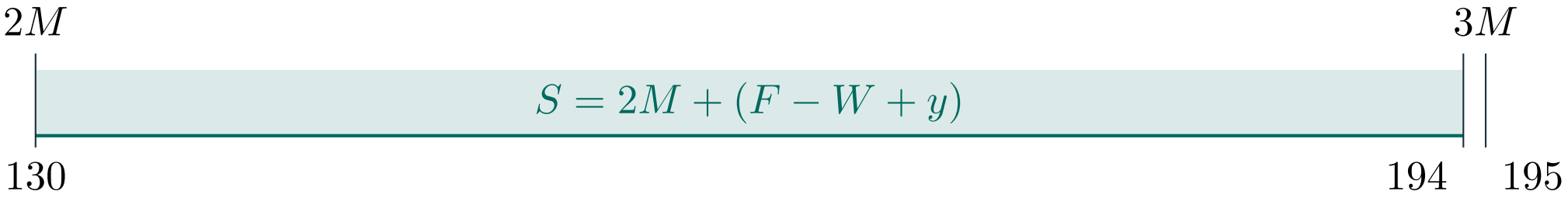
\illustration{scale}{At $h=2$, unused credit and marks add at most
$64$ units. Even this upper bound leaves the score one short
of $195$, the threshold for address three.}{
\begin{tikzpicture}[x=.19cm,y=1cm,font=\small]
\fill[teal!14](0,0)rectangle(64,.56);
\draw[teal,thick](0,0)--(64,0);
\foreach \i/\v in {0/130,64/194,65/195}\draw[ink](\i,-.1)--(\i,.7);
\node[below]at(0,-.1){$130$};\node[anchor=north east] at(64,-.1){$194$};
\node[anchor=north west] at(65,-.1){$195$};
\node[teal]at(32,.28){$S=2M+(F-W+y)$};
\node[above]at(0,.72){$2M$};\node[above]at(65,.72){$3M$};
\end{tikzpicture}}

Why scale the jumps at all? With $M=1$ and every switch off,
the initial $55$ would cover the final $10+2=12$ even though
we had taken no step. We next realize the scaled tests in MCL.

\subsection{From the score to a graph of switches}\label{sec:graph}

\figref{bothwords} shows the entire MCL instance for our example.
Each arc has a switch above the zigzag. Each possible mark has
one below it. A dash is a two-edge path that lets the agent
take a turn in a row where no test is needed. The last dash
carries the final payment.

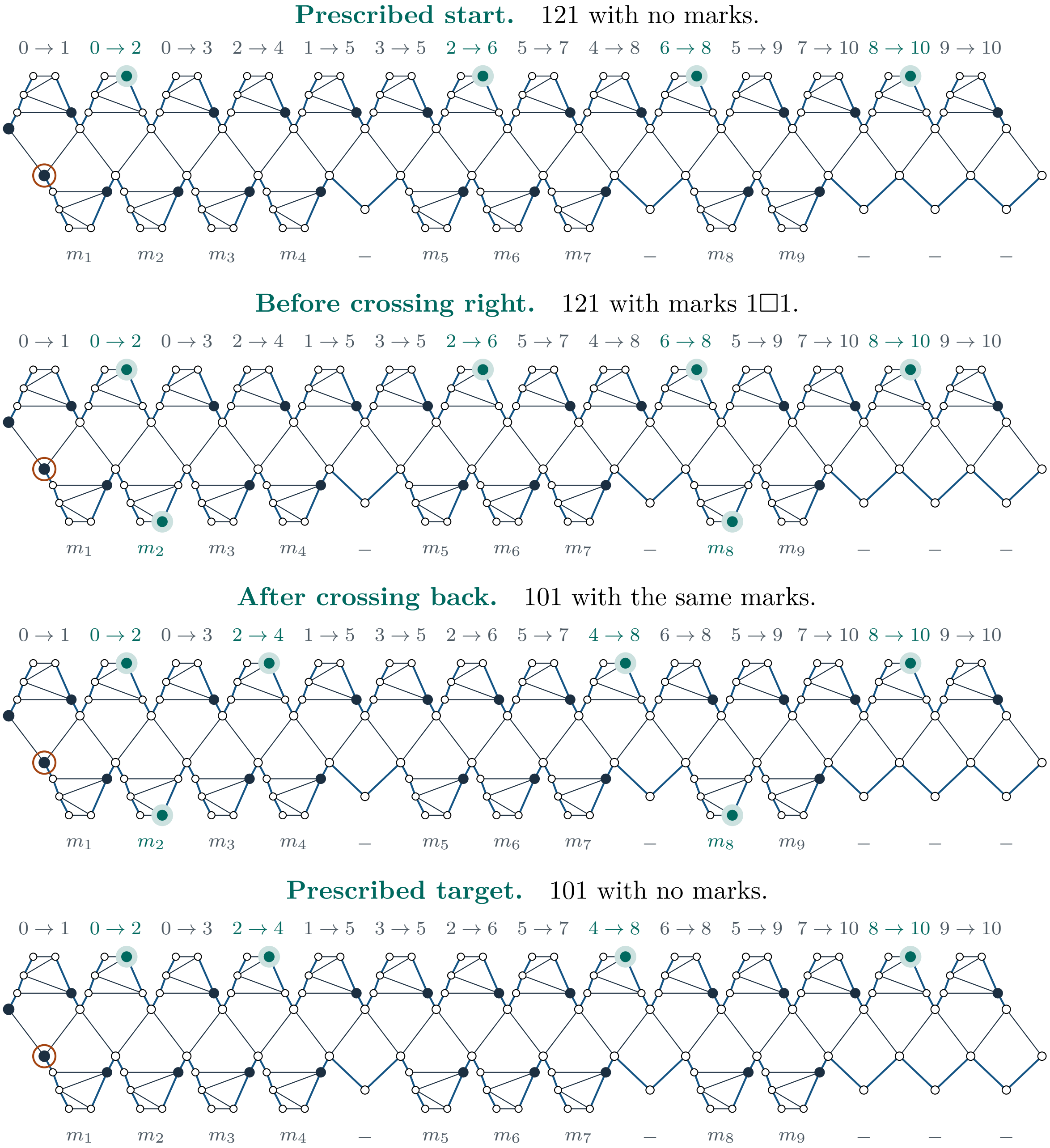
\illustration{bothwords}{The entire 150-vertex graph. The ring
is the agent. On each weighted path a dot specifies the vertex
towards which all arrows point. The agent is at the left end
in all four drawings.}{
\good{Prescribed start.}\quad $121$ with no marks.\par\smallskip
\fullgraph{0}{3,13,19,25}
\par\smallskip
\good{Before crossing right.}\quad $121$ with marks $1\square1$.
\par\smallskip
\fullgraph{0}{3,4,13,19,20,25}
\par\smallskip
\good{After crossing back.}\quad $101$ with the same marks.
\par\smallskip
\fullgraph{0}{3,4,7,17,20,25}
\par\smallskip
\good{Prescribed target.}\quad $101$ with no marks.\par\smallskip
\fullgraph{0}{3,7,17,25}}

Read the dots in \figref{bothwords} from left to right.
In each switch, a green dot farther from the zigzag means one.
A dark dot closer to it means zero. The selected upper labels
in the first two drawings give $0\to2\to6\to8\to10$.
In the last two the middle arcs have changed. The lower label
$m_b$ asks whether address $b$ is marked. In the two middle
drawings $m_2$ and $m_8$ are on. The three zeros at
$m_4,m_5,m_6$ give the blank in the middle.

\paragraph{Ordering the switches.}
List all switches in the order of \secref{scan}, including those
set to zero. At each address list all incoming arcs, in increasing
order of their tails, then its mark switch if it is a letter vertex.
Alternate upper and lower turns, starting above. Whenever two consecutive switches belong to the same row,
insert an empty turn in the opposite row between them.
The first and last switches are arcs. Append an empty lower turn
for the final test. There are now an even number $m$ of turns.

Join centres $T_0,\ldots,T_{m+1}$ by ordinary edges in that order,
even indices above and odd indices below. Turn $j$ joins
$A=T_{j-1}$ to $B=T_{j+1}$ in the same row. An empty turn is just the weighted path
$A,G,B$ with one new vertex $G$. In every other turn we
insert the switch described next.

\paragraph{A switch and its two weighted arms.}
The right half of \figref{switch} shows the switch used for every
arc and every possible mark. Its two centres are $A$ and $B$.
Inside the switch the weighted edges form two arms
\[
 A,U_0,P,U_1\qquad\text{and}\qquad B,V_0,V_1.
\]
There are four ordinary edges. We call $U_0V_0,U_1V_1$ the
\emph{matches} and $PV_0,PV_1$ the \emph{writing edges}.
Each switch has its own copy of the five internal vertices.
This completes the description of the graph.

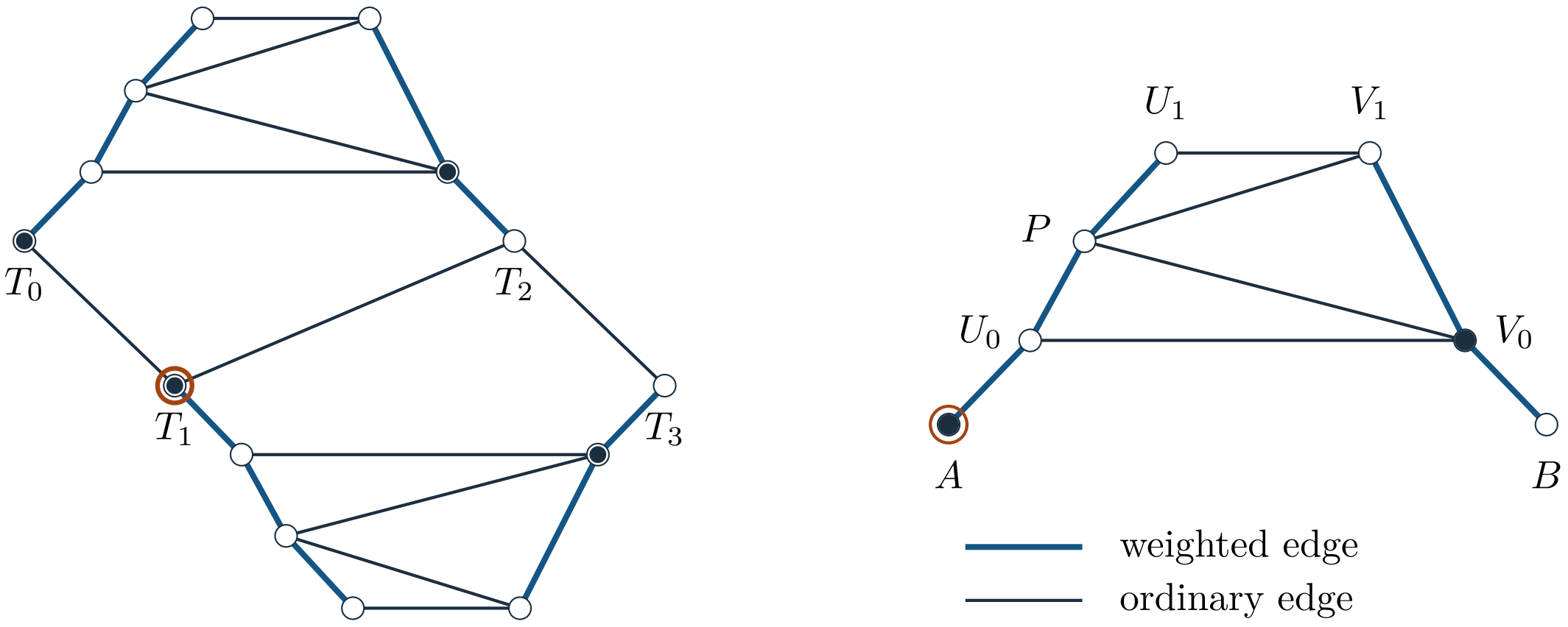
\illustration{switch}{Two successive switches on the left and a
single labelled switch on the right. Each picture has its own
circled agent. Both right arms on the left carry a zero.}{
\begin{tikzpicture}[x=1cm,y=1cm,
 dot/.style={circle,draw=ink,fill=white,inner sep=2pt},
 pathline/.style={blue,line width=1.5pt},font=\small]
\foreach \xx/\yy/\dy/\sz in {0/.65/1/1,1.35/-.65/-1/1,8.3/-1/1/1.22}{
\begin{scope}[shift={(\xx,\yy)},yscale=\dy,scale=\sz]
\coordinate (A) at (0,0);\coordinate (B) at (4.4,0);
\coordinate (U0) at (.6,.62);\coordinate (P) at (1,1.35);\coordinate (U1) at (1.6,2);
\coordinate (V0) at (3.8,.62);\coordinate (V1) at (3.1,2);
\draw[pathline](A)--(U0)--(P)--(U1) (B)--(V0)--(V1);
\draw[ink,thick](U0)--(V0)--(P)--(V1)--(U1);
\foreach \v in {U0,P,U1,V0,V1,A,B}\node[dot] at (\v){};
\fill[ink](V0) circle (2.15pt);
\fill[ink](A) circle (2.15pt);
\ifdim\xx pt>7pt
\draw[red,thick](A)circle(.135);
\foreach \v/\name/\angle in {U0/U_0/170,P/P/165,U1/U_1/90,V0/V_0/10,V1/V_1/90,A/A/270,B/B/270}
\node at ($(\v)+(\angle:.37)$){$\name$};
\fi
\end{scope}}
\begin{scope}[on background layer]\draw[ink,thick](0,.65)--(1.35,-.65)--(4.4,.65)--(5.75,-.65);\end{scope}
\draw[red,very thick](1.35,-.65)circle(.155);
\foreach \x/\y/\j in {0/.65/0,1.35/-.65/1,4.4/.65/2,5.75/-.65/3}
\node[below=3pt] at (\x,\y){$T_\j$};
\draw[pathline](8.45,-2.1)--(9.5,-2.1);\node[right] at (9.7,-2.1){weighted edge};
\draw[ink,thick](8.45,-2.58)--(9.5,-2.58);\node[right] at (9.7,-2.58){ordinary edge};
\end{tikzpicture}}

At the left end the bit $s$ is stored by a dot at $V_s$.
To read it from $A$, we will bring the agent's dot to $U_s$
and step across the corresponding match. To understand how
a dot moves, expand the arrows on the right arm.
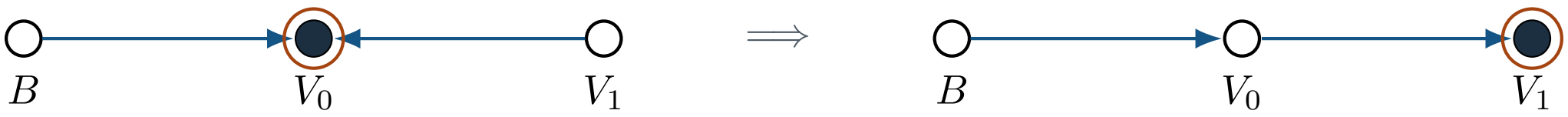
\illustration{dotstep}{A paid step from $V_0$ to $V_1$ reverses
exactly the edge between them. The arm still points to one vertex.}{
\begin{tikzpicture}[font=\small,thick]
\foreach \x/\s in {0/0,8/1}{
\begin{scope}[shift={(\x,0)}]
\foreach \a/\n in {0/B,2.5/V_0,5/V_1}{
\draw[fill=white](\a,0)circle(1.5mm);\node[below=5pt]at(\a,0){$\n$};}
\draw[blue,-Latex](.16,0)--(2.33,0);
\ifnum\s=0\draw[blue,-Latex](4.84,0)--(2.67,0);\else
\draw[blue,-Latex](2.67,0)--(4.83,0);\fi
\fill[ink]({2.5+2.5*\s},0)circle(1.5mm);
\draw[red]({2.5+2.5*\s},0)circle(2.55mm);
\end{scope}}
\node[quiet]at(6.5,0){$\Longrightarrow$};
\end{tikzpicture}}

The arms may continue into neighbouring switches. Each resulting
weighted path has one available vertex, as in \figref{remember}.
The ring in \figref{dotstep} follows the agent. On a paid
step it carries its dot to the next vertex of the path. On
an ordinary step the destination must already have a dot, so
the ring changes dots and leaves both in place. We use paid
steps to test the score and ordinary steps to change it.

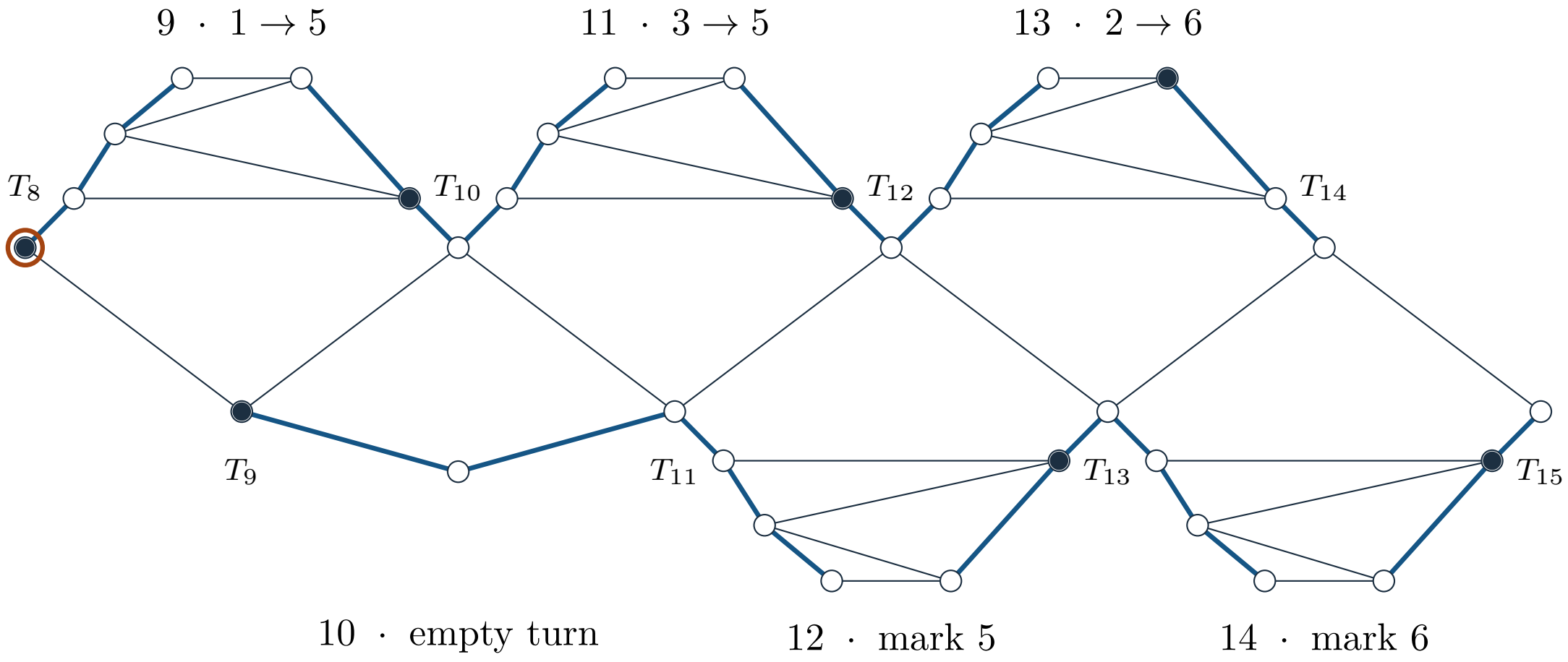
\illustration{sixturns}{Turns 9--14 just before turn 9. The agent is
at $T_8$ and the dot at $T_9$ waits in the other row. Two arcs
end at $5$, so the empty lower turn 10 separates their tests.
Only the switch for $2\to6$ is on here.}{
\begin{tikzpicture}[x=.99cm,y=1cm,font=\small,
  w/.style={blue,line width=1.25pt},
  d/.style={circle,draw=ink,fill=white,inner sep=1.95pt}]
\foreach \j in {0,...,7}{
 \pgfmathsetmacro{\y}{.75*pow(-1,\j)}
 \pgfmathtruncatemacro{\id}{8+\j}
 \coordinate (c\j) at (2*\j,\y);
 \ifnum\j>0\pgfmathtruncatemacro{\prev}{\j-1}\draw[ink](c\prev)--(c\j);\fi}
\foreach \j/\name/\s in {0/{1\to5}/0,1/{\text{empty turn}}/0,2/{3\to5}/0,3/{\text{mark }5}/0,4/{2\to6}/1,5/{\text{mark }6}/0}{
 \pgfmathsetmacro{\sy}{pow(-1,\j)}
 \pgfmathtruncatemacro{\idx}{9+\j}
 \begin{scope}[shift={(c\j)},yscale=\sy]
 \ifnum\j=1
 \draw[w](0,0)--(2,.55)--(4,0);\node[d] at (2,.55){};
 \else
 \coordinate (a)at(.45,.45);\coordinate (p)at(.83,1.04);\coordinate (b)at(1.45,1.55);
 \coordinate (e)at(3.55,.45);\coordinate (f)at(2.55,1.55);
 \draw[w](0,0)--(a)--(p)--(b) (4,0)--(e)--(f);
 \draw[ink](a)--(e)--(p)--(f)--(b);
 \foreach \v in {a,b,p,e,f}\node[d] at (\v){};
 \ifnum\s=1\fill[ink](f)circle(2.4pt);\else\fill[ink](e)circle(2.4pt);\fi
 \fi
 \node at (2,2.06){$\idx\ \cdot\ \name$};
 \end{scope}}
\foreach \j in {0,...,7}{
 \pgfmathtruncatemacro{\id}{8+\j}
 \node[d]at(c\j){};
 \pgfmathsetmacro{\sy}{pow(-1,\j)}
 \node[font=\scriptsize] at ($(c\j)+(0,.55*\sy)$){$T_{\id}$};}
\foreach \j in {0,1}\fill[ink](c\j)circle(2.4pt);
\draw[red,very thick](c0)circle(.16);
\end{tikzpicture}}

\paragraph{Place the dots.}
In our example $m=28$, with fourteen arcs, nine marks and five
empty turns. This accounts for all $30+23\cdot5+5=150$ vertices. In general use the following two patterns.
\begin{center}
\begin{tabular}{@{}lccc@{}}
\toprule
End & Agent's dot & Other centre dot & Dot for bit $s$\\\midrule
Left & $T_1$ & $T_0$ & $V_s$\\
Right & $T_m$ & $T_{m+1}$ & $U_s$\\\bottomrule
\end{tabular}
\end{center}
To see why each weighted path gets one dot, trace a row from the
chosen end. The first path already has its centre dot. Each switch
breaks the weighted path between its two arms. Its farther arm
starts the next path and supplies that path's dot. An empty turn
continues the same path. Use the left pattern with the given word
and no marks for both prescribed configurations.

\paragraph{The effect of an ordinary step on the score.}
Give each vertex a signed integer value $p(v)$. A dot is
\emph{external} if the agent is not standing on it. Define
\[
                   S=\sum_{\text{external dots }v}p(v).
\]
The ordinary step in \figref{swap} changes which dot we exclude.
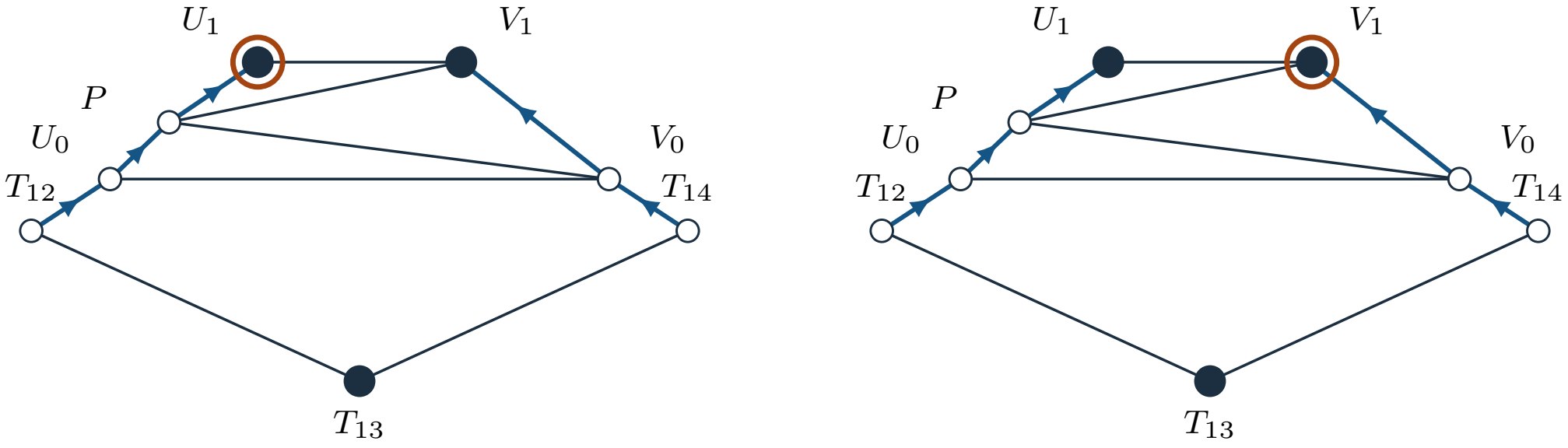
\illustration{swap}{The free step $U_1\to V_1$ in the switch for
$2\to6$. The arrows and budget stay fixed. $U_1$ replaces $V_1$
in the sum, so the score changes by $p(U_1)-p(V_1)$.}{
\begin{tikzpicture}[x=2.79cm,y=1.42cm]
\coordinate (T12) at (0,0.45);
\coordinate (T13) at (1,-0.45);
\coordinate (T14) at (2,0.45);
\coordinate (u13) at (0.24,0.76);
\coordinate (P13) at (0.42,1.1);
\coordinate (U13) at (0.69,1.46);
\coordinate (V13) at (1.31,1.46);
\coordinate (v13) at (1.76,0.76);
\draw[ink,line width=0.66pt](T12)--(T13);
\draw[ink,line width=0.66pt](T13)--(T14);
\draw[ink,line width=0.66pt](u13)--(v13);
\draw[ink,line width=0.66pt](P13)--(v13);
\draw[ink,line width=0.66pt](P13)--(V13);
\draw[ink,line width=0.66pt](U13)--(V13);
\draw[blue,line width=1.1pt](T12)--(u13);
\draw[blue,-{Latex[length=1.85mm,width=1.55mm]},thick]($(T12)!.28!(u13)$)--($(T12)!.64!(u13)$);
\draw[blue,line width=1.1pt](u13)--(P13);
\draw[blue,-{Latex[length=1.85mm,width=1.55mm]},thick]($(u13)!.28!(P13)$)--($(u13)!.64!(P13)$);
\draw[blue,line width=1.1pt](P13)--(U13);
\draw[blue,-{Latex[length=1.85mm,width=1.55mm]},thick]($(P13)!.28!(U13)$)--($(P13)!.64!(U13)$);
\draw[blue,line width=1.1pt](T14)--(v13);
\draw[blue,-{Latex[length=1.85mm,width=1.55mm]},thick]($(T14)!.28!(v13)$)--($(T14)!.64!(v13)$);
\draw[blue,line width=1.1pt](v13)--(V13);
\draw[blue,-{Latex[length=1.85mm,width=1.55mm]},thick]($(v13)!.28!(V13)$)--($(v13)!.64!(V13)$);
\filldraw[draw=ink,fill=white,line width=.55pt](T12)circle(0.9462mm);
\filldraw[draw=ink,fill=ink,line width=.55pt](T13)circle(1.254mm);
\filldraw[draw=ink,fill=white,line width=.55pt](T14)circle(0.9462mm);
\filldraw[draw=ink,fill=white,line width=.55pt](u13)circle(0.9462mm);
\filldraw[draw=ink,fill=white,line width=.55pt](P13)circle(0.9462mm);
\filldraw[draw=ink,fill=ink,line width=.55pt](U13)circle(1.254mm);
\draw[red,line width=1.3pt](U13)circle(2.109mm);
\filldraw[draw=ink,fill=ink,line width=.55pt](V13)circle(1.254mm);
\filldraw[draw=ink,fill=white,line width=.55pt](v13)circle(0.9462mm);
\node[font=\scriptsize,inner sep=0pt] at (0,0.71){$T_{12}$};
\node[font=\scriptsize,inner sep=0pt] at (1,-0.71){$T_{13}$};
\node[font=\scriptsize,inner sep=0pt] at (2,0.71){$T_{14}$};
\node[font=\scriptsize,inner sep=0pt] at (0.06,1.00){$U_{0}$};
\node[font=\scriptsize,inner sep=0pt] at (0.19,1.25){$P$};
\node[font=\scriptsize,inner sep=0pt] at (0.52,1.71){$U_{1}$};
\node[font=\scriptsize,inner sep=0pt] at (1.48,1.71){$V_{1}$};
\node[font=\scriptsize,inner sep=0pt] at (1.94,1.00){$V_{0}$};
\end{tikzpicture}\hspace{1.2cm}\begin{tikzpicture}[x=2.79cm,y=1.42cm]
\coordinate (T12) at (0,0.45);
\coordinate (T13) at (1,-0.45);
\coordinate (T14) at (2,0.45);
\coordinate (u13) at (0.24,0.76);
\coordinate (P13) at (0.42,1.1);
\coordinate (U13) at (0.69,1.46);
\coordinate (V13) at (1.31,1.46);
\coordinate (v13) at (1.76,0.76);
\draw[ink,line width=0.66pt](T12)--(T13);
\draw[ink,line width=0.66pt](T13)--(T14);
\draw[ink,line width=0.66pt](u13)--(v13);
\draw[ink,line width=0.66pt](P13)--(v13);
\draw[ink,line width=0.66pt](P13)--(V13);
\draw[ink,line width=0.66pt](U13)--(V13);
\draw[blue,line width=1.1pt](T12)--(u13);
\draw[blue,-{Latex[length=1.85mm,width=1.55mm]},thick]($(T12)!.28!(u13)$)--($(T12)!.64!(u13)$);
\draw[blue,line width=1.1pt](u13)--(P13);
\draw[blue,-{Latex[length=1.85mm,width=1.55mm]},thick]($(u13)!.28!(P13)$)--($(u13)!.64!(P13)$);
\draw[blue,line width=1.1pt](P13)--(U13);
\draw[blue,-{Latex[length=1.85mm,width=1.55mm]},thick]($(P13)!.28!(U13)$)--($(P13)!.64!(U13)$);
\draw[blue,line width=1.1pt](T14)--(v13);
\draw[blue,-{Latex[length=1.85mm,width=1.55mm]},thick]($(T14)!.28!(v13)$)--($(T14)!.64!(v13)$);
\draw[blue,line width=1.1pt](v13)--(V13);
\draw[blue,-{Latex[length=1.85mm,width=1.55mm]},thick]($(v13)!.28!(V13)$)--($(v13)!.64!(V13)$);
\filldraw[draw=ink,fill=white,line width=.55pt](T12)circle(0.9462mm);
\filldraw[draw=ink,fill=ink,line width=.55pt](T13)circle(1.254mm);
\filldraw[draw=ink,fill=white,line width=.55pt](T14)circle(0.9462mm);
\filldraw[draw=ink,fill=white,line width=.55pt](u13)circle(0.9462mm);
\filldraw[draw=ink,fill=white,line width=.55pt](P13)circle(0.9462mm);
\filldraw[draw=ink,fill=ink,line width=.55pt](U13)circle(1.254mm);
\filldraw[draw=ink,fill=ink,line width=.55pt](V13)circle(1.254mm);
\draw[red,line width=1.3pt](V13)circle(2.109mm);
\filldraw[draw=ink,fill=white,line width=.55pt](v13)circle(0.9462mm);
\node[font=\scriptsize,inner sep=0pt] at (0,0.71){$T_{12}$};
\node[font=\scriptsize,inner sep=0pt] at (1,-0.71){$T_{13}$};
\node[font=\scriptsize,inner sep=0pt] at (2,0.71){$T_{14}$};
\node[font=\scriptsize,inner sep=0pt] at (0.06,1.00){$U_{0}$};
\node[font=\scriptsize,inner sep=0pt] at (0.19,1.25){$P$};
\node[font=\scriptsize,inner sep=0pt] at (0.52,1.71){$U_{1}$};
\node[font=\scriptsize,inner sep=0pt] at (1.48,1.71){$V_{1}$};
\node[font=\scriptsize,inner sep=0pt] at (1.94,1.00){$V_{0}$};
\end{tikzpicture}}

\paragraph{Turn a score test into a payment.}
For a threshold $t(e)$ and a constant $K$ to be chosen, set
\begin{equation}\label{eq:potential}
 c(e,x)=K+p(x)+t(e),\qquad Q=K+\sum_{\text{all dots }v}p(v).
\end{equation}
Use this formula to set the initial budget. A paid step $x\to z$
changes the budget by $p(z)-p(x)$ and moves just that dot.
A free step changes neither the budget nor the dots. Thus the
formula persists. With the agent at $x$, subtract $K+p(x)$
from both sides of the payment test to obtain
\[
          Q\ge c(e,x)\quad\Longleftrightarrow\quad S\ge t(e).
\]
A paid step leaves all external dots fixed, so it cannot change $S$.

\begin{lemma}[The marker]\label{lem:marker}
There is one external dot inside each switch and just one other
external dot, called the \emph{marker}. It lies at a centre in
the row opposite the agent.
\end{lemma}
\begin{proof}
This holds initially. Paid moves stay in one row and move only
the agent's dot. On a free step the agent moves onto the destination dot,
leaving its old dot external. Inside a
switch this exchanges two dots of the same switch. On the zigzag
it exchanges the two centre dots and changes rows. These are all
the ordinary edges.
\end{proof}
For example, just before turn~9 in \figref{sixturns}, the
agent's dot is at $T_8$. The marker at $T_9$ contributes $F$.
After the read the agent stands at $T_{10}$. Stepping to $T_9$
leaves $T_{10}$ as the new marker. Both centres have value $F$,
so this exchange leaves $S$ unchanged. We set the values of all
interior centres this way below.

In particular, walking a long way inside one row leaves the
marker in place. Only a zigzag step can change its position.

\subsection{Reading, writing and setting the costs}\label{sec:read}

First follow the intended moves without considering affordability.
We will then derive prices that allow writing when the marker is at
an end and prevent it when the marker is in the interior.

\paragraph{Read a one.}
Turn 13 represents $2\to6$. The dot at $V_1$ records one.
In \figref{readone} the ring starts at $T_{12}$. The highlighted edge in each
panel is the next edge to traverse. On a paid step the agent
moves against the arrow and reverses it.

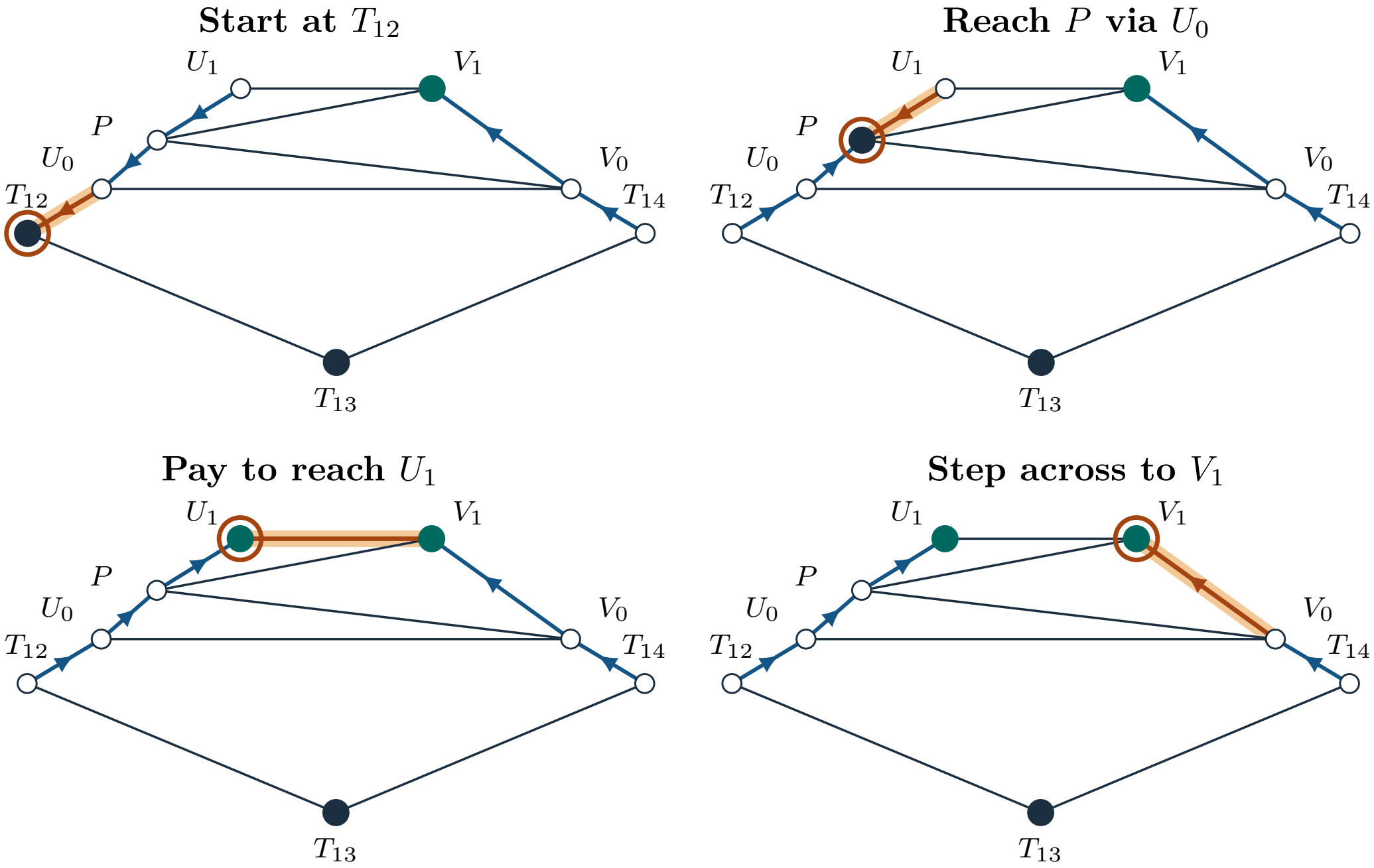
\illustration{readone}{Reading the upper switch for $2\to6$.
The marker at $T_{13}$ stays put. Only the match changes which
dot of this switch is external.}{
\pairtitles{Start at $T_{12}$}{Reach $P$ via $U_0$}
\begin{tikzpicture}[x=3.078512cm,y=1.43cm]
\coordinate (T12) at (0,0.45);
\coordinate (T13) at (1,-0.45);
\coordinate (T14) at (2,0.45);
\coordinate (u13) at (0.24,0.76);
\coordinate (P13) at (0.42,1.1);
\coordinate (U13) at (0.69,1.46);
\coordinate (V13) at (1.31,1.46);
\coordinate (v13) at (1.76,0.76);
\draw[gold!46,line width=4.7pt,line cap=round] (T12)--(u13);
\draw[ink,line width=0.66pt](T12)--(T13);
\draw[ink,line width=0.66pt](T13)--(T14);
\draw[ink,line width=0.66pt](u13)--(v13);
\draw[ink,line width=0.66pt](P13)--(v13);
\draw[ink,line width=0.66pt](P13)--(V13);
\draw[ink,line width=0.66pt](U13)--(V13);
\draw[red,line width=1.3pt](u13)--(T12);
\draw[red,-{Latex[length=1.95mm,width=1.7mm]},thick]($(u13)!.28!(T12)$)--($(u13)!.64!(T12)$);
\draw[blue,line width=1.1pt](P13)--(u13);
\draw[blue,-{Latex[length=1.95mm,width=1.7mm]},thick]($(P13)!.28!(u13)$)--($(P13)!.64!(u13)$);
\draw[blue,line width=1.1pt](U13)--(P13);
\draw[blue,-{Latex[length=1.95mm,width=1.7mm]},thick]($(U13)!.28!(P13)$)--($(U13)!.64!(P13)$);
\draw[blue,line width=1.1pt](T14)--(v13);
\draw[blue,-{Latex[length=1.95mm,width=1.7mm]},thick]($(T14)!.28!(v13)$)--($(T14)!.64!(v13)$);
\draw[blue,line width=1.1pt](v13)--(V13);
\draw[blue,-{Latex[length=1.95mm,width=1.7mm]},thick]($(v13)!.28!(V13)$)--($(v13)!.64!(V13)$);
\filldraw[draw=ink,fill=ink,line width=.55pt](T12)circle(1.254mm);
\draw[red,line width=1.3pt](T12)circle(2.109mm);
\filldraw[draw=ink,fill=ink,line width=.55pt](T13)circle(1.254mm);
\filldraw[draw=ink,fill=white,line width=.55pt](T14)circle(0.9462mm);
\filldraw[draw=ink,fill=white,line width=.55pt](u13)circle(0.9462mm);
\filldraw[draw=ink,fill=white,line width=.55pt](P13)circle(0.9462mm);
\filldraw[draw=ink,fill=white,line width=.55pt](U13)circle(0.9462mm);
\filldraw[draw=sea,fill=sea,line width=.55pt](V13)circle(1.254mm);
\filldraw[draw=ink,fill=white,line width=.55pt](v13)circle(0.9462mm);
\node[font=\scriptsize,inner sep=0pt] at (0,0.71){$T_{12}$};
\node[font=\scriptsize,inner sep=0pt] at (1,-0.71){$T_{13}$};
\node[font=\scriptsize,inner sep=0pt] at (2,0.71){$T_{14}$};
\node[font=\scriptsize,inner sep=0pt] at (0.1,0.97){$U_{0}$};
\node[font=\scriptsize,inner sep=0pt] at (0.24,1.2){$P$};
\node[font=\scriptsize,inner sep=0pt] at (0.57,1.64){$U_{1}$};
\node[font=\scriptsize,inner sep=0pt] at (1.43,1.64){$V_{1}$};
\node[font=\scriptsize,inner sep=0pt] at (1.9,0.97){$V_{0}$};
\end{tikzpicture}\hspace{.42cm}\begin{tikzpicture}[x=3.078512cm,y=1.43cm]
\coordinate (T12) at (0,0.45);
\coordinate (T13) at (1,-0.45);
\coordinate (T14) at (2,0.45);
\coordinate (u13) at (0.24,0.76);
\coordinate (P13) at (0.42,1.1);
\coordinate (U13) at (0.69,1.46);
\coordinate (V13) at (1.31,1.46);
\coordinate (v13) at (1.76,0.76);
\draw[gold!46,line width=4.7pt,line cap=round] (P13)--(U13);
\draw[ink,line width=0.66pt](T12)--(T13);
\draw[ink,line width=0.66pt](T13)--(T14);
\draw[ink,line width=0.66pt](u13)--(v13);
\draw[ink,line width=0.66pt](P13)--(v13);
\draw[ink,line width=0.66pt](P13)--(V13);
\draw[ink,line width=0.66pt](U13)--(V13);
\draw[blue,line width=1.1pt](T12)--(u13);
\draw[blue,-{Latex[length=1.95mm,width=1.7mm]},thick]($(T12)!.28!(u13)$)--($(T12)!.64!(u13)$);
\draw[blue,line width=1.1pt](u13)--(P13);
\draw[blue,-{Latex[length=1.95mm,width=1.7mm]},thick]($(u13)!.28!(P13)$)--($(u13)!.64!(P13)$);
\draw[red,line width=1.3pt](U13)--(P13);
\draw[red,-{Latex[length=1.95mm,width=1.7mm]},thick]($(U13)!.28!(P13)$)--($(U13)!.64!(P13)$);
\draw[blue,line width=1.1pt](T14)--(v13);
\draw[blue,-{Latex[length=1.95mm,width=1.7mm]},thick]($(T14)!.28!(v13)$)--($(T14)!.64!(v13)$);
\draw[blue,line width=1.1pt](v13)--(V13);
\draw[blue,-{Latex[length=1.95mm,width=1.7mm]},thick]($(v13)!.28!(V13)$)--($(v13)!.64!(V13)$);
\filldraw[draw=ink,fill=white,line width=.55pt](T12)circle(0.9462mm);
\filldraw[draw=ink,fill=ink,line width=.55pt](T13)circle(1.254mm);
\filldraw[draw=ink,fill=white,line width=.55pt](T14)circle(0.9462mm);
\filldraw[draw=ink,fill=white,line width=.55pt](u13)circle(0.9462mm);
\filldraw[draw=ink,fill=ink,line width=.55pt](P13)circle(1.254mm);
\draw[red,line width=1.3pt](P13)circle(2.109mm);
\filldraw[draw=ink,fill=white,line width=.55pt](U13)circle(0.9462mm);
\filldraw[draw=sea,fill=sea,line width=.55pt](V13)circle(1.254mm);
\filldraw[draw=ink,fill=white,line width=.55pt](v13)circle(0.9462mm);
\node[font=\scriptsize,inner sep=0pt] at (0,0.71){$T_{12}$};
\node[font=\scriptsize,inner sep=0pt] at (1,-0.71){$T_{13}$};
\node[font=\scriptsize,inner sep=0pt] at (2,0.71){$T_{14}$};
\node[font=\scriptsize,inner sep=0pt] at (0.1,0.97){$U_{0}$};
\node[font=\scriptsize,inner sep=0pt] at (0.24,1.2){$P$};
\node[font=\scriptsize,inner sep=0pt] at (0.57,1.64){$U_{1}$};
\node[font=\scriptsize,inner sep=0pt] at (1.43,1.64){$V_{1}$};
\node[font=\scriptsize,inner sep=0pt] at (1.9,0.97){$V_{0}$};
\end{tikzpicture}
\par\medskip
\pairtitles{Pay to reach $U_1$}{Step across to $V_1$}
\begin{tikzpicture}[x=3.078512cm,y=1.43cm]
\coordinate (T12) at (0,0.45);
\coordinate (T13) at (1,-0.45);
\coordinate (T14) at (2,0.45);
\coordinate (u13) at (0.24,0.76);
\coordinate (P13) at (0.42,1.1);
\coordinate (U13) at (0.69,1.46);
\coordinate (V13) at (1.31,1.46);
\coordinate (v13) at (1.76,0.76);
\draw[gold!46,line width=4.7pt,line cap=round] (U13)--(V13);
\draw[ink,line width=0.66pt](T12)--(T13);
\draw[ink,line width=0.66pt](T13)--(T14);
\draw[ink,line width=0.66pt](u13)--(v13);
\draw[ink,line width=0.66pt](P13)--(v13);
\draw[ink,line width=0.66pt](P13)--(V13);
\draw[red,line width=1.3pt](U13)--(V13);
\draw[blue,line width=1.1pt](T12)--(u13);
\draw[blue,-{Latex[length=1.95mm,width=1.7mm]},thick]($(T12)!.28!(u13)$)--($(T12)!.64!(u13)$);
\draw[blue,line width=1.1pt](u13)--(P13);
\draw[blue,-{Latex[length=1.95mm,width=1.7mm]},thick]($(u13)!.28!(P13)$)--($(u13)!.64!(P13)$);
\draw[blue,line width=1.1pt](P13)--(U13);
\draw[blue,-{Latex[length=1.95mm,width=1.7mm]},thick]($(P13)!.28!(U13)$)--($(P13)!.64!(U13)$);
\draw[blue,line width=1.1pt](T14)--(v13);
\draw[blue,-{Latex[length=1.95mm,width=1.7mm]},thick]($(T14)!.28!(v13)$)--($(T14)!.64!(v13)$);
\draw[blue,line width=1.1pt](v13)--(V13);
\draw[blue,-{Latex[length=1.95mm,width=1.7mm]},thick]($(v13)!.28!(V13)$)--($(v13)!.64!(V13)$);
\filldraw[draw=ink,fill=white,line width=.55pt](T12)circle(0.9462mm);
\filldraw[draw=ink,fill=ink,line width=.55pt](T13)circle(1.254mm);
\filldraw[draw=ink,fill=white,line width=.55pt](T14)circle(0.9462mm);
\filldraw[draw=ink,fill=white,line width=.55pt](u13)circle(0.9462mm);
\filldraw[draw=ink,fill=white,line width=.55pt](P13)circle(0.9462mm);
\filldraw[draw=sea,fill=sea,line width=.55pt](U13)circle(1.254mm);
\draw[red,line width=1.3pt](U13)circle(2.109mm);
\filldraw[draw=sea,fill=sea,line width=.55pt](V13)circle(1.254mm);
\filldraw[draw=ink,fill=white,line width=.55pt](v13)circle(0.9462mm);
\node[font=\scriptsize,inner sep=0pt] at (0,0.71){$T_{12}$};
\node[font=\scriptsize,inner sep=0pt] at (1,-0.71){$T_{13}$};
\node[font=\scriptsize,inner sep=0pt] at (2,0.71){$T_{14}$};
\node[font=\scriptsize,inner sep=0pt] at (0.1,0.97){$U_{0}$};
\node[font=\scriptsize,inner sep=0pt] at (0.24,1.2){$P$};
\node[font=\scriptsize,inner sep=0pt] at (0.57,1.64){$U_{1}$};
\node[font=\scriptsize,inner sep=0pt] at (1.43,1.64){$V_{1}$};
\node[font=\scriptsize,inner sep=0pt] at (1.9,0.97){$V_{0}$};
\end{tikzpicture}\hspace{.42cm}\begin{tikzpicture}[x=3.078512cm,y=1.43cm]
\coordinate (T12) at (0,0.45);
\coordinate (T13) at (1,-0.45);
\coordinate (T14) at (2,0.45);
\coordinate (u13) at (0.24,0.76);
\coordinate (P13) at (0.42,1.1);
\coordinate (U13) at (0.69,1.46);
\coordinate (V13) at (1.31,1.46);
\coordinate (v13) at (1.76,0.76);
\draw[gold!46,line width=4.7pt,line cap=round] (V13)--(v13);
\draw[ink,line width=0.66pt](T12)--(T13);
\draw[ink,line width=0.66pt](T13)--(T14);
\draw[ink,line width=0.66pt](u13)--(v13);
\draw[ink,line width=0.66pt](P13)--(v13);
\draw[ink,line width=0.66pt](P13)--(V13);
\draw[ink,line width=0.66pt](U13)--(V13);
\draw[blue,line width=1.1pt](T12)--(u13);
\draw[blue,-{Latex[length=1.95mm,width=1.7mm]},thick]($(T12)!.28!(u13)$)--($(T12)!.64!(u13)$);
\draw[blue,line width=1.1pt](u13)--(P13);
\draw[blue,-{Latex[length=1.95mm,width=1.7mm]},thick]($(u13)!.28!(P13)$)--($(u13)!.64!(P13)$);
\draw[blue,line width=1.1pt](P13)--(U13);
\draw[blue,-{Latex[length=1.95mm,width=1.7mm]},thick]($(P13)!.28!(U13)$)--($(P13)!.64!(U13)$);
\draw[blue,line width=1.1pt](T14)--(v13);
\draw[blue,-{Latex[length=1.95mm,width=1.7mm]},thick]($(T14)!.28!(v13)$)--($(T14)!.64!(v13)$);
\draw[red,line width=1.3pt](v13)--(V13);
\draw[red,-{Latex[length=1.95mm,width=1.7mm]},thick]($(v13)!.28!(V13)$)--($(v13)!.64!(V13)$);
\filldraw[draw=ink,fill=white,line width=.55pt](T12)circle(0.9462mm);
\filldraw[draw=ink,fill=ink,line width=.55pt](T13)circle(1.254mm);
\filldraw[draw=ink,fill=white,line width=.55pt](T14)circle(0.9462mm);
\filldraw[draw=ink,fill=white,line width=.55pt](u13)circle(0.9462mm);
\filldraw[draw=ink,fill=white,line width=.55pt](P13)circle(0.9462mm);
\filldraw[draw=sea,fill=sea,line width=.55pt](U13)circle(1.254mm);
\filldraw[draw=sea,fill=sea,line width=.55pt](V13)circle(1.254mm);
\draw[red,line width=1.3pt](V13)circle(2.109mm);
\filldraw[draw=ink,fill=white,line width=.55pt](v13)circle(0.9462mm);
\node[font=\scriptsize,inner sep=0pt] at (0,0.71){$T_{12}$};
\node[font=\scriptsize,inner sep=0pt] at (1,-0.71){$T_{13}$};
\node[font=\scriptsize,inner sep=0pt] at (2,0.71){$T_{14}$};
\node[font=\scriptsize,inner sep=0pt] at (0.1,0.97){$U_{0}$};
\node[font=\scriptsize,inner sep=0pt] at (0.24,1.2){$P$};
\node[font=\scriptsize,inner sep=0pt] at (0.57,1.64){$U_{1}$};
\node[font=\scriptsize,inner sep=0pt] at (1.43,1.64){$V_{1}$};
\node[font=\scriptsize,inner sep=0pt] at (1.9,0.97){$V_{0}$};
\end{tikzpicture}}

At $U_0$ the agent cannot take $U_0V_0$, since $V_0$ has no
dot. It continues to $P$, pays at $PU_1$, then takes the free
match $U_1V_1$. It leaves a dot at $U_1$, still recording one,
and carries the other dot via $V_0$ to $T_{14}$.

In general the intended routes from $A$ to $B$ are
\[
\begin{array}{cl}
 0 & A,\ U_0,\ V_0,\ B,\\
 1 & A,\ U_0,\ P,\ U_1,\ V_1,\ V_0,\ B .
\end{array}
\]
In either case $U_s$ replaces $V_s$ among the external dots.
Reading from the other direction reverses the route. An empty
turn simply uses $A,G,B$.

The free edge $PV_1$ appears to bypass the payment. We first
show how the agent uses this edge to write a mark. We then
choose costs that prevent it from using the same edge as a
shortcut during a check.

\paragraph{Writing the first mark.}
Start at $T_1$ with every mark off. The marker is at $T_0$.
To mark address $2$, we must reach the second lower switch,
turn~4. First read past the zero in turn~2 by taking
$T_1,U_0,V_0,T_3$. This leaves the first bit at zero.

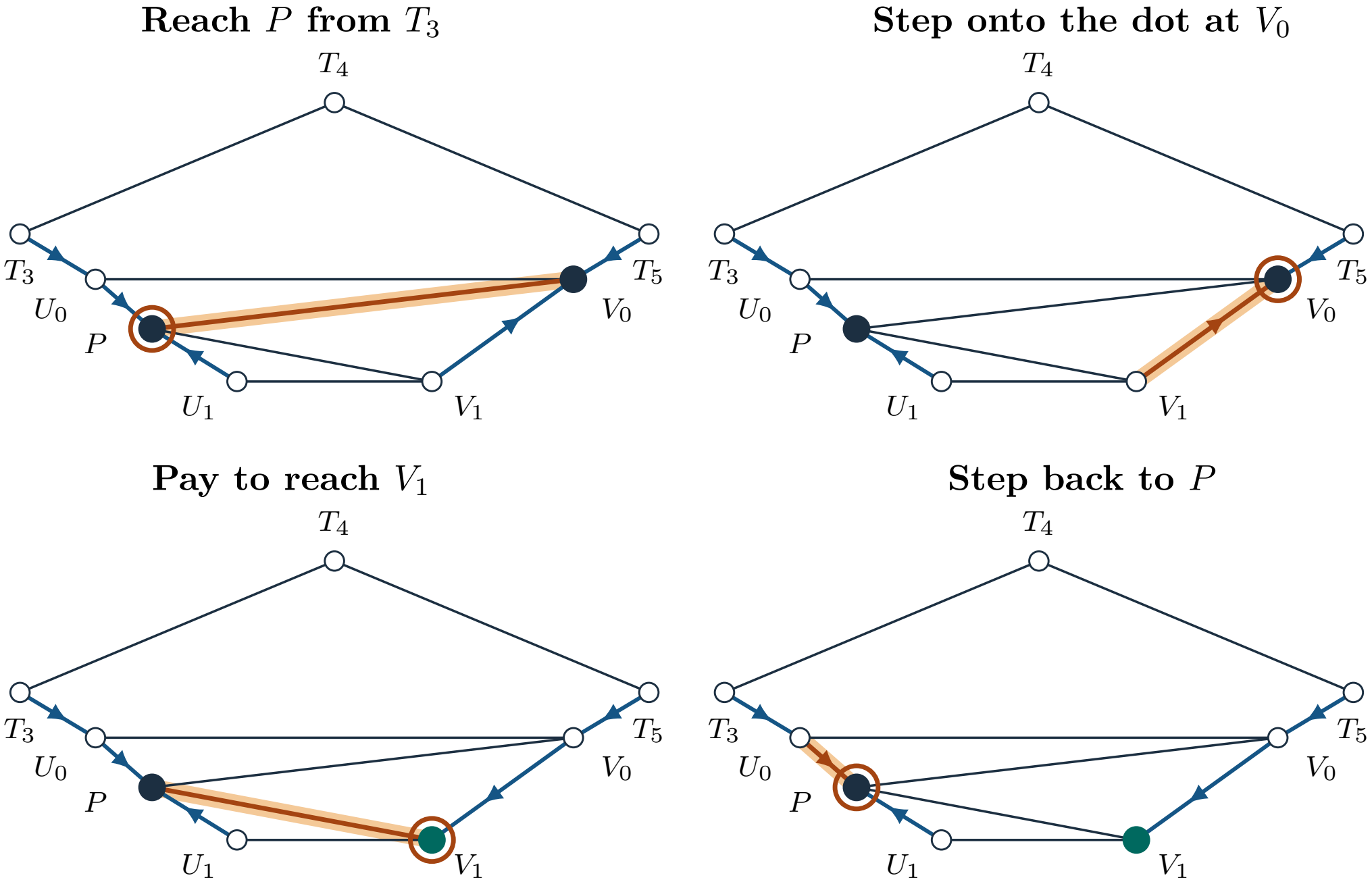
\illustration{writeone}{Writing the mark at address $2$.
The centre $T_4$ has no dot. The marker stays at $T_0$, outside
the picture. Only the weighted step $V_0\to V_1$ changes an
arrow during the three-step loop.}{
\pairtitles{Reach $P$ from $T_3$}{Step onto the dot at $V_0$}
\begin{tikzpicture}[x=3.078512cm,y=1.43cm]
\coordinate (T3) at (0,-0.45);
\coordinate (T4) at (1,0.45);
\coordinate (T5) at (2,-0.45);
\coordinate (u4) at (0.24,-0.76);
\coordinate (P4) at (0.42,-1.1);
\coordinate (U4) at (0.69,-1.46);
\coordinate (V4) at (1.31,-1.46);
\coordinate (v4) at (1.76,-0.76);
\draw[gold!46,line width=4.7pt,line cap=round] (P4)--(v4);
\draw[ink,line width=0.66pt](T3)--(T4);
\draw[ink,line width=0.66pt](T4)--(T5);
\draw[ink,line width=0.66pt](u4)--(v4);
\draw[red,line width=1.3pt](P4)--(v4);
\draw[ink,line width=0.66pt](P4)--(V4);
\draw[ink,line width=0.66pt](U4)--(V4);
\draw[blue,line width=1.1pt](T3)--(u4);
\draw[blue,-{Latex[length=1.95mm,width=1.7mm]},thick]($(T3)!.28!(u4)$)--($(T3)!.64!(u4)$);
\draw[blue,line width=1.1pt](u4)--(P4);
\draw[blue,-{Latex[length=1.95mm,width=1.7mm]},thick]($(u4)!.28!(P4)$)--($(u4)!.64!(P4)$);
\draw[blue,line width=1.1pt](U4)--(P4);
\draw[blue,-{Latex[length=1.95mm,width=1.7mm]},thick]($(U4)!.28!(P4)$)--($(U4)!.64!(P4)$);
\draw[blue,line width=1.1pt](T5)--(v4);
\draw[blue,-{Latex[length=1.95mm,width=1.7mm]},thick]($(T5)!.28!(v4)$)--($(T5)!.64!(v4)$);
\draw[blue,line width=1.1pt](V4)--(v4);
\draw[blue,-{Latex[length=1.95mm,width=1.7mm]},thick]($(V4)!.28!(v4)$)--($(V4)!.64!(v4)$);
\filldraw[draw=ink,fill=white,line width=.55pt](T3)circle(0.9462mm);
\filldraw[draw=ink,fill=white,line width=.55pt](T4)circle(0.9462mm);
\filldraw[draw=ink,fill=white,line width=.55pt](T5)circle(0.9462mm);
\filldraw[draw=ink,fill=white,line width=.55pt](u4)circle(0.9462mm);
\filldraw[draw=ink,fill=ink,line width=.55pt](P4)circle(1.254mm);
\draw[red,line width=1.3pt](P4)circle(2.109mm);
\filldraw[draw=ink,fill=white,line width=.55pt](U4)circle(0.9462mm);
\filldraw[draw=ink,fill=white,line width=.55pt](V4)circle(0.9462mm);
\filldraw[draw=ink,fill=ink,line width=.55pt](v4)circle(1.254mm);
\node[font=\scriptsize,inner sep=0pt] at (0,-0.71){$T_{3}$};
\node[font=\scriptsize,inner sep=0pt] at (1,0.71){$T_{4}$};
\node[font=\scriptsize,inner sep=0pt] at (2,-0.71){$T_{5}$};
\node[font=\scriptsize,inner sep=0pt] at (0.1,-0.97){$U_{0}$};
\node[font=\scriptsize,inner sep=0pt] at (0.24,-1.2){$P$};
\node[font=\scriptsize,inner sep=0pt] at (0.57,-1.64){$U_{1}$};
\node[font=\scriptsize,inner sep=0pt] at (1.43,-1.64){$V_{1}$};
\node[font=\scriptsize,inner sep=0pt] at (1.9,-0.97){$V_{0}$};
\end{tikzpicture}\hspace{.42cm}\begin{tikzpicture}[x=3.078512cm,y=1.43cm]
\coordinate (T3) at (0,-0.45);
\coordinate (T4) at (1,0.45);
\coordinate (T5) at (2,-0.45);
\coordinate (u4) at (0.24,-0.76);
\coordinate (P4) at (0.42,-1.1);
\coordinate (U4) at (0.69,-1.46);
\coordinate (V4) at (1.31,-1.46);
\coordinate (v4) at (1.76,-0.76);
\draw[gold!46,line width=4.7pt,line cap=round] (v4)--(V4);
\draw[ink,line width=0.66pt](T3)--(T4);
\draw[ink,line width=0.66pt](T4)--(T5);
\draw[ink,line width=0.66pt](u4)--(v4);
\draw[ink,line width=0.66pt](P4)--(v4);
\draw[ink,line width=0.66pt](P4)--(V4);
\draw[ink,line width=0.66pt](U4)--(V4);
\draw[blue,line width=1.1pt](T3)--(u4);
\draw[blue,-{Latex[length=1.95mm,width=1.7mm]},thick]($(T3)!.28!(u4)$)--($(T3)!.64!(u4)$);
\draw[blue,line width=1.1pt](u4)--(P4);
\draw[blue,-{Latex[length=1.95mm,width=1.7mm]},thick]($(u4)!.28!(P4)$)--($(u4)!.64!(P4)$);
\draw[blue,line width=1.1pt](U4)--(P4);
\draw[blue,-{Latex[length=1.95mm,width=1.7mm]},thick]($(U4)!.28!(P4)$)--($(U4)!.64!(P4)$);
\draw[blue,line width=1.1pt](T5)--(v4);
\draw[blue,-{Latex[length=1.95mm,width=1.7mm]},thick]($(T5)!.28!(v4)$)--($(T5)!.64!(v4)$);
\draw[red,line width=1.3pt](V4)--(v4);
\draw[red,-{Latex[length=1.95mm,width=1.7mm]},thick]($(V4)!.28!(v4)$)--($(V4)!.64!(v4)$);
\filldraw[draw=ink,fill=white,line width=.55pt](T3)circle(0.9462mm);
\filldraw[draw=ink,fill=white,line width=.55pt](T4)circle(0.9462mm);
\filldraw[draw=ink,fill=white,line width=.55pt](T5)circle(0.9462mm);
\filldraw[draw=ink,fill=white,line width=.55pt](u4)circle(0.9462mm);
\filldraw[draw=ink,fill=ink,line width=.55pt](P4)circle(1.254mm);
\filldraw[draw=ink,fill=white,line width=.55pt](U4)circle(0.9462mm);
\filldraw[draw=ink,fill=white,line width=.55pt](V4)circle(0.9462mm);
\filldraw[draw=ink,fill=ink,line width=.55pt](v4)circle(1.254mm);
\draw[red,line width=1.3pt](v4)circle(2.109mm);
\node[font=\scriptsize,inner sep=0pt] at (0,-0.71){$T_{3}$};
\node[font=\scriptsize,inner sep=0pt] at (1,0.71){$T_{4}$};
\node[font=\scriptsize,inner sep=0pt] at (2,-0.71){$T_{5}$};
\node[font=\scriptsize,inner sep=0pt] at (0.1,-0.97){$U_{0}$};
\node[font=\scriptsize,inner sep=0pt] at (0.24,-1.2){$P$};
\node[font=\scriptsize,inner sep=0pt] at (0.57,-1.64){$U_{1}$};
\node[font=\scriptsize,inner sep=0pt] at (1.43,-1.64){$V_{1}$};
\node[font=\scriptsize,inner sep=0pt] at (1.9,-0.97){$V_{0}$};
\end{tikzpicture}
\par\medskip
\pairtitles{Pay to reach $V_1$}{Step back to $P$}
\begin{tikzpicture}[x=3.078512cm,y=1.43cm]
\coordinate (T3) at (0,-0.45);
\coordinate (T4) at (1,0.45);
\coordinate (T5) at (2,-0.45);
\coordinate (u4) at (0.24,-0.76);
\coordinate (P4) at (0.42,-1.1);
\coordinate (U4) at (0.69,-1.46);
\coordinate (V4) at (1.31,-1.46);
\coordinate (v4) at (1.76,-0.76);
\draw[gold!46,line width=4.7pt,line cap=round] (V4)--(P4);
\draw[ink,line width=0.66pt](T3)--(T4);
\draw[ink,line width=0.66pt](T4)--(T5);
\draw[ink,line width=0.66pt](u4)--(v4);
\draw[ink,line width=0.66pt](P4)--(v4);
\draw[red,line width=1.3pt](P4)--(V4);
\draw[ink,line width=0.66pt](U4)--(V4);
\draw[blue,line width=1.1pt](T3)--(u4);
\draw[blue,-{Latex[length=1.95mm,width=1.7mm]},thick]($(T3)!.28!(u4)$)--($(T3)!.64!(u4)$);
\draw[blue,line width=1.1pt](u4)--(P4);
\draw[blue,-{Latex[length=1.95mm,width=1.7mm]},thick]($(u4)!.28!(P4)$)--($(u4)!.64!(P4)$);
\draw[blue,line width=1.1pt](U4)--(P4);
\draw[blue,-{Latex[length=1.95mm,width=1.7mm]},thick]($(U4)!.28!(P4)$)--($(U4)!.64!(P4)$);
\draw[blue,line width=1.1pt](T5)--(v4);
\draw[blue,-{Latex[length=1.95mm,width=1.7mm]},thick]($(T5)!.28!(v4)$)--($(T5)!.64!(v4)$);
\draw[blue,line width=1.1pt](v4)--(V4);
\draw[blue,-{Latex[length=1.95mm,width=1.7mm]},thick]($(v4)!.28!(V4)$)--($(v4)!.64!(V4)$);
\filldraw[draw=ink,fill=white,line width=.55pt](T3)circle(0.9462mm);
\filldraw[draw=ink,fill=white,line width=.55pt](T4)circle(0.9462mm);
\filldraw[draw=ink,fill=white,line width=.55pt](T5)circle(0.9462mm);
\filldraw[draw=ink,fill=white,line width=.55pt](u4)circle(0.9462mm);
\filldraw[draw=ink,fill=ink,line width=.55pt](P4)circle(1.254mm);
\filldraw[draw=ink,fill=white,line width=.55pt](U4)circle(0.9462mm);
\filldraw[draw=sea,fill=sea,line width=.55pt](V4)circle(1.254mm);
\draw[red,line width=1.3pt](V4)circle(2.109mm);
\filldraw[draw=ink,fill=white,line width=.55pt](v4)circle(0.9462mm);
\node[font=\scriptsize,inner sep=0pt] at (0,-0.71){$T_{3}$};
\node[font=\scriptsize,inner sep=0pt] at (1,0.71){$T_{4}$};
\node[font=\scriptsize,inner sep=0pt] at (2,-0.71){$T_{5}$};
\node[font=\scriptsize,inner sep=0pt] at (0.1,-0.97){$U_{0}$};
\node[font=\scriptsize,inner sep=0pt] at (0.24,-1.2){$P$};
\node[font=\scriptsize,inner sep=0pt] at (0.57,-1.64){$U_{1}$};
\node[font=\scriptsize,inner sep=0pt] at (1.43,-1.64){$V_{1}$};
\node[font=\scriptsize,inner sep=0pt] at (1.9,-0.97){$V_{0}$};
\end{tikzpicture}\hspace{.42cm}\begin{tikzpicture}[x=3.078512cm,y=1.43cm]
\coordinate (T3) at (0,-0.45);
\coordinate (T4) at (1,0.45);
\coordinate (T5) at (2,-0.45);
\coordinate (u4) at (0.24,-0.76);
\coordinate (P4) at (0.42,-1.1);
\coordinate (U4) at (0.69,-1.46);
\coordinate (V4) at (1.31,-1.46);
\coordinate (v4) at (1.76,-0.76);
\draw[gold!46,line width=4.7pt,line cap=round] (P4)--(u4);
\draw[ink,line width=0.66pt](T3)--(T4);
\draw[ink,line width=0.66pt](T4)--(T5);
\draw[ink,line width=0.66pt](u4)--(v4);
\draw[ink,line width=0.66pt](P4)--(v4);
\draw[ink,line width=0.66pt](P4)--(V4);
\draw[ink,line width=0.66pt](U4)--(V4);
\draw[blue,line width=1.1pt](T3)--(u4);
\draw[blue,-{Latex[length=1.95mm,width=1.7mm]},thick]($(T3)!.28!(u4)$)--($(T3)!.64!(u4)$);
\draw[red,line width=1.3pt](u4)--(P4);
\draw[red,-{Latex[length=1.95mm,width=1.7mm]},thick]($(u4)!.28!(P4)$)--($(u4)!.64!(P4)$);
\draw[blue,line width=1.1pt](U4)--(P4);
\draw[blue,-{Latex[length=1.95mm,width=1.7mm]},thick]($(U4)!.28!(P4)$)--($(U4)!.64!(P4)$);
\draw[blue,line width=1.1pt](T5)--(v4);
\draw[blue,-{Latex[length=1.95mm,width=1.7mm]},thick]($(T5)!.28!(v4)$)--($(T5)!.64!(v4)$);
\draw[blue,line width=1.1pt](v4)--(V4);
\draw[blue,-{Latex[length=1.95mm,width=1.7mm]},thick]($(v4)!.28!(V4)$)--($(v4)!.64!(V4)$);
\filldraw[draw=ink,fill=white,line width=.55pt](T3)circle(0.9462mm);
\filldraw[draw=ink,fill=white,line width=.55pt](T4)circle(0.9462mm);
\filldraw[draw=ink,fill=white,line width=.55pt](T5)circle(0.9462mm);
\filldraw[draw=ink,fill=white,line width=.55pt](u4)circle(0.9462mm);
\filldraw[draw=ink,fill=ink,line width=.55pt](P4)circle(1.254mm);
\draw[red,line width=1.3pt](P4)circle(2.109mm);
\filldraw[draw=ink,fill=white,line width=.55pt](U4)circle(0.9462mm);
\filldraw[draw=sea,fill=sea,line width=.55pt](V4)circle(1.254mm);
\filldraw[draw=ink,fill=white,line width=.55pt](v4)circle(0.9462mm);
\node[font=\scriptsize,inner sep=0pt] at (0,-0.71){$T_{3}$};
\node[font=\scriptsize,inner sep=0pt] at (1,0.71){$T_{4}$};
\node[font=\scriptsize,inner sep=0pt] at (2,-0.71){$T_{5}$};
\node[font=\scriptsize,inner sep=0pt] at (0.1,-0.97){$U_{0}$};
\node[font=\scriptsize,inner sep=0pt] at (0.24,-1.2){$P$};
\node[font=\scriptsize,inner sep=0pt] at (0.57,-1.64){$U_{1}$};
\node[font=\scriptsize,inner sep=0pt] at (1.43,-1.64){$V_{1}$};
\node[font=\scriptsize,inner sep=0pt] at (1.9,-0.97){$V_{0}$};
\end{tikzpicture}}

From $T_3$ approach $P$ via $U_0$ as in \figref{writeone}. The loop
\[
                  P,\ V_0,\ V_1,\ P
\]
leaves the agent at $P$ again but moves the other dot from
$V_0$ to $V_1$. The first free step leaves a dot at $P$,
which makes the last free step possible. Reverse the approach
all the way to $T_1$. The mark at $2$ remains.

To mark $8$, pass the first seven lower switches using their
current bits, walking through any intervening empty turns.
Write the bit and undo the approach. Now only $2$ and $8$
are marked. Reversing a writing walk erases its mark.

\paragraph{Deriving the costs.}
The writing loop leaves a dot at $P$ while the agent is
elsewhere. This gives us a way to control when the agent can
write. We give an external dot at $P$ a negative value large
enough in magnitude that only an end marker can offset it.

We first set the values needed for reading.

The marker at an interior centre must contribute $F$. Each
switch starts with an external $V_s$ and ends with an external
$U_s$. Set $p(V_s)$ to its initial contribution and $p(U_s)$
to that contribution plus its gain. Only the route for one uses
$PU_1$, so put the required threshold there.
\begin{center}
\begin{tabular}{@{}lrrr@{}}
\toprule
Switch & $p(V_1)$ & $p(U_1)$ & $t(PU_1)$\\\midrule
Arc $a\to b$ & $-w(a,b)$ & $-w(a,b)+M(b-a)$ & $Ma$\\
Mark at $b$ & $0$ & $1$ & $Mb$\\\bottomrule
\end{tabular}
\end{center}
Give $U_0,V_0$ and every empty middle vertex value zero.
Give $T_1,\ldots,T_m$ value $F$. Set $t(GT_{m+1})=MT+n-1$
on the last edge of the last empty turn. All other thresholds
are zero.

\paragraph{How much can the switches contribute?}
Write $D=\sum_{a\to b}(b-a)$ over \emph{all} word graph arcs.
Since $w(a,b)\le F<M$, each arc switch away from $P$ contributes
between $-M(b-a)$ and $M(b-a)$. The interior marker and all
marks together contribute at most $F+N=M-1$. Choose
\[
 K=\underbrace{MD}_{\text{all arc gains}}
   +\underbrace{MT+M}_{\text{more than the final threshold}} .
\]
We need the agent to be able to pay for a step from $P$,
even though leaving its dot there must be expensive.
Setting $p(P)=1-K$ achieves both aims. At $P$ the cost of
a paid step along $e$ is $K+p(P)+t(e)=1+t(e)$. If the
agent leaves by an ordinary edge, the dot left at $P$
contributes the full negative value $1-K$ to the score.

With an interior marker, even one external $P$ brings the score
down to at most $(M-1)+MD+(1-K)=-MT<0$. Further such dots
only decrease this upper bound. No paid step is possible.

Set $p(T_0)=p(T_{m+1})=2K$. With such a marker and at most
one external $P$, the score is at least
$2K+(1-K)-MD=MT+M+1$. This covers every threshold, including
the final one. In particular the write in \figref{writeone}
is affordable. Every vertex value is at least $1-K$, so all
costs in~\eqref{eq:potential} are positive.

At either prescribed configuration the budget is
$K+2K+F-W=3K$, since the word is a path. For our example
$D=36$, so $K=65(36+10+1)=3055$ and $3K=9165$. Writing a mark
does not change the budget on return to $T_1$ because
$p(V_0)=p(V_1)=0$ for a mark.

\paragraph{Check the numbers on one switch.}
For the arc $2\to6$, $w=26$ and the only nonzero threshold
is $130$. The two cost columns in each half give the prices at the ends,
in the order in which the vertices are named.
\begin{center}\small
\begin{tabular}{@{}lrr@{\qquad\quad}lrr@{}}
\toprule
Edge & First & Second & Edge & First & Second\\\midrule
$T_{12}U_0$ & $3110$ & $3055$ & $T_{14}V_0$ & $3110$ & $3055$\\
$U_0P$ & $3055$ & $1$ & $V_0V_1$ & $3055$ & $3029$\\
$PU_1$ & $131$ & $3419$ &&&\\\bottomrule
\end{tabular}
\end{center}

\subsection{One complete round trip}\label{sec:complete}

\paragraph{Why can't the agent just take the zigzag?}
After writing both marks the agent is at $T_1$ (\figref{firstcheck}). Of its two
zigzag neighbours only $T_0$ has a dot. The weighted path
containing $T_2$ points to the zero of the first upper switch.
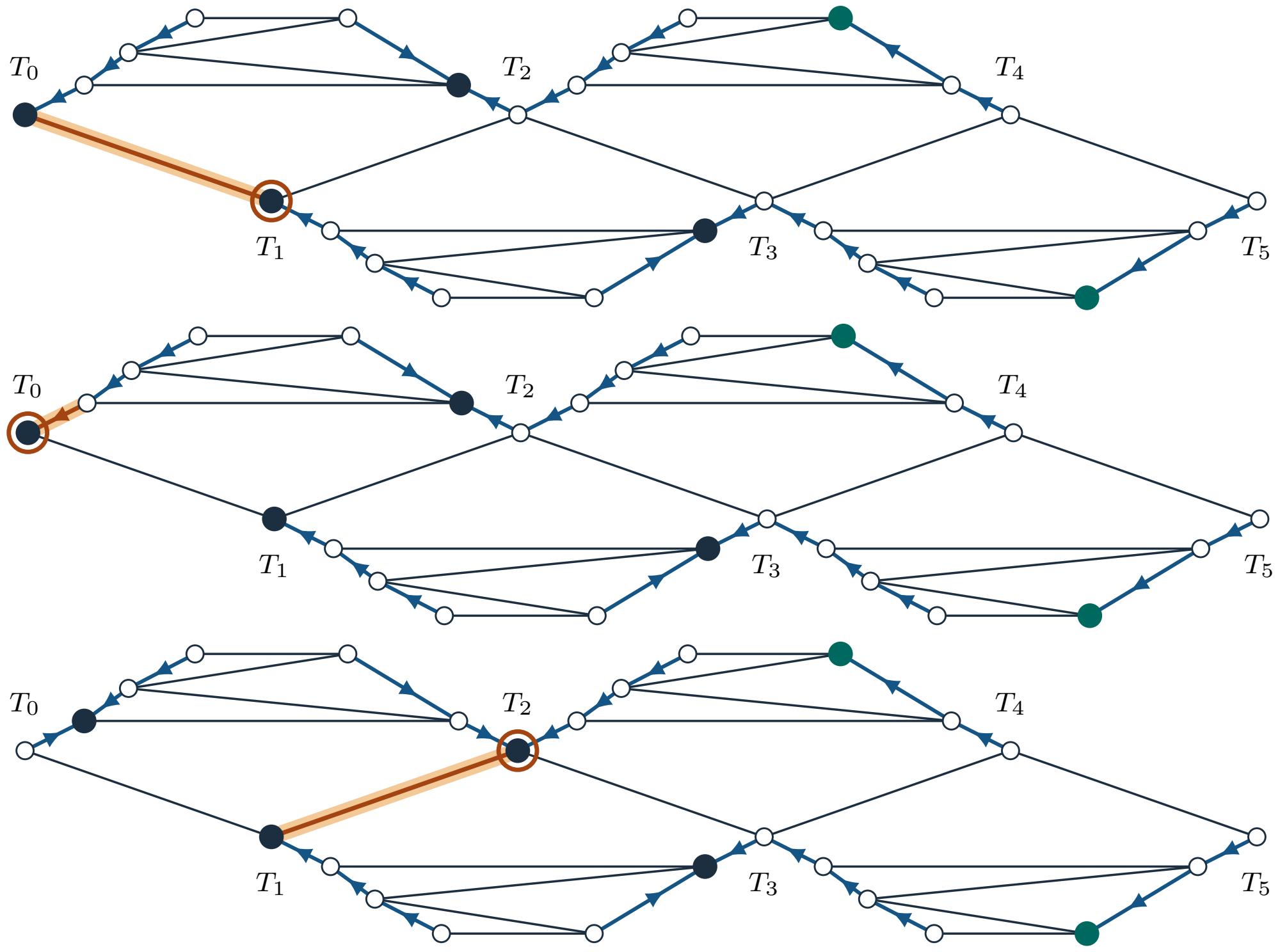
\illustration{firstcheck}{The first read. The ring moves from
$T_1$ to $T_0$, reads the first upper zero, then can step from
$T_2$ to the marker at $T_1$. The highlighted edge is next.}{
\begin{tikzpicture}[x=2.546125cm,y=0.99cm]
\coordinate (T0) at (0,0.45);
\coordinate (T1) at (1,-0.45);
\coordinate (T2) at (2,0.45);
\coordinate (T3) at (3,-0.45);
\coordinate (T4) at (4,0.45);
\coordinate (T5) at (5,-0.45);
\coordinate (u1) at (0.24,0.76);
\coordinate (P1) at (0.42,1.1);
\coordinate (U1) at (0.69,1.46);
\coordinate (V1) at (1.31,1.46);
\coordinate (v1) at (1.76,0.76);
\coordinate (u2) at (1.24,-0.76);
\coordinate (P2) at (1.42,-1.1);
\coordinate (U2) at (1.69,-1.46);
\coordinate (V2) at (2.31,-1.46);
\coordinate (v2) at (2.76,-0.76);
\coordinate (u3) at (2.24,0.76);
\coordinate (P3) at (2.42,1.1);
\coordinate (U3) at (2.69,1.46);
\coordinate (V3) at (3.31,1.46);
\coordinate (v3) at (3.76,0.76);
\coordinate (u4) at (3.24,-0.76);
\coordinate (P4) at (3.42,-1.1);
\coordinate (U4) at (3.69,-1.46);
\coordinate (V4) at (4.31,-1.46);
\coordinate (v4) at (4.76,-0.76);
\draw[gold!46,line width=4.7pt,line cap=round] (T1)--(T0);
\draw[red,line width=1.3pt](T0)--(T1);
\draw[ink,line width=0.66pt](T1)--(T2);
\draw[ink,line width=0.66pt](T2)--(T3);
\draw[ink,line width=0.66pt](T3)--(T4);
\draw[ink,line width=0.66pt](T4)--(T5);
\draw[ink,line width=0.66pt](u1)--(v1);
\draw[ink,line width=0.66pt](P1)--(v1);
\draw[ink,line width=0.66pt](P1)--(V1);
\draw[ink,line width=0.66pt](U1)--(V1);
\draw[ink,line width=0.66pt](u2)--(v2);
\draw[ink,line width=0.66pt](P2)--(v2);
\draw[ink,line width=0.66pt](P2)--(V2);
\draw[ink,line width=0.66pt](U2)--(V2);
\draw[ink,line width=0.66pt](u3)--(v3);
\draw[ink,line width=0.66pt](P3)--(v3);
\draw[ink,line width=0.66pt](P3)--(V3);
\draw[ink,line width=0.66pt](U3)--(V3);
\draw[ink,line width=0.66pt](u4)--(v4);
\draw[ink,line width=0.66pt](P4)--(v4);
\draw[ink,line width=0.66pt](P4)--(V4);
\draw[ink,line width=0.66pt](U4)--(V4);
\draw[blue,line width=1.1pt](u1)--(T0);
\draw[blue,-{Latex[length=1.95mm,width=1.7mm]},thick]($(u1)!.28!(T0)$)--($(u1)!.64!(T0)$);
\draw[blue,line width=1.1pt](P1)--(u1);
\draw[blue,-{Latex[length=1.95mm,width=1.7mm]},thick]($(P1)!.28!(u1)$)--($(P1)!.64!(u1)$);
\draw[blue,line width=1.1pt](U1)--(P1);
\draw[blue,-{Latex[length=1.95mm,width=1.7mm]},thick]($(U1)!.28!(P1)$)--($(U1)!.64!(P1)$);
\draw[blue,line width=1.1pt](T2)--(v1);
\draw[blue,-{Latex[length=1.95mm,width=1.7mm]},thick]($(T2)!.28!(v1)$)--($(T2)!.64!(v1)$);
\draw[blue,line width=1.1pt](V1)--(v1);
\draw[blue,-{Latex[length=1.95mm,width=1.7mm]},thick]($(V1)!.28!(v1)$)--($(V1)!.64!(v1)$);
\draw[blue,line width=1.1pt](u2)--(T1);
\draw[blue,-{Latex[length=1.95mm,width=1.7mm]},thick]($(u2)!.28!(T1)$)--($(u2)!.64!(T1)$);
\draw[blue,line width=1.1pt](P2)--(u2);
\draw[blue,-{Latex[length=1.95mm,width=1.7mm]},thick]($(P2)!.28!(u2)$)--($(P2)!.64!(u2)$);
\draw[blue,line width=1.1pt](U2)--(P2);
\draw[blue,-{Latex[length=1.95mm,width=1.7mm]},thick]($(U2)!.28!(P2)$)--($(U2)!.64!(P2)$);
\draw[blue,line width=1.1pt](T3)--(v2);
\draw[blue,-{Latex[length=1.95mm,width=1.7mm]},thick]($(T3)!.28!(v2)$)--($(T3)!.64!(v2)$);
\draw[blue,line width=1.1pt](V2)--(v2);
\draw[blue,-{Latex[length=1.95mm,width=1.7mm]},thick]($(V2)!.28!(v2)$)--($(V2)!.64!(v2)$);
\draw[blue,line width=1.1pt](u3)--(T2);
\draw[blue,-{Latex[length=1.95mm,width=1.7mm]},thick]($(u3)!.28!(T2)$)--($(u3)!.64!(T2)$);
\draw[blue,line width=1.1pt](P3)--(u3);
\draw[blue,-{Latex[length=1.95mm,width=1.7mm]},thick]($(P3)!.28!(u3)$)--($(P3)!.64!(u3)$);
\draw[blue,line width=1.1pt](U3)--(P3);
\draw[blue,-{Latex[length=1.95mm,width=1.7mm]},thick]($(U3)!.28!(P3)$)--($(U3)!.64!(P3)$);
\draw[blue,line width=1.1pt](T4)--(v3);
\draw[blue,-{Latex[length=1.95mm,width=1.7mm]},thick]($(T4)!.28!(v3)$)--($(T4)!.64!(v3)$);
\draw[blue,line width=1.1pt](v3)--(V3);
\draw[blue,-{Latex[length=1.95mm,width=1.7mm]},thick]($(v3)!.28!(V3)$)--($(v3)!.64!(V3)$);
\draw[blue,line width=1.1pt](u4)--(T3);
\draw[blue,-{Latex[length=1.95mm,width=1.7mm]},thick]($(u4)!.28!(T3)$)--($(u4)!.64!(T3)$);
\draw[blue,line width=1.1pt](P4)--(u4);
\draw[blue,-{Latex[length=1.95mm,width=1.7mm]},thick]($(P4)!.28!(u4)$)--($(P4)!.64!(u4)$);
\draw[blue,line width=1.1pt](U4)--(P4);
\draw[blue,-{Latex[length=1.95mm,width=1.7mm]},thick]($(U4)!.28!(P4)$)--($(U4)!.64!(P4)$);
\draw[blue,line width=1.1pt](T5)--(v4);
\draw[blue,-{Latex[length=1.95mm,width=1.7mm]},thick]($(T5)!.28!(v4)$)--($(T5)!.64!(v4)$);
\draw[blue,line width=1.1pt](v4)--(V4);
\draw[blue,-{Latex[length=1.95mm,width=1.7mm]},thick]($(v4)!.28!(V4)$)--($(v4)!.64!(V4)$);
\filldraw[draw=ink,fill=ink,line width=.55pt](T0)circle(1.177mm);
\filldraw[draw=ink,fill=ink,line width=.55pt](T1)circle(1.177mm);
\draw[red,line width=1.3pt](T1)circle(1.9795mm);
\filldraw[draw=ink,fill=white,line width=.55pt](T2)circle(0.8881mm);
\filldraw[draw=ink,fill=white,line width=.55pt](T3)circle(0.8881mm);
\filldraw[draw=ink,fill=white,line width=.55pt](T4)circle(0.8881mm);
\filldraw[draw=ink,fill=white,line width=.55pt](T5)circle(0.8881mm);
\filldraw[draw=ink,fill=white,line width=.55pt](u1)circle(0.8881mm);
\filldraw[draw=ink,fill=white,line width=.55pt](P1)circle(0.8881mm);
\filldraw[draw=ink,fill=white,line width=.55pt](U1)circle(0.8881mm);
\filldraw[draw=ink,fill=white,line width=.55pt](V1)circle(0.8881mm);
\filldraw[draw=ink,fill=ink,line width=.55pt](v1)circle(1.177mm);
\filldraw[draw=ink,fill=white,line width=.55pt](u2)circle(0.8881mm);
\filldraw[draw=ink,fill=white,line width=.55pt](P2)circle(0.8881mm);
\filldraw[draw=ink,fill=white,line width=.55pt](U2)circle(0.8881mm);
\filldraw[draw=ink,fill=white,line width=.55pt](V2)circle(0.8881mm);
\filldraw[draw=ink,fill=ink,line width=.55pt](v2)circle(1.177mm);
\filldraw[draw=ink,fill=white,line width=.55pt](u3)circle(0.8881mm);
\filldraw[draw=ink,fill=white,line width=.55pt](P3)circle(0.8881mm);
\filldraw[draw=ink,fill=white,line width=.55pt](U3)circle(0.8881mm);
\filldraw[draw=sea,fill=sea,line width=.55pt](V3)circle(1.177mm);
\filldraw[draw=ink,fill=white,line width=.55pt](v3)circle(0.8881mm);
\filldraw[draw=ink,fill=white,line width=.55pt](u4)circle(0.8881mm);
\filldraw[draw=ink,fill=white,line width=.55pt](P4)circle(0.8881mm);
\filldraw[draw=ink,fill=white,line width=.55pt](U4)circle(0.8881mm);
\filldraw[draw=sea,fill=sea,line width=.55pt](V4)circle(1.177mm);
\filldraw[draw=ink,fill=white,line width=.55pt](v4)circle(0.8881mm);
\node[font=\scriptsize,inner sep=0pt] at (0,0.94){$T_{0}$};
\node[font=\scriptsize,inner sep=0pt] at (1,-0.94){$T_{1}$};
\node[font=\scriptsize,inner sep=0pt] at (2,0.94){$T_{2}$};
\node[font=\scriptsize,inner sep=0pt] at (3,-0.94){$T_{3}$};
\node[font=\scriptsize,inner sep=0pt] at (4,0.94){$T_{4}$};
\node[font=\scriptsize,inner sep=0pt] at (5,-0.94){$T_{5}$};
\end{tikzpicture}
\par\smallskip
\begin{tikzpicture}[x=2.546125cm,y=0.99cm]
\coordinate (T0) at (0,0.45);
\coordinate (T1) at (1,-0.45);
\coordinate (T2) at (2,0.45);
\coordinate (T3) at (3,-0.45);
\coordinate (T4) at (4,0.45);
\coordinate (T5) at (5,-0.45);
\coordinate (u1) at (0.24,0.76);
\coordinate (P1) at (0.42,1.1);
\coordinate (U1) at (0.69,1.46);
\coordinate (V1) at (1.31,1.46);
\coordinate (v1) at (1.76,0.76);
\coordinate (u2) at (1.24,-0.76);
\coordinate (P2) at (1.42,-1.1);
\coordinate (U2) at (1.69,-1.46);
\coordinate (V2) at (2.31,-1.46);
\coordinate (v2) at (2.76,-0.76);
\coordinate (u3) at (2.24,0.76);
\coordinate (P3) at (2.42,1.1);
\coordinate (U3) at (2.69,1.46);
\coordinate (V3) at (3.31,1.46);
\coordinate (v3) at (3.76,0.76);
\coordinate (u4) at (3.24,-0.76);
\coordinate (P4) at (3.42,-1.1);
\coordinate (U4) at (3.69,-1.46);
\coordinate (V4) at (4.31,-1.46);
\coordinate (v4) at (4.76,-0.76);
\draw[gold!46,line width=4.7pt,line cap=round] (T0)--(u1);
\draw[ink,line width=0.66pt](T0)--(T1);
\draw[ink,line width=0.66pt](T1)--(T2);
\draw[ink,line width=0.66pt](T2)--(T3);
\draw[ink,line width=0.66pt](T3)--(T4);
\draw[ink,line width=0.66pt](T4)--(T5);
\draw[ink,line width=0.66pt](u1)--(v1);
\draw[ink,line width=0.66pt](P1)--(v1);
\draw[ink,line width=0.66pt](P1)--(V1);
\draw[ink,line width=0.66pt](U1)--(V1);
\draw[ink,line width=0.66pt](u2)--(v2);
\draw[ink,line width=0.66pt](P2)--(v2);
\draw[ink,line width=0.66pt](P2)--(V2);
\draw[ink,line width=0.66pt](U2)--(V2);
\draw[ink,line width=0.66pt](u3)--(v3);
\draw[ink,line width=0.66pt](P3)--(v3);
\draw[ink,line width=0.66pt](P3)--(V3);
\draw[ink,line width=0.66pt](U3)--(V3);
\draw[ink,line width=0.66pt](u4)--(v4);
\draw[ink,line width=0.66pt](P4)--(v4);
\draw[ink,line width=0.66pt](P4)--(V4);
\draw[ink,line width=0.66pt](U4)--(V4);
\draw[red,line width=1.3pt](u1)--(T0);
\draw[red,-{Latex[length=1.95mm,width=1.7mm]},thick]($(u1)!.28!(T0)$)--($(u1)!.64!(T0)$);
\draw[blue,line width=1.1pt](P1)--(u1);
\draw[blue,-{Latex[length=1.95mm,width=1.7mm]},thick]($(P1)!.28!(u1)$)--($(P1)!.64!(u1)$);
\draw[blue,line width=1.1pt](U1)--(P1);
\draw[blue,-{Latex[length=1.95mm,width=1.7mm]},thick]($(U1)!.28!(P1)$)--($(U1)!.64!(P1)$);
\draw[blue,line width=1.1pt](T2)--(v1);
\draw[blue,-{Latex[length=1.95mm,width=1.7mm]},thick]($(T2)!.28!(v1)$)--($(T2)!.64!(v1)$);
\draw[blue,line width=1.1pt](V1)--(v1);
\draw[blue,-{Latex[length=1.95mm,width=1.7mm]},thick]($(V1)!.28!(v1)$)--($(V1)!.64!(v1)$);
\draw[blue,line width=1.1pt](u2)--(T1);
\draw[blue,-{Latex[length=1.95mm,width=1.7mm]},thick]($(u2)!.28!(T1)$)--($(u2)!.64!(T1)$);
\draw[blue,line width=1.1pt](P2)--(u2);
\draw[blue,-{Latex[length=1.95mm,width=1.7mm]},thick]($(P2)!.28!(u2)$)--($(P2)!.64!(u2)$);
\draw[blue,line width=1.1pt](U2)--(P2);
\draw[blue,-{Latex[length=1.95mm,width=1.7mm]},thick]($(U2)!.28!(P2)$)--($(U2)!.64!(P2)$);
\draw[blue,line width=1.1pt](T3)--(v2);
\draw[blue,-{Latex[length=1.95mm,width=1.7mm]},thick]($(T3)!.28!(v2)$)--($(T3)!.64!(v2)$);
\draw[blue,line width=1.1pt](V2)--(v2);
\draw[blue,-{Latex[length=1.95mm,width=1.7mm]},thick]($(V2)!.28!(v2)$)--($(V2)!.64!(v2)$);
\draw[blue,line width=1.1pt](u3)--(T2);
\draw[blue,-{Latex[length=1.95mm,width=1.7mm]},thick]($(u3)!.28!(T2)$)--($(u3)!.64!(T2)$);
\draw[blue,line width=1.1pt](P3)--(u3);
\draw[blue,-{Latex[length=1.95mm,width=1.7mm]},thick]($(P3)!.28!(u3)$)--($(P3)!.64!(u3)$);
\draw[blue,line width=1.1pt](U3)--(P3);
\draw[blue,-{Latex[length=1.95mm,width=1.7mm]},thick]($(U3)!.28!(P3)$)--($(U3)!.64!(P3)$);
\draw[blue,line width=1.1pt](T4)--(v3);
\draw[blue,-{Latex[length=1.95mm,width=1.7mm]},thick]($(T4)!.28!(v3)$)--($(T4)!.64!(v3)$);
\draw[blue,line width=1.1pt](v3)--(V3);
\draw[blue,-{Latex[length=1.95mm,width=1.7mm]},thick]($(v3)!.28!(V3)$)--($(v3)!.64!(V3)$);
\draw[blue,line width=1.1pt](u4)--(T3);
\draw[blue,-{Latex[length=1.95mm,width=1.7mm]},thick]($(u4)!.28!(T3)$)--($(u4)!.64!(T3)$);
\draw[blue,line width=1.1pt](P4)--(u4);
\draw[blue,-{Latex[length=1.95mm,width=1.7mm]},thick]($(P4)!.28!(u4)$)--($(P4)!.64!(u4)$);
\draw[blue,line width=1.1pt](U4)--(P4);
\draw[blue,-{Latex[length=1.95mm,width=1.7mm]},thick]($(U4)!.28!(P4)$)--($(U4)!.64!(P4)$);
\draw[blue,line width=1.1pt](T5)--(v4);
\draw[blue,-{Latex[length=1.95mm,width=1.7mm]},thick]($(T5)!.28!(v4)$)--($(T5)!.64!(v4)$);
\draw[blue,line width=1.1pt](v4)--(V4);
\draw[blue,-{Latex[length=1.95mm,width=1.7mm]},thick]($(v4)!.28!(V4)$)--($(v4)!.64!(V4)$);
\filldraw[draw=ink,fill=ink,line width=.55pt](T0)circle(1.177mm);
\draw[red,line width=1.3pt](T0)circle(1.9795mm);
\filldraw[draw=ink,fill=ink,line width=.55pt](T1)circle(1.177mm);
\filldraw[draw=ink,fill=white,line width=.55pt](T2)circle(0.8881mm);
\filldraw[draw=ink,fill=white,line width=.55pt](T3)circle(0.8881mm);
\filldraw[draw=ink,fill=white,line width=.55pt](T4)circle(0.8881mm);
\filldraw[draw=ink,fill=white,line width=.55pt](T5)circle(0.8881mm);
\filldraw[draw=ink,fill=white,line width=.55pt](u1)circle(0.8881mm);
\filldraw[draw=ink,fill=white,line width=.55pt](P1)circle(0.8881mm);
\filldraw[draw=ink,fill=white,line width=.55pt](U1)circle(0.8881mm);
\filldraw[draw=ink,fill=white,line width=.55pt](V1)circle(0.8881mm);
\filldraw[draw=ink,fill=ink,line width=.55pt](v1)circle(1.177mm);
\filldraw[draw=ink,fill=white,line width=.55pt](u2)circle(0.8881mm);
\filldraw[draw=ink,fill=white,line width=.55pt](P2)circle(0.8881mm);
\filldraw[draw=ink,fill=white,line width=.55pt](U2)circle(0.8881mm);
\filldraw[draw=ink,fill=white,line width=.55pt](V2)circle(0.8881mm);
\filldraw[draw=ink,fill=ink,line width=.55pt](v2)circle(1.177mm);
\filldraw[draw=ink,fill=white,line width=.55pt](u3)circle(0.8881mm);
\filldraw[draw=ink,fill=white,line width=.55pt](P3)circle(0.8881mm);
\filldraw[draw=ink,fill=white,line width=.55pt](U3)circle(0.8881mm);
\filldraw[draw=sea,fill=sea,line width=.55pt](V3)circle(1.177mm);
\filldraw[draw=ink,fill=white,line width=.55pt](v3)circle(0.8881mm);
\filldraw[draw=ink,fill=white,line width=.55pt](u4)circle(0.8881mm);
\filldraw[draw=ink,fill=white,line width=.55pt](P4)circle(0.8881mm);
\filldraw[draw=ink,fill=white,line width=.55pt](U4)circle(0.8881mm);
\filldraw[draw=sea,fill=sea,line width=.55pt](V4)circle(1.177mm);
\filldraw[draw=ink,fill=white,line width=.55pt](v4)circle(0.8881mm);
\node[font=\scriptsize,inner sep=0pt] at (0,0.94){$T_{0}$};
\node[font=\scriptsize,inner sep=0pt] at (1,-0.94){$T_{1}$};
\node[font=\scriptsize,inner sep=0pt] at (2,0.94){$T_{2}$};
\node[font=\scriptsize,inner sep=0pt] at (3,-0.94){$T_{3}$};
\node[font=\scriptsize,inner sep=0pt] at (4,0.94){$T_{4}$};
\node[font=\scriptsize,inner sep=0pt] at (5,-0.94){$T_{5}$};
\end{tikzpicture}
\par\smallskip
\begin{tikzpicture}[x=2.546125cm,y=0.99cm]
\coordinate (T0) at (0,0.45);
\coordinate (T1) at (1,-0.45);
\coordinate (T2) at (2,0.45);
\coordinate (T3) at (3,-0.45);
\coordinate (T4) at (4,0.45);
\coordinate (T5) at (5,-0.45);
\coordinate (u1) at (0.24,0.76);
\coordinate (P1) at (0.42,1.1);
\coordinate (U1) at (0.69,1.46);
\coordinate (V1) at (1.31,1.46);
\coordinate (v1) at (1.76,0.76);
\coordinate (u2) at (1.24,-0.76);
\coordinate (P2) at (1.42,-1.1);
\coordinate (U2) at (1.69,-1.46);
\coordinate (V2) at (2.31,-1.46);
\coordinate (v2) at (2.76,-0.76);
\coordinate (u3) at (2.24,0.76);
\coordinate (P3) at (2.42,1.1);
\coordinate (U3) at (2.69,1.46);
\coordinate (V3) at (3.31,1.46);
\coordinate (v3) at (3.76,0.76);
\coordinate (u4) at (3.24,-0.76);
\coordinate (P4) at (3.42,-1.1);
\coordinate (U4) at (3.69,-1.46);
\coordinate (V4) at (4.31,-1.46);
\coordinate (v4) at (4.76,-0.76);
\draw[gold!46,line width=4.7pt,line cap=round] (T2)--(T1);
\draw[ink,line width=0.66pt](T0)--(T1);
\draw[red,line width=1.3pt](T1)--(T2);
\draw[ink,line width=0.66pt](T2)--(T3);
\draw[ink,line width=0.66pt](T3)--(T4);
\draw[ink,line width=0.66pt](T4)--(T5);
\draw[ink,line width=0.66pt](u1)--(v1);
\draw[ink,line width=0.66pt](P1)--(v1);
\draw[ink,line width=0.66pt](P1)--(V1);
\draw[ink,line width=0.66pt](U1)--(V1);
\draw[ink,line width=0.66pt](u2)--(v2);
\draw[ink,line width=0.66pt](P2)--(v2);
\draw[ink,line width=0.66pt](P2)--(V2);
\draw[ink,line width=0.66pt](U2)--(V2);
\draw[ink,line width=0.66pt](u3)--(v3);
\draw[ink,line width=0.66pt](P3)--(v3);
\draw[ink,line width=0.66pt](P3)--(V3);
\draw[ink,line width=0.66pt](U3)--(V3);
\draw[ink,line width=0.66pt](u4)--(v4);
\draw[ink,line width=0.66pt](P4)--(v4);
\draw[ink,line width=0.66pt](P4)--(V4);
\draw[ink,line width=0.66pt](U4)--(V4);
\draw[blue,line width=1.1pt](T0)--(u1);
\draw[blue,-{Latex[length=1.95mm,width=1.7mm]},thick]($(T0)!.28!(u1)$)--($(T0)!.64!(u1)$);
\draw[blue,line width=1.1pt](P1)--(u1);
\draw[blue,-{Latex[length=1.95mm,width=1.7mm]},thick]($(P1)!.28!(u1)$)--($(P1)!.64!(u1)$);
\draw[blue,line width=1.1pt](U1)--(P1);
\draw[blue,-{Latex[length=1.95mm,width=1.7mm]},thick]($(U1)!.28!(P1)$)--($(U1)!.64!(P1)$);
\draw[blue,line width=1.1pt](v1)--(T2);
\draw[blue,-{Latex[length=1.95mm,width=1.7mm]},thick]($(v1)!.28!(T2)$)--($(v1)!.64!(T2)$);
\draw[blue,line width=1.1pt](V1)--(v1);
\draw[blue,-{Latex[length=1.95mm,width=1.7mm]},thick]($(V1)!.28!(v1)$)--($(V1)!.64!(v1)$);
\draw[blue,line width=1.1pt](u2)--(T1);
\draw[blue,-{Latex[length=1.95mm,width=1.7mm]},thick]($(u2)!.28!(T1)$)--($(u2)!.64!(T1)$);
\draw[blue,line width=1.1pt](P2)--(u2);
\draw[blue,-{Latex[length=1.95mm,width=1.7mm]},thick]($(P2)!.28!(u2)$)--($(P2)!.64!(u2)$);
\draw[blue,line width=1.1pt](U2)--(P2);
\draw[blue,-{Latex[length=1.95mm,width=1.7mm]},thick]($(U2)!.28!(P2)$)--($(U2)!.64!(P2)$);
\draw[blue,line width=1.1pt](T3)--(v2);
\draw[blue,-{Latex[length=1.95mm,width=1.7mm]},thick]($(T3)!.28!(v2)$)--($(T3)!.64!(v2)$);
\draw[blue,line width=1.1pt](V2)--(v2);
\draw[blue,-{Latex[length=1.95mm,width=1.7mm]},thick]($(V2)!.28!(v2)$)--($(V2)!.64!(v2)$);
\draw[blue,line width=1.1pt](u3)--(T2);
\draw[blue,-{Latex[length=1.95mm,width=1.7mm]},thick]($(u3)!.28!(T2)$)--($(u3)!.64!(T2)$);
\draw[blue,line width=1.1pt](P3)--(u3);
\draw[blue,-{Latex[length=1.95mm,width=1.7mm]},thick]($(P3)!.28!(u3)$)--($(P3)!.64!(u3)$);
\draw[blue,line width=1.1pt](U3)--(P3);
\draw[blue,-{Latex[length=1.95mm,width=1.7mm]},thick]($(U3)!.28!(P3)$)--($(U3)!.64!(P3)$);
\draw[blue,line width=1.1pt](T4)--(v3);
\draw[blue,-{Latex[length=1.95mm,width=1.7mm]},thick]($(T4)!.28!(v3)$)--($(T4)!.64!(v3)$);
\draw[blue,line width=1.1pt](v3)--(V3);
\draw[blue,-{Latex[length=1.95mm,width=1.7mm]},thick]($(v3)!.28!(V3)$)--($(v3)!.64!(V3)$);
\draw[blue,line width=1.1pt](u4)--(T3);
\draw[blue,-{Latex[length=1.95mm,width=1.7mm]},thick]($(u4)!.28!(T3)$)--($(u4)!.64!(T3)$);
\draw[blue,line width=1.1pt](P4)--(u4);
\draw[blue,-{Latex[length=1.95mm,width=1.7mm]},thick]($(P4)!.28!(u4)$)--($(P4)!.64!(u4)$);
\draw[blue,line width=1.1pt](U4)--(P4);
\draw[blue,-{Latex[length=1.95mm,width=1.7mm]},thick]($(U4)!.28!(P4)$)--($(U4)!.64!(P4)$);
\draw[blue,line width=1.1pt](T5)--(v4);
\draw[blue,-{Latex[length=1.95mm,width=1.7mm]},thick]($(T5)!.28!(v4)$)--($(T5)!.64!(v4)$);
\draw[blue,line width=1.1pt](v4)--(V4);
\draw[blue,-{Latex[length=1.95mm,width=1.7mm]},thick]($(v4)!.28!(V4)$)--($(v4)!.64!(V4)$);
\filldraw[draw=ink,fill=white,line width=.55pt](T0)circle(0.8881mm);
\filldraw[draw=ink,fill=ink,line width=.55pt](T1)circle(1.177mm);
\filldraw[draw=ink,fill=ink,line width=.55pt](T2)circle(1.177mm);
\draw[red,line width=1.3pt](T2)circle(1.9795mm);
\filldraw[draw=ink,fill=white,line width=.55pt](T3)circle(0.8881mm);
\filldraw[draw=ink,fill=white,line width=.55pt](T4)circle(0.8881mm);
\filldraw[draw=ink,fill=white,line width=.55pt](T5)circle(0.8881mm);
\filldraw[draw=ink,fill=ink,line width=.55pt](u1)circle(1.177mm);
\filldraw[draw=ink,fill=white,line width=.55pt](P1)circle(0.8881mm);
\filldraw[draw=ink,fill=white,line width=.55pt](U1)circle(0.8881mm);
\filldraw[draw=ink,fill=white,line width=.55pt](V1)circle(0.8881mm);
\filldraw[draw=ink,fill=white,line width=.55pt](v1)circle(0.8881mm);
\filldraw[draw=ink,fill=white,line width=.55pt](u2)circle(0.8881mm);
\filldraw[draw=ink,fill=white,line width=.55pt](P2)circle(0.8881mm);
\filldraw[draw=ink,fill=white,line width=.55pt](U2)circle(0.8881mm);
\filldraw[draw=ink,fill=white,line width=.55pt](V2)circle(0.8881mm);
\filldraw[draw=ink,fill=ink,line width=.55pt](v2)circle(1.177mm);
\filldraw[draw=ink,fill=white,line width=.55pt](u3)circle(0.8881mm);
\filldraw[draw=ink,fill=white,line width=.55pt](P3)circle(0.8881mm);
\filldraw[draw=ink,fill=white,line width=.55pt](U3)circle(0.8881mm);
\filldraw[draw=sea,fill=sea,line width=.55pt](V3)circle(1.177mm);
\filldraw[draw=ink,fill=white,line width=.55pt](v3)circle(0.8881mm);
\filldraw[draw=ink,fill=white,line width=.55pt](u4)circle(0.8881mm);
\filldraw[draw=ink,fill=white,line width=.55pt](P4)circle(0.8881mm);
\filldraw[draw=ink,fill=white,line width=.55pt](U4)circle(0.8881mm);
\filldraw[draw=sea,fill=sea,line width=.55pt](V4)circle(1.177mm);
\filldraw[draw=ink,fill=white,line width=.55pt](v4)circle(0.8881mm);
\node[font=\scriptsize,inner sep=0pt] at (0,0.94){$T_{0}$};
\node[font=\scriptsize,inner sep=0pt] at (1,-0.94){$T_{1}$};
\node[font=\scriptsize,inner sep=0pt] at (2,0.94){$T_{2}$};
\node[font=\scriptsize,inner sep=0pt] at (3,-0.94){$T_{3}$};
\node[font=\scriptsize,inner sep=0pt] at (4,0.94){$T_{4}$};
\node[font=\scriptsize,inner sep=0pt] at (5,-0.94){$T_{5}$};
\end{tikzpicture}}

Stepping to $T_0$ leaves the marker at $T_1$. The score is now
$F-W$, since only the marker and selected arcs contribute.
The first edge out of $T_0$ costs $K+2K=9165$. The budget is
$3K+55-W$. The broken selection of \figref{broken} is two short.
For $121$ we have exactly enough. The selected marks will count
only when we read them.

Read the zero via $T_0,U_0,V_0,T_2$. The zigzag step back to
$T_1$ leaves the marker at $T_2$, ready for the first lower
turn. In general, turn $j$ consists of
\[
 \underbrace{(T_{j-1},T_j)}_{\text{agent, marker}}
 \xrightarrow{\text{read in the row}}
 (T_{j+1},T_j)\xrightarrow{\text{step to marker}}(T_j,T_{j+1}).
\]

\paragraph{The payment at turn 13.}
At turn~13 the agent has read $0\to2$ and the mark at $2$.
It therefore has $h=2$ and $y=1$. The score is
$65\cdot2+1=131$. Follow the ring in \figref{payment}.
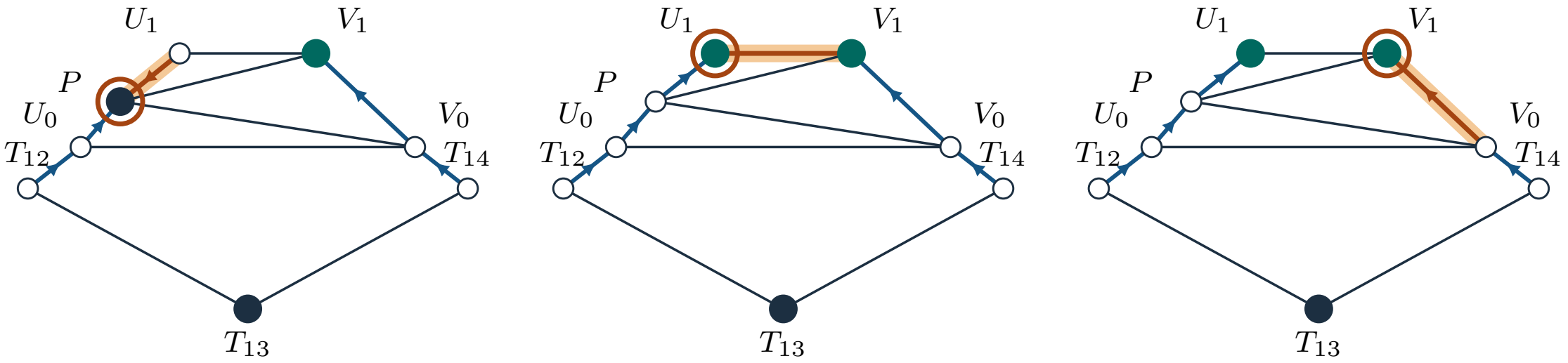
\illustration{payment}{Three moments in the read of $2\to6$.
First pay at $P$, then collect the refund at $U_1$, then
cross the match to $V_1$ for free.}{
\begin{tikzpicture}[x=2.07cm,y=1.26cm]
\coordinate (T12) at (0,0.45);
\coordinate (T13) at (1,-0.45);
\coordinate (T14) at (2,0.45);
\coordinate (u13) at (0.24,0.76);
\coordinate (P13) at (0.42,1.1);
\coordinate (U13) at (0.69,1.46);
\coordinate (V13) at (1.31,1.46);
\coordinate (v13) at (1.76,0.76);
\draw[gold!46,line width=4.7pt,line cap=round] (P13)--(U13);
\draw[ink,line width=0.66pt](T12)--(T13);
\draw[ink,line width=0.66pt](T13)--(T14);
\draw[ink,line width=0.66pt](u13)--(v13);
\draw[ink,line width=0.66pt](P13)--(v13);
\draw[ink,line width=0.66pt](P13)--(V13);
\draw[ink,line width=0.66pt](U13)--(V13);
\draw[blue,line width=1.1pt](T12)--(u13);
\draw[blue,-{Latex[length=1.42mm,width=1.28mm]},thick]($(T12)!.28!(u13)$)--($(T12)!.64!(u13)$);
\draw[blue,line width=1.1pt](u13)--(P13);
\draw[blue,-{Latex[length=1.42mm,width=1.28mm]},thick]($(u13)!.28!(P13)$)--($(u13)!.64!(P13)$);
\draw[red,line width=1.3pt](U13)--(P13);
\draw[red,-{Latex[length=1.42mm,width=1.28mm]},thick]($(U13)!.28!(P13)$)--($(U13)!.64!(P13)$);
\draw[blue,line width=1.1pt](T14)--(v13);
\draw[blue,-{Latex[length=1.42mm,width=1.28mm]},thick]($(T14)!.28!(v13)$)--($(T14)!.64!(v13)$);
\draw[blue,line width=1.1pt](v13)--(V13);
\draw[blue,-{Latex[length=1.42mm,width=1.28mm]},thick]($(v13)!.28!(V13)$)--($(v13)!.64!(V13)$);
\filldraw[draw=ink,fill=white,line width=.55pt](T12)circle(0.9462mm);
\filldraw[draw=ink,fill=ink,line width=.55pt](T13)circle(1.254mm);
\filldraw[draw=ink,fill=white,line width=.55pt](T14)circle(0.9462mm);
\filldraw[draw=ink,fill=white,line width=.55pt](u13)circle(0.9462mm);
\filldraw[draw=ink,fill=ink,line width=.55pt](P13)circle(1.254mm);
\draw[red,line width=1.3pt](P13)circle(2.109mm);
\filldraw[draw=ink,fill=white,line width=.55pt](U13)circle(0.9462mm);
\filldraw[draw=sea,fill=sea,line width=.55pt](V13)circle(1.254mm);
\filldraw[draw=ink,fill=white,line width=.55pt](v13)circle(0.9462mm);
\node[font=\scriptsize,inner sep=0pt] at (0,0.71){$T_{12}$};
\node[font=\scriptsize,inner sep=0pt] at (1,-0.71){$T_{13}$};
\node[font=\scriptsize,inner sep=0pt] at (2,0.71){$T_{14}$};
\node[font=\scriptsize,inner sep=0pt] at (0.06,1.00){$U_{0}$};
\node[font=\scriptsize,inner sep=0pt] at (0.19,1.25){$P$};
\node[font=\scriptsize,inner sep=0pt] at (0.52,1.71){$U_{1}$};
\node[font=\scriptsize,inner sep=0pt] at (1.48,1.71){$V_{1}$};
\node[font=\scriptsize,inner sep=0pt] at (1.94,1.00){$V_{0}$};
\end{tikzpicture}\hspace{.45cm}\begin{tikzpicture}[x=2.07cm,y=1.26cm]
\coordinate (T12) at (0,0.45);
\coordinate (T13) at (1,-0.45);
\coordinate (T14) at (2,0.45);
\coordinate (u13) at (0.24,0.76);
\coordinate (P13) at (0.42,1.1);
\coordinate (U13) at (0.69,1.46);
\coordinate (V13) at (1.31,1.46);
\coordinate (v13) at (1.76,0.76);
\draw[gold!46,line width=4.7pt,line cap=round] (U13)--(V13);
\draw[ink,line width=0.66pt](T12)--(T13);
\draw[ink,line width=0.66pt](T13)--(T14);
\draw[ink,line width=0.66pt](u13)--(v13);
\draw[ink,line width=0.66pt](P13)--(v13);
\draw[ink,line width=0.66pt](P13)--(V13);
\draw[red,line width=1.3pt](U13)--(V13);
\draw[blue,line width=1.1pt](T12)--(u13);
\draw[blue,-{Latex[length=1.42mm,width=1.28mm]},thick]($(T12)!.28!(u13)$)--($(T12)!.64!(u13)$);
\draw[blue,line width=1.1pt](u13)--(P13);
\draw[blue,-{Latex[length=1.42mm,width=1.28mm]},thick]($(u13)!.28!(P13)$)--($(u13)!.64!(P13)$);
\draw[blue,line width=1.1pt](P13)--(U13);
\draw[blue,-{Latex[length=1.42mm,width=1.28mm]},thick]($(P13)!.28!(U13)$)--($(P13)!.64!(U13)$);
\draw[blue,line width=1.1pt](T14)--(v13);
\draw[blue,-{Latex[length=1.42mm,width=1.28mm]},thick]($(T14)!.28!(v13)$)--($(T14)!.64!(v13)$);
\draw[blue,line width=1.1pt](v13)--(V13);
\draw[blue,-{Latex[length=1.42mm,width=1.28mm]},thick]($(v13)!.28!(V13)$)--($(v13)!.64!(V13)$);
\filldraw[draw=ink,fill=white,line width=.55pt](T12)circle(0.9462mm);
\filldraw[draw=ink,fill=ink,line width=.55pt](T13)circle(1.254mm);
\filldraw[draw=ink,fill=white,line width=.55pt](T14)circle(0.9462mm);
\filldraw[draw=ink,fill=white,line width=.55pt](u13)circle(0.9462mm);
\filldraw[draw=ink,fill=white,line width=.55pt](P13)circle(0.9462mm);
\filldraw[draw=sea,fill=sea,line width=.55pt](U13)circle(1.254mm);
\draw[red,line width=1.3pt](U13)circle(2.109mm);
\filldraw[draw=sea,fill=sea,line width=.55pt](V13)circle(1.254mm);
\filldraw[draw=ink,fill=white,line width=.55pt](v13)circle(0.9462mm);
\node[font=\scriptsize,inner sep=0pt] at (0,0.71){$T_{12}$};
\node[font=\scriptsize,inner sep=0pt] at (1,-0.71){$T_{13}$};
\node[font=\scriptsize,inner sep=0pt] at (2,0.71){$T_{14}$};
\node[font=\scriptsize,inner sep=0pt] at (0.06,1.00){$U_{0}$};
\node[font=\scriptsize,inner sep=0pt] at (0.19,1.25){$P$};
\node[font=\scriptsize,inner sep=0pt] at (0.52,1.71){$U_{1}$};
\node[font=\scriptsize,inner sep=0pt] at (1.48,1.71){$V_{1}$};
\node[font=\scriptsize,inner sep=0pt] at (1.94,1.00){$V_{0}$};
\end{tikzpicture}\hspace{.45cm}\begin{tikzpicture}[x=2.07cm,y=1.26cm]
\coordinate (T12) at (0,0.45);
\coordinate (T13) at (1,-0.45);
\coordinate (T14) at (2,0.45);
\coordinate (u13) at (0.24,0.76);
\coordinate (P13) at (0.42,1.1);
\coordinate (U13) at (0.69,1.46);
\coordinate (V13) at (1.31,1.46);
\coordinate (v13) at (1.76,0.76);
\draw[gold!46,line width=4.7pt,line cap=round] (V13)--(v13);
\draw[ink,line width=0.66pt](T12)--(T13);
\draw[ink,line width=0.66pt](T13)--(T14);
\draw[ink,line width=0.66pt](u13)--(v13);
\draw[ink,line width=0.66pt](P13)--(v13);
\draw[ink,line width=0.66pt](P13)--(V13);
\draw[ink,line width=0.66pt](U13)--(V13);
\draw[blue,line width=1.1pt](T12)--(u13);
\draw[blue,-{Latex[length=1.42mm,width=1.28mm]},thick]($(T12)!.28!(u13)$)--($(T12)!.64!(u13)$);
\draw[blue,line width=1.1pt](u13)--(P13);
\draw[blue,-{Latex[length=1.42mm,width=1.28mm]},thick]($(u13)!.28!(P13)$)--($(u13)!.64!(P13)$);
\draw[blue,line width=1.1pt](P13)--(U13);
\draw[blue,-{Latex[length=1.42mm,width=1.28mm]},thick]($(P13)!.28!(U13)$)--($(P13)!.64!(U13)$);
\draw[blue,line width=1.1pt](T14)--(v13);
\draw[blue,-{Latex[length=1.42mm,width=1.28mm]},thick]($(T14)!.28!(v13)$)--($(T14)!.64!(v13)$);
\draw[red,line width=1.3pt](v13)--(V13);
\draw[red,-{Latex[length=1.42mm,width=1.28mm]},thick]($(v13)!.28!(V13)$)--($(v13)!.64!(V13)$);
\filldraw[draw=ink,fill=white,line width=.55pt](T12)circle(0.9462mm);
\filldraw[draw=ink,fill=ink,line width=.55pt](T13)circle(1.254mm);
\filldraw[draw=ink,fill=white,line width=.55pt](T14)circle(0.9462mm);
\filldraw[draw=ink,fill=white,line width=.55pt](u13)circle(0.9462mm);
\filldraw[draw=ink,fill=white,line width=.55pt](P13)circle(0.9462mm);
\filldraw[draw=sea,fill=sea,line width=.55pt](U13)circle(1.254mm);
\filldraw[draw=sea,fill=sea,line width=.55pt](V13)circle(1.254mm);
\draw[red,line width=1.3pt](V13)circle(2.109mm);
\filldraw[draw=ink,fill=white,line width=.55pt](v13)circle(0.9462mm);
\node[font=\scriptsize,inner sep=0pt] at (0,0.71){$T_{12}$};
\node[font=\scriptsize,inner sep=0pt] at (1,-0.71){$T_{13}$};
\node[font=\scriptsize,inner sep=0pt] at (2,0.71){$T_{14}$};
\node[font=\scriptsize,inner sep=0pt] at (0.06,1.00){$U_{0}$};
\node[font=\scriptsize,inner sep=0pt] at (0.19,1.25){$P$};
\node[font=\scriptsize,inner sep=0pt] at (0.52,1.71){$U_{1}$};
\node[font=\scriptsize,inner sep=0pt] at (1.48,1.71){$V_{1}$};
\node[font=\scriptsize,inner sep=0pt] at (1.94,1.00){$V_{0}$};
\end{tikzpicture}}

\paragraph{Pay at $P$.}
The budget is $K+p(P)+131=132$. The threshold on $PU_1$
is $65\cdot2=130$, so the cost is $1+130=131$.
The unit earned at the first mark remains after payment.

\paragraph{Recover the cost at $U_1$.}
For an arc $a\to b$ the gain $M(b-a)$ and the threshold
$Ma$ add up to $Mb$. Thus
\[
 c(PU_1,P)=1+Ma,\qquad c(PU_1,U_1)=K-w(a,b)+Mb.
\]
Here we collect $3055-26+65\cdot6=3419$, giving budget $3420$.
\begin{center}
\begin{tabular}{@{}lcrrr@{}}
\toprule
Agent & External dot in switch & Budget & Score & $h$\\\midrule
$P$ & $V_1$ & $132$ & $131$ & $2$\\
$U_1$ & $V_1$ & $3420$ & $131$ & $2$\\
$V_1$ & $U_1$ & $3420$ & $391$ & $6$\\\bottomrule
\end{tabular}
\end{center}
\paragraph{Cross the match.}
The external dot changes from $V_1$ to $U_1$. Its value rises
from $-26$ to $-26+65(6-2)=234$. The score gains $260$,
exactly four addresses. The budget stays fixed.

This calculation also explains why the free edge $PV_1$
cannot bypass the payment. It would leave the agent at $V_1$
with only $132$, whereas moving on to $V_0$ costs
$3055-26=3029$. We prove in \secref{converse} that every such
detour forces the agent to retrace its step.

Why not simply take $K=M=65$? In that experiment write the
mark at $8$ first, then the mark at $2$. Each approach passes
only zeros, and even with $P$ external the score is
$130-55-64=11$, enough to write. The crossing still reaches
$P$ with $132$, but $V_1\to V_0$ now costs only $65-26=39$. The agent could follow $P,V_1,V_0,P$
and erase the bit during the check. The separate choice of
$K$ prevents writing even after earlier switches have raised
the score.

\paragraph{The tests in a complete crossing.}
Only six switches are on. The table shows each of their tests
and the last payment. Compare the score before each test with
its threshold, then add the gain on the match.
\begin{center}
\begin{tabular}{@{}clrrrrc@{}}
\toprule
Turn & Test & Before & Threshold & Gain & After & $(h,y)$ after\\\midrule
3 & $0\to2$ & 0 & 0 & 130 & 130 & $(2,0)$\\
4 & mark $2$ & 130 & 130 & 1 & 131 & $(2,1)$\\
13 & $2\to6$ & 131 & 130 & 260 & 391 & $(6,1)$\\
19 & $6\to8$ & 391 & 390 & 130 & 521 & $(8,1)$\\
20 & mark $8$ & 521 & 520 & 1 & 522 & $(8,2)$\\
25 & $8\to10$ & 522 & 520 & 130 & 652 & $(10,2)$\\\midrule
28 & finish & 652 & \good{652} & 0 & 652 & $(10,2)$\\\bottomrule
\end{tabular}
\end{center}

\paragraph{Why can we omit the other turns?}
An off switch uses $U_0V_0$ and avoids $PU_1$.
Its gain is zero. An empty turn has no match.
Paid steps preserve the score, and swapping two interior centres
leaves it unchanged since both have value $F$. Thus after the
first zigzag step and until the last one, the score is
$Mh+F-W+y$. The unlisted thresholds are all zero.
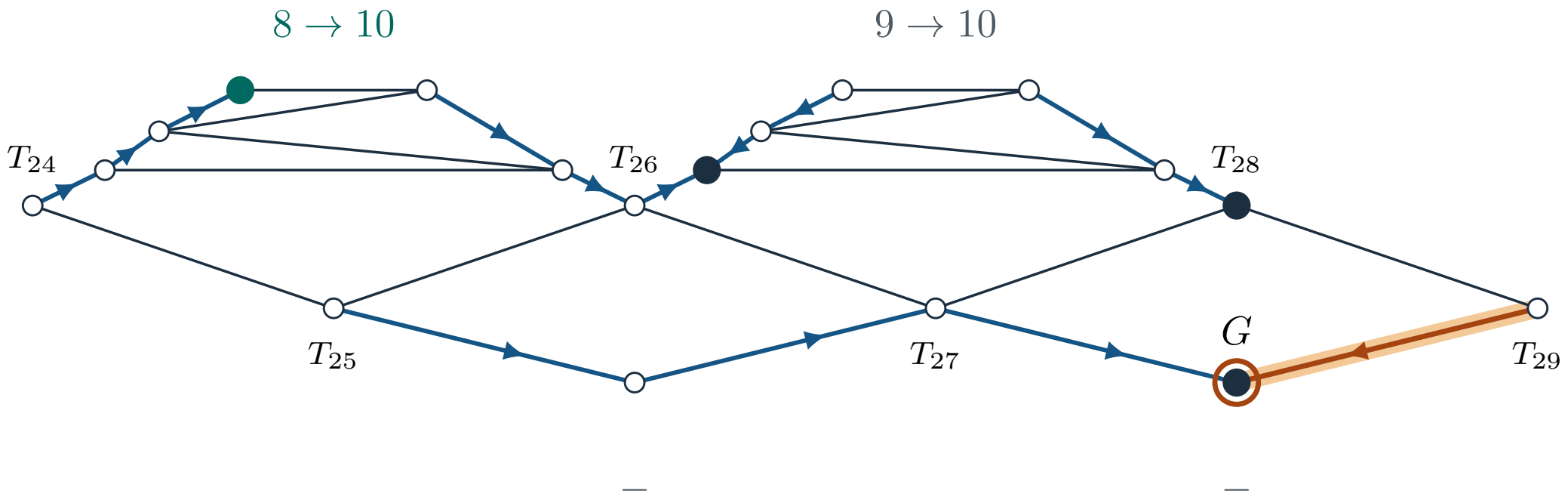
\illustration{finish}{The last turn is the weighted path
$T_{27},G,T_{29}$. The marked edge tests both the finish address
and the number of marks.}{
\begin{tikzpicture}[x=2.6383763837638377cm,y=1cm]
\coordinate (T24) at (0,0.45);
\coordinate (T25) at (1,-0.45);
\coordinate (T26) at (2,0.45);
\coordinate (T27) at (3,-0.45);
\coordinate (T28) at (4,0.45);
\coordinate (T29) at (5,-0.45);
\coordinate (u25) at (0.24,0.76);
\coordinate (P25) at (0.42000000000000004,1.1);
\coordinate (U25) at (0.69,1.46);
\coordinate (V25) at (1.31,1.46);
\coordinate (v25) at (1.76,0.76);
\coordinate (G26) at (2,-1.1);
\coordinate (u27) at (2.24,0.76);
\coordinate (P27) at (2.42,1.1);
\coordinate (U27) at (2.69,1.46);
\coordinate (V27) at (3.31,1.46);
\coordinate (v27) at (3.76,0.76);
\coordinate (G28) at (4,-1.1);
\draw[gold!46,line width=4.7pt,line cap=round] (G28)--(T29);
\draw[ink,line width=0.66pt](T24)--(T25);
\draw[ink,line width=0.66pt](T25)--(T26);
\draw[ink,line width=0.66pt](T26)--(T27);
\draw[ink,line width=0.66pt](T27)--(T28);
\draw[ink,line width=0.66pt](T28)--(T29);
\draw[ink,line width=0.66pt](u25)--(v25);
\draw[ink,line width=0.66pt](P25)--(v25);
\draw[ink,line width=0.66pt](P25)--(V25);
\draw[ink,line width=0.66pt](U25)--(V25);
\draw[ink,line width=0.66pt](u27)--(v27);
\draw[ink,line width=0.66pt](P27)--(v27);
\draw[ink,line width=0.66pt](P27)--(V27);
\draw[ink,line width=0.66pt](U27)--(V27);
\draw[blue,line width=1.1pt](T24)--(u25);
\draw[blue,-{Latex[length=1.95mm,width=1.7mm]},thick]($(T24)!.28!(u25)$)--($(T24)!.64!(u25)$);
\draw[blue,line width=1.1pt](u25)--(P25);
\draw[blue,-{Latex[length=1.95mm,width=1.7mm]},thick]($(u25)!.28!(P25)$)--($(u25)!.64!(P25)$);
\draw[blue,line width=1.1pt](P25)--(U25);
\draw[blue,-{Latex[length=1.95mm,width=1.7mm]},thick]($(P25)!.28!(U25)$)--($(P25)!.64!(U25)$);
\draw[blue,line width=1.1pt](v25)--(T26);
\draw[blue,-{Latex[length=1.95mm,width=1.7mm]},thick]($(v25)!.28!(T26)$)--($(v25)!.64!(T26)$);
\draw[blue,line width=1.1pt](V25)--(v25);
\draw[blue,-{Latex[length=1.95mm,width=1.7mm]},thick]($(V25)!.28!(v25)$)--($(V25)!.64!(v25)$);
\draw[blue,line width=1.1pt](T25)--(G26);
\draw[blue,-{Latex[length=1.95mm,width=1.7mm]},thick]($(T25)!.28!(G26)$)--($(T25)!.64!(G26)$);
\draw[blue,line width=1.1pt](G26)--(T27);
\draw[blue,-{Latex[length=1.95mm,width=1.7mm]},thick]($(G26)!.28!(T27)$)--($(G26)!.64!(T27)$);
\draw[blue,line width=1.1pt](T26)--(u27);
\draw[blue,-{Latex[length=1.95mm,width=1.7mm]},thick]($(T26)!.28!(u27)$)--($(T26)!.64!(u27)$);
\draw[blue,line width=1.1pt](P27)--(u27);
\draw[blue,-{Latex[length=1.95mm,width=1.7mm]},thick]($(P27)!.28!(u27)$)--($(P27)!.64!(u27)$);
\draw[blue,line width=1.1pt](U27)--(P27);
\draw[blue,-{Latex[length=1.95mm,width=1.7mm]},thick]($(U27)!.28!(P27)$)--($(U27)!.64!(P27)$);
\draw[blue,line width=1.1pt](v27)--(T28);
\draw[blue,-{Latex[length=1.95mm,width=1.7mm]},thick]($(v27)!.28!(T28)$)--($(v27)!.64!(T28)$);
\draw[blue,line width=1.1pt](V27)--(v27);
\draw[blue,-{Latex[length=1.95mm,width=1.7mm]},thick]($(V27)!.28!(v27)$)--($(V27)!.64!(v27)$);
\draw[blue,line width=1.1pt](T27)--(G28);
\draw[blue,-{Latex[length=1.95mm,width=1.7mm]},thick]($(T27)!.28!(G28)$)--($(T27)!.64!(G28)$);
\draw[red,line width=1.3pt](T29)--(G28);
\draw[red,-{Latex[length=1.95mm,width=1.7mm]},thick]($(T29)!.28!(G28)$)--($(T29)!.64!(G28)$);
\filldraw[draw=ink,fill=white,line width=.55pt](T24)circle(0.8549mm);
\filldraw[draw=ink,fill=white,line width=.55pt](T25)circle(0.8549mm);
\filldraw[draw=ink,fill=white,line width=.55pt](T26)circle(0.8549mm);
\filldraw[draw=ink,fill=white,line width=.55pt](T27)circle(0.8549mm);
\filldraw[draw=ink,fill=ink,line width=.55pt](T28)circle(1.1330000000000002mm);
\filldraw[draw=ink,fill=white,line width=.55pt](T29)circle(0.8549mm);
\filldraw[draw=ink,fill=white,line width=.55pt](u25)circle(0.8549mm);
\filldraw[draw=ink,fill=white,line width=.55pt](P25)circle(0.8549mm);
\filldraw[draw=sea,fill=sea,line width=.55pt](U25)circle(1.1330000000000002mm);
\filldraw[draw=ink,fill=white,line width=.55pt](V25)circle(0.8549mm);
\filldraw[draw=ink,fill=white,line width=.55pt](v25)circle(0.8549mm);
\filldraw[draw=ink,fill=white,line width=.55pt](G26)circle(0.8549mm);
\filldraw[draw=ink,fill=ink,line width=.55pt](u27)circle(1.1330000000000002mm);
\filldraw[draw=ink,fill=white,line width=.55pt](P27)circle(0.8549mm);
\filldraw[draw=ink,fill=white,line width=.55pt](U27)circle(0.8549mm);
\filldraw[draw=ink,fill=white,line width=.55pt](V27)circle(0.8549mm);
\filldraw[draw=ink,fill=white,line width=.55pt](v27)circle(0.8549mm);
\filldraw[draw=ink,fill=ink,line width=.55pt](G28)circle(1.1330000000000002mm);
\draw[red,line width=1.3pt](G28)circle(1.9055000000000002mm);
\node[font=\scriptsize,inner sep=0pt] at (0,0.86){$T_{24}$};
\node[font=\scriptsize,inner sep=0pt] at (1,-0.86){$T_{25}$};
\node[font=\scriptsize,inner sep=0pt] at (2,0.86){$T_{26}$};
\node[font=\scriptsize,inner sep=0pt] at (3,-0.86){$T_{27}$};
\node[font=\scriptsize,inner sep=0pt] at (4,0.86){$T_{28}$};
\node[font=\scriptsize,inner sep=0pt] at (5,-0.86){$T_{29}$};
\node[font=\small,text=sea]at(1,2.04){$8\to 10$};
\node[font=\small,text=quiet]at(2,-2.04){$-$};
\node[font=\small,text=quiet]at(3,2.04){$9\to 10$};
\node[font=\small,text=quiet]at(4,-2.04){$-$};
\node[above=2mm,font=\small]at(G28){$G$};
\end{tikzpicture}}
At $G$ in \figref{finish} the budget is $3055+652=3707$, exactly the cost to
enter $T_{29}$. The agent can now step to the dot at $T_{28}$,
leaving the marker at $T_{29}$. Omitting the mark at $8$
would still let the counter reach $10$, but the last payment
would fail by one.

\begin{lemma}[Crossing]\label{lem:crossing}
From the left pattern the prescribed sequence of reads and
zigzag steps reaches the right pattern exactly for a valid
selection. It preserves all bits.
\end{lemma}
\begin{proof}
The first step to $T_0$ puts the marker at $T_1$. The first paid
edge tests $F-W\ge0$. Each unread switch still has its $V_s$ dot.
The read replaces it by $U_s$ and the next free step advances the
marker. At a one, the special edge tests the score before the
match supplies the gain. All gains are nonnegative, so no
zero threshold can fail after the first test. The last paid
edge tests $MT+n-1$. These are exactly the tests of \lemref{valid}.
The last zigzag step gives the right pattern.
\end{proof}

\paragraph{Changing the word while keeping the marks.}
The marker now stays at $T_{29}$ and the agent starts at $T_{28}$.
It can walk along the upper row. We must change the four switches that differ in \figref{return}.
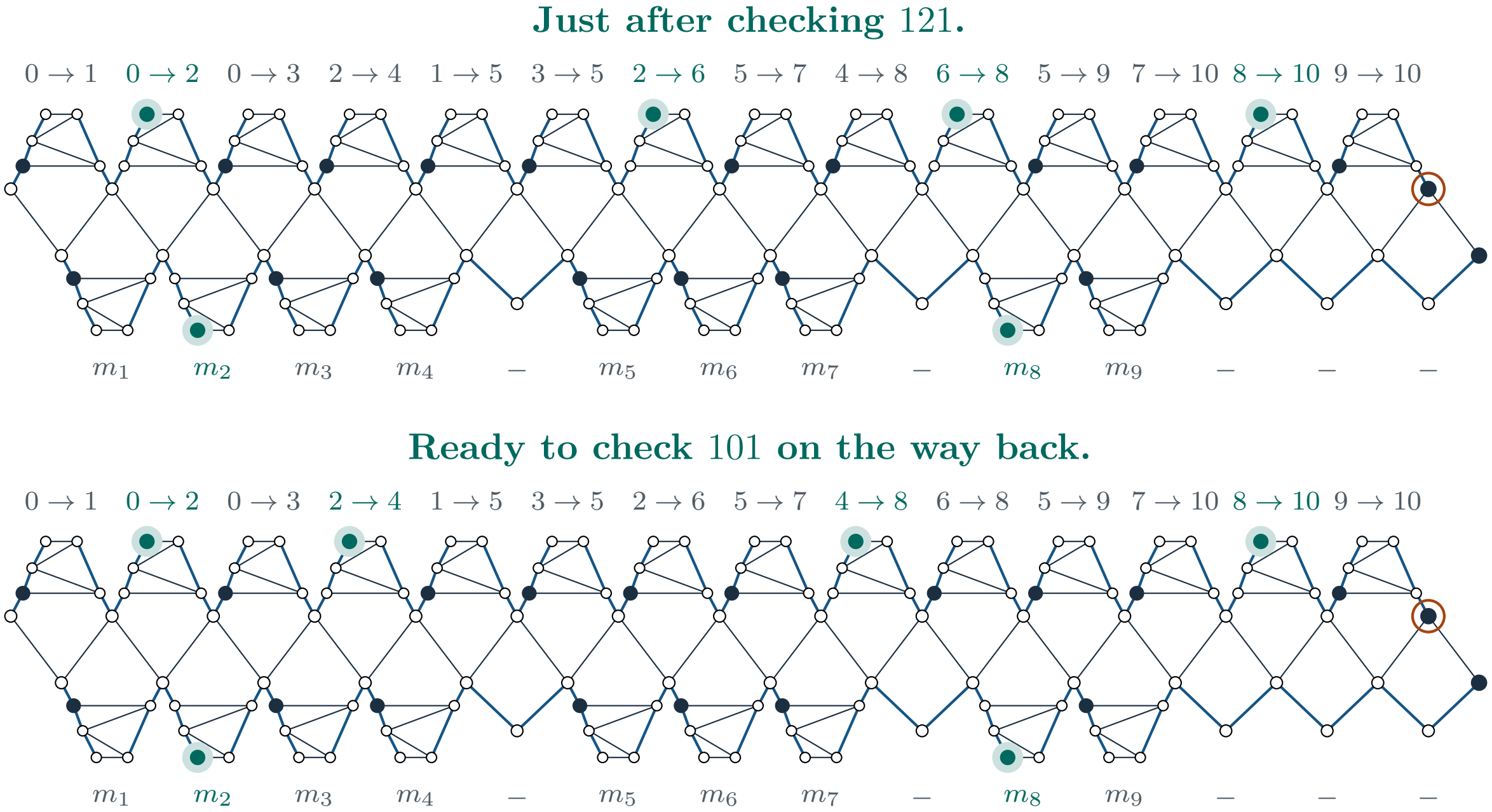
\illustration{return}{The right end before and after changing the
upper switches. The lower row has exactly the same two marks.
At this end the switch dots are on the $U$ arms.}{
\good{Just after checking $121$.}\par\smallskip
\fullgraph{1}{3,4,13,19,20,25}
\par\medskip
\good{Ready to check $101$ on the way back.}\par\smallskip
\fullgraph{1}{3,4,7,17,20,25}}

\paragraph{Writing from the right.}
Read backwards past the switches to the right of the chosen one.
To turn a zero into a one, take
\[
 \underbrace{B,V_0,U_0,P}_{\text{use the old match}},\
 \underbrace{V_0,V_1,P}_{\text{write}},\
 \underbrace{U_1,V_1,V_0,B}_{\text{use the new match}} .
\]
The first match puts the other dot at $V_0$. The loop moves it
to $V_1$, and the last match leaves a one at $U_1$. Reverse this
walk to erase a one. Undo the approach after each edit.
Each approach and return uses matches, and only the loop leaves
an external $P$. Thus the end marker covers all payments.

Erase $2\to6$ and $6\to8$. Set $2\to4$ and $4\to8$.
The new path costs $19+15+18+3=55$ and visits both marks.
By \lemref{crossing} its forward check would succeed.
Follow that check backwards from the right pattern, then erase
the marks at the left. The budget agrees at the join because
the dots determine it by~\eqref{eq:potential}.

The same construction realizes any legal edit. Mark the
unchanged letters, check the old word on the outward crossing
and write the new word at the right end. On the return
crossing, follow the check of the new word in reverse. Erasing
the marks restores the prescribed left pattern for the new
word, so we can concatenate these walks for successive edits.

\subsection{Why every successful walk gives a word sequence}\label{sec:converse}

Take a shortest walk between the prescribed configurations.
It cannot take a step and immediately undo it, since the reversal
would restore the position, the arrows and the budget.
We show first that it cannot write during a crossing, and then
that it cannot turn back halfway through one.

\paragraph{The tempting shortcut.}
At turn~13 try reaching $V_1$ directly from $P$ as in \figref{detour}.
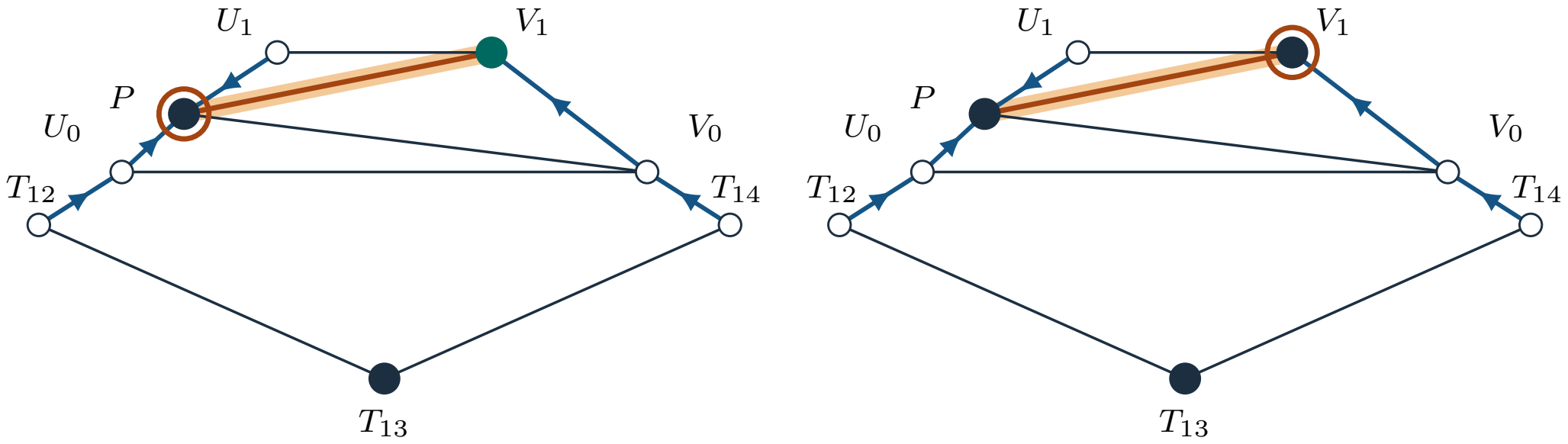
\illustration{detour}{The free step leaves the dot at $P$ external.
The agent at $V_1$ has budget $132$. It cannot pay $3029$ to
move on to $V_0$, and $U_1$ has no dot.}{
\begin{tikzpicture}[x=2.9958677685950414cm,y=1.48cm]
\coordinate (T12) at (0,0.45);
\coordinate (T13) at (1,-0.45);
\coordinate (T14) at (2,0.45);
\coordinate (u13) at (0.24,0.76);
\coordinate (P13) at (0.42000000000000004,1.1);
\coordinate (U13) at (0.69,1.46);
\coordinate (V13) at (1.31,1.46);
\coordinate (v13) at (1.76,0.76);
\draw[gold!46,line width=4.7pt,line cap=round] (P13)--(V13);
\draw[ink,line width=0.66pt](T12)--(T13);
\draw[ink,line width=0.66pt](T13)--(T14);
\draw[ink,line width=0.66pt](u13)--(v13);
\draw[ink,line width=0.66pt](P13)--(v13);
\draw[red,line width=1.3pt](P13)--(V13);
\draw[ink,line width=0.66pt](U13)--(V13);
\draw[blue,line width=1.1pt](T12)--(u13);
\draw[blue,-{Latex[length=1.95mm,width=1.7mm]},thick]($(T12)!.28!(u13)$)--($(T12)!.64!(u13)$);
\draw[blue,line width=1.1pt](u13)--(P13);
\draw[blue,-{Latex[length=1.95mm,width=1.7mm]},thick]($(u13)!.28!(P13)$)--($(u13)!.64!(P13)$);
\draw[blue,line width=1.1pt](U13)--(P13);
\draw[blue,-{Latex[length=1.95mm,width=1.7mm]},thick]($(U13)!.28!(P13)$)--($(U13)!.64!(P13)$);
\draw[blue,line width=1.1pt](T14)--(v13);
\draw[blue,-{Latex[length=1.95mm,width=1.7mm]},thick]($(T14)!.28!(v13)$)--($(T14)!.64!(v13)$);
\draw[blue,line width=1.1pt](v13)--(V13);
\draw[blue,-{Latex[length=1.95mm,width=1.7mm]},thick]($(v13)!.28!(V13)$)--($(v13)!.64!(V13)$);
\filldraw[draw=ink,fill=white,line width=.55pt](T12)circle(0.9711mm);
\filldraw[draw=ink,fill=ink,line width=.55pt](T13)circle(1.287mm);
\filldraw[draw=ink,fill=white,line width=.55pt](T14)circle(0.9711mm);
\filldraw[draw=ink,fill=white,line width=.55pt](u13)circle(0.9711mm);
\filldraw[draw=ink,fill=ink,line width=.55pt](P13)circle(1.287mm);
\draw[red,line width=1.3pt](P13)circle(2.1645mm);
\filldraw[draw=ink,fill=white,line width=.55pt](U13)circle(0.9711mm);
\filldraw[draw=sea,fill=sea,line width=.55pt](V13)circle(1.287mm);
\filldraw[draw=ink,fill=white,line width=.55pt](v13)circle(0.9711mm);
\node[font=\scriptsize,inner sep=0pt] at (-.02,0.66){$T_{12}$};
\node[font=\scriptsize,inner sep=0pt] at (1,-0.71){$T_{13}$};
\node[font=\scriptsize,inner sep=0pt] at (2.02,0.66){$T_{14}$};
\node[font=\scriptsize,inner sep=0pt] at (0.07,1.02){$U_{0}$};
\node[font=\scriptsize,inner sep=0pt] at (.24,1.2){$P$};
\node[font=\scriptsize,inner sep=0pt] at (0.57,1.64){$U_{1}$};
\node[font=\scriptsize,inner sep=0pt] at (1.43,1.64){$V_{1}$};
\node[font=\scriptsize,inner sep=0pt] at (1.93,1.02){$V_{0}$};
\end{tikzpicture}\hspace{.38cm}\begin{tikzpicture}[x=2.9958677685950414cm,y=1.48cm]
\coordinate (T12) at (0,0.45);
\coordinate (T13) at (1,-0.45);
\coordinate (T14) at (2,0.45);
\coordinate (u13) at (0.24,0.76);
\coordinate (P13) at (0.42000000000000004,1.1);
\coordinate (U13) at (0.69,1.46);
\coordinate (V13) at (1.31,1.46);
\coordinate (v13) at (1.76,0.76);
\draw[gold!46,line width=4.7pt,line cap=round] (P13)--(V13);
\draw[ink,line width=0.66pt](T12)--(T13);
\draw[ink,line width=0.66pt](T13)--(T14);
\draw[ink,line width=0.66pt](u13)--(v13);
\draw[ink,line width=0.66pt](P13)--(v13);
\draw[red,line width=1.3pt](P13)--(V13);
\draw[ink,line width=0.66pt](U13)--(V13);
\draw[blue,line width=1.1pt](T12)--(u13);
\draw[blue,-{Latex[length=1.95mm,width=1.7mm]},thick]($(T12)!.28!(u13)$)--($(T12)!.64!(u13)$);
\draw[blue,line width=1.1pt](u13)--(P13);
\draw[blue,-{Latex[length=1.95mm,width=1.7mm]},thick]($(u13)!.28!(P13)$)--($(u13)!.64!(P13)$);
\draw[blue,line width=1.1pt](U13)--(P13);
\draw[blue,-{Latex[length=1.95mm,width=1.7mm]},thick]($(U13)!.28!(P13)$)--($(U13)!.64!(P13)$);
\draw[blue,line width=1.1pt](T14)--(v13);
\draw[blue,-{Latex[length=1.95mm,width=1.7mm]},thick]($(T14)!.28!(v13)$)--($(T14)!.64!(v13)$);
\draw[blue,line width=1.1pt](v13)--(V13);
\draw[blue,-{Latex[length=1.95mm,width=1.7mm]},thick]($(v13)!.28!(V13)$)--($(v13)!.64!(V13)$);
\filldraw[draw=ink,fill=white,line width=.55pt](T12)circle(0.9711mm);
\filldraw[draw=ink,fill=ink,line width=.55pt](T13)circle(1.287mm);
\filldraw[draw=ink,fill=white,line width=.55pt](T14)circle(0.9711mm);
\filldraw[draw=ink,fill=white,line width=.55pt](u13)circle(0.9711mm);
\filldraw[draw=ink,fill=ink,line width=.55pt](P13)circle(1.287mm);
\draw[red,line width=1.3pt](V13)circle(2.1645mm);
\filldraw[draw=ink,fill=white,line width=.55pt](U13)circle(0.9711mm);
\filldraw[draw=ink,fill=ink,line width=.55pt](V13)circle(1.287mm);
\filldraw[draw=ink,fill=white,line width=.55pt](v13)circle(0.9711mm);
\node[font=\scriptsize,inner sep=0pt] at (-.02,0.66){$T_{12}$};
\node[font=\scriptsize,inner sep=0pt] at (1,-0.71){$T_{13}$};
\node[font=\scriptsize,inner sep=0pt] at (2.02,0.66){$T_{14}$};
\node[font=\scriptsize,inner sep=0pt] at (0.07,1.02){$U_{0}$};
\node[font=\scriptsize,inner sep=0pt] at (.24,1.2){$P$};
\node[font=\scriptsize,inner sep=0pt] at (0.57,1.64){$U_{1}$};
\node[font=\scriptsize,inner sep=0pt] at (1.43,1.64){$V_{1}$};
\node[font=\scriptsize,inner sep=0pt] at (1.93,1.02){$V_{0}$};
\end{tikzpicture}}

\begin{lemma}[No writing during a check]\label{lem:nowrite}
On a shortest solution no writing edge is used while the marker
is interior. No external dot at a vertex $P$ can persist across
a zigzag step.
\end{lemma}
\begin{proof}
At any configuration the agent has at most one free move.
At a centre its free neighbours are centres in the other row,
where only the marker has a dot. Inside a switch all its free
neighbours are on the other arm, which belongs to a single
weighted path and hence has at most one dot. An empty middle
vertex has no free neighbours.

With an interior marker and any external $P$, the score is
negative by the choice of $K$. All paid moves are impossible.
There is at most one exit, and the step back to the preceding
configuration already accounts for it. Neither prescribed
endpoint contains an external $P$. Thus a free shortcut may
be legal, but it forces an immediate return. Deleting these
two steps preserves the endpoints, so no shortest solution
takes the shortcut.

A writing step leaves $P$ external on one side of the move and
does not change the marker. A zigzag step leaves all switch dots
fixed and has an interior marker on at least one side, since
the two extreme centres are not adjacent. Both conclusions follow.
\end{proof}

\paragraph{Why the two end patterns are forced.}
Just before leaving the left end or just after returning,
the marker is at $T_0$ and the agent is at its only zigzag
neighbour $T_1$. There is no external $P$ by
\lemref{nowrite}. Trace either row from the left. Its first
weighted path already has its dot at the centre. Thus the first
switch must put its external dot on the farther arm, at some
$V_s$. This uses up the next path's dot. Repeating proves the
left pattern, including when empty turns occur. Tracing from
the other end gives the right pattern. This will let us apply \lemref{crossing} in either
direction.

\paragraph{Why the agent cannot turn around.}
Suppose a zigzag step leaves the marker at an interior centre
$T_j$. Another zigzag step must follow eventually, since the
target has its marker at $T_0$. Until then the agent walks
in the opposite row.

\paragraph{Keep just one match per switch.}
By \lemref{nowrite} no writing edge is usable on this part of
the walk, and the external dot in each switch is at $U_s$ or
$V_s$. Only the match $U_sV_s$ can reach it. Taking this match
leaves the other dot external with the same index $s$.
Paid moves preserve all external dots. Hence the bits stay fixed
and we may discard the unused match as well.

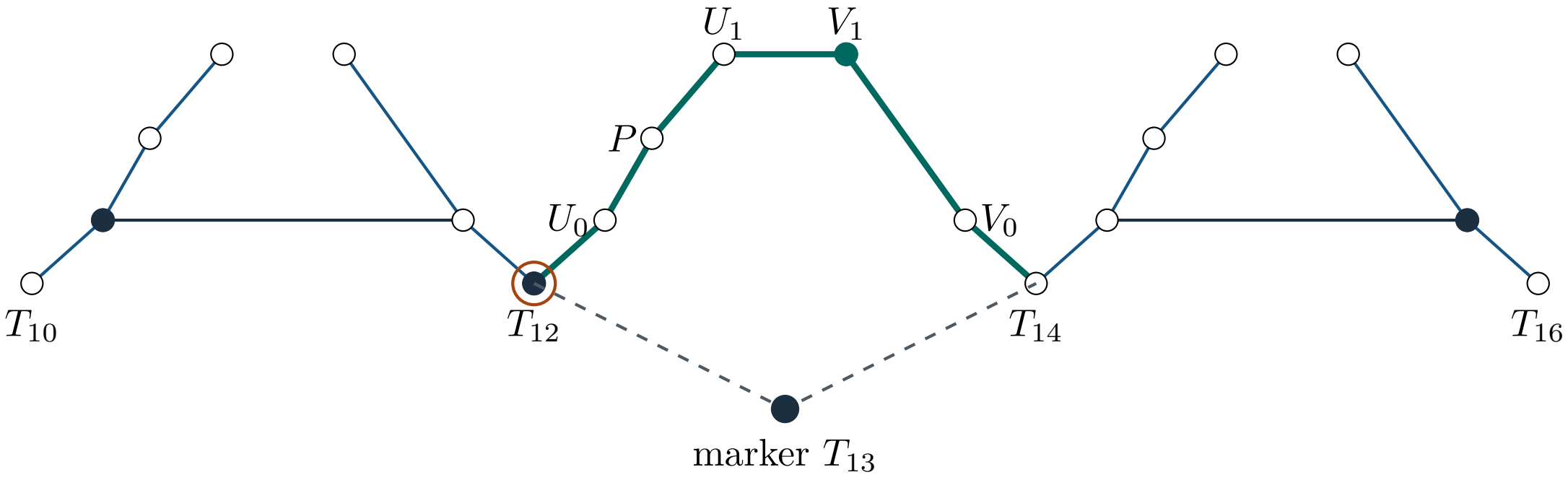
\illustration{route}{The upper row at turns 11, 13 and 15 after
these deletions. The bits are $0,1,0$. The only centres adjacent
to the marker $T_{13}$ are $T_{12}$ and $T_{14}$.}{
\begin{tikzpicture}[x=1cm,y=1cm,font=\small]
\foreach \x/\j in {0/10,4.6/12,9.2/14,13.8/16}{
\coordinate(t\j)at(\x,0);
\node[below=3pt]at(t\j){$T_{\j}$};}
\foreach \x/\a/\b/\s in {0/10/12/0,4.6/12/14/1,9.2/14/16/0}{
\begin{scope}[shift={(\x,0)}]
\coordinate(u)at(.65,.58);\coordinate(p)at(1.08,1.33);
\coordinate(U)at(1.74,2.1);\coordinate(v)at(3.95,.58);\coordinate(V)at(2.86,2.1);
\draw[blue,thick](0,0)--(u)--(p)--(U)(4.6,0)--(v)--(V);
\ifnum\s=1
\draw[sea,ultra thick](0,0)--(u)--(p)--(U)--(V)--(v)--(4.6,0);
\node[above]at(U){$U_1$};\node[above]at(V){$V_1$};
\node[left]at(p){$P$};\node[right]at(v){$V_0$};\node[left]at(u){$U_0$};
\else \draw[ink,thick](u)--(v);\fi
\foreach \v in {u,p,U,v,V}\draw[fill=white](\v)circle(1mm);
\end{scope}}
\foreach \j in {10,12,14,16}\draw[fill=white](t\j)circle(1mm);
\fill[ink](.65,.58)circle(1.1mm) (t12)circle(1.1mm) (13.15,.58)circle(1.1mm);
\fill[sea](7.46,2.1)circle(1.1mm);
\draw[red,thick](t12)circle(1.95mm);
\draw[dashed,quiet,thick](t12)--(6.9,-1.15)--(t14);
\fill[ink](6.9,-1.15)circle(1.3mm);
\node[below=4pt]at(6.9,-1.15){marker $T_{13}$};
\end{tikzpicture}}

After these deletions the row is a tree. Its weighted paths
are disjoint, and each retained match joins two consecutive
paths in a line. An empty turn simply extends one path.
In particular, the green route in \figref{route} is the unique
path between the two indicated centres.

\begin{lemma}[Forced route]\label{lem:forced}
Once the marker leaves an extreme centre, it visits the centres
in order until it reaches the opposite extreme. The crossing
checks a valid selection and preserves it.
\end{lemma}
\begin{proof}
A walk in a tree with no immediate backtrack is a simple path.
Indeed, in a nonempty closed subwalk a vertex farthest from
its start would have to depart by the edge on which it arrived.

The agent entered the row at $T_{j-1}$ or $T_{j+1}$.
Only these centres can reach the marker. Returning from the entry
centre would force an empty row path, so the two zigzag steps
would cancel. The agent must follow the unique path to the
other centre. This is the read of turn $j$, in one direction or
the other. Thus if the marker arrived from $T_{j-1}$ it next
moves to $T_{j+1}$, and conversely. At a crossing from the left
we obtain exactly \lemref{crossing}. Reverse a crossing from the
right to apply the same lemma.
\end{proof}

\begin{proof}[Proof of \thmref{mcl}]
While the marker stays at $T_0$, the agent stays in the lower
row, so the selected arcs cannot change. While it stays at
$T_{m+1}$, the agent stays in the upper row, so the marks
cannot change. By \lemref{forced} every trip out and back
checks two paths against the same marks. The paths agree in
at least $n-1$ columns. The prescribed configurations both
have marker $T_0$. Reading the words on successive returns
and deleting repetitions gives the required reconfiguration.
With no trip the word cannot change at all. The converse was
proved in \secref{complete}.

\paragraph{Outerplane drawing.}
Place the upper row from left to right and the lower row from
right to left around a disk. In either row, read from left to
right, the order within a switch is $A,U_0,P,U_1,V_1,V_0,B$.
The two matches nest and the writing edges fit between them.
The zigzag joins the centres in order between the rows.
All weighted edges lie on the boundary and form disjoint paths.

\paragraph{Bandwidth six.}
Put $T_0$ first and $T_{m+1}$ last. Between them list turns
in order, using
\[
  U_0,\ T_j,\ P,\ U_1,\ V_1,\ V_0
  \qquad\text{or}\qquad G,\ T_j
\]
for a switch or an empty turn. Each centre comes second in its
block. Consecutive centres are at distance at most six (\figref{band}).
The first vertex of a block is at most five positions after
$T_{j-1}$ and the last is at most two before $T_{j+1}$.
In an empty turn $G$ is at most three before $T_{j+1}$.
All edges within a block span at most five positions.

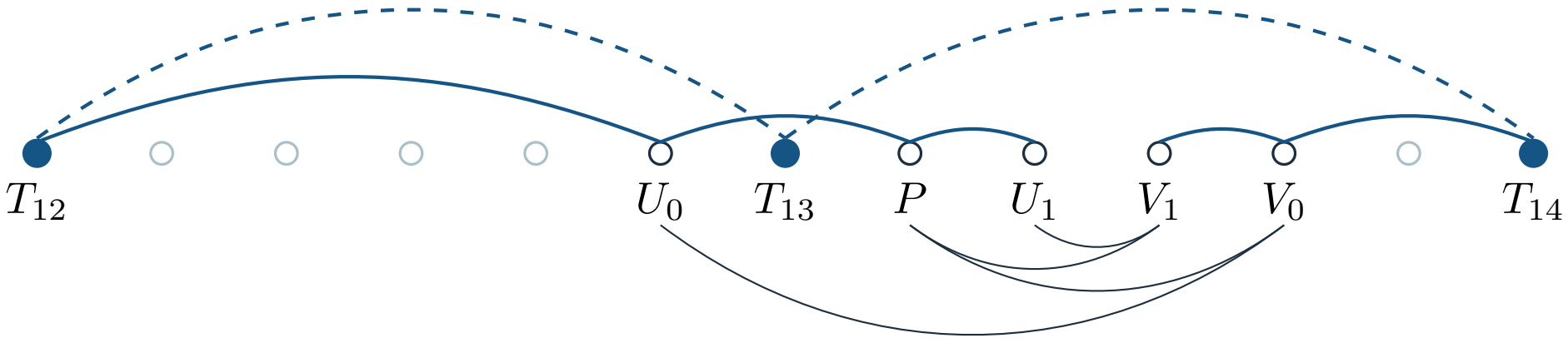
\illustration{band}{Positions in the ordering around turn 13.
The three blue centres are six positions apart. The dashed edges
form the zigzag. Below the labels are the four ordinary edges
of the switch. Grey circles belong to neighbouring turns.}{
\begin{tikzpicture}[x=.99cm,y=1cm,font=\small]
\foreach \x in {0,...,12}\node[vertex,draw=faint] at(\x,0){};
\foreach \x/\l in {0/T_{12},5/U_0,6/T_{13},7/P,8/U_1,9/V_1,10/V_0,12/T_{14}}
 \node[vertex,label=below:{$\l$}]at(\x,0){};
\foreach \x in {0,6,12}\node[token,draw=edgeblue,fill=edgeblue]at(\x,0){};
\foreach \a/\b in {0/6,6/12}\draw[edgeblue,dashed,thick](\a,.12)to[bend left=36](\b,.12);
\foreach \a/\b in {0/5,5/7,7/8,9/10,10/12}
 \draw[edgeblue,thick](\a,.09)to[bend left=21](\b,.09);
\foreach \a/\b in {5/10,7/9,7/10,8/9}
 \draw[ink](\a,-.57)to[bend right=37](\b,-.57);
\end{tikzpicture}}
\paragraph{Size.}
For fixed $H$ there are $O(n)$ arcs of bounded length. Each
price is $O(n)$, $F,M=O(n^2)$ and $D=O(n)$, so $K=O(n^3)$.
The graph has $O(n)$ vertices and edges and all numbers can
be written in unary in polynomial time. Membership was proved
in \secref{potential}.
\end{proof}

\subsection{Restricting the costs to one and two}\label{sec:small}

We can replace the large payments by longer walks. The order
in which we process the resulting graph will also give the
pathwidth bound in \secref{five}.

\begin{corollary}\label{cor:small}
MCL is \PSPACE-complete on outerplanar graphs of pathwidth at
most four even when the weighted edges form vertex-disjoint paths
on the outer face, each weighted edge has costs $1$ and $2$ at
its two ends, and both prescribed budgets are one.
\end{corollary}
\begin{proof}
Start with the edge of costs $3,5$ from \figref{rules}.
In \figref{subdivide} two steps that each lose one unit lower the budget from four to
two. Four steps that each gain one unit then raise it to six.
With only two units at the start, the second payment fails.
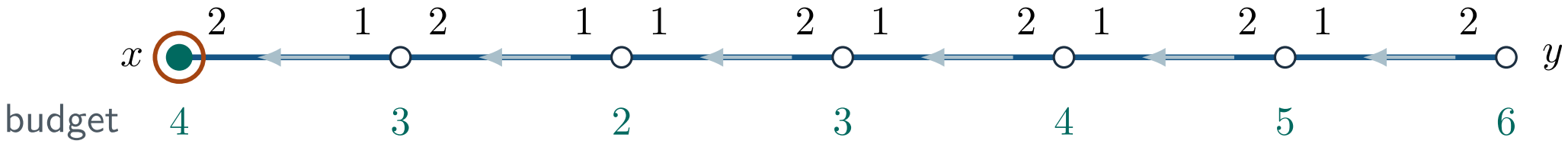
\illustration{subdivide}{A replacement path before traversal from
$x$ to $y$. The numbers beside each edge are the costs at its
ends. The bottom row gives the budget on reaching each vertex.}{
\begin{tikzpicture}[x=1.92cm,y=1cm,font=\small]
\foreach \i in {0,...,5}{
 \pgfmathtruncatemacro{\j}{\i+1}
 \wed{\j,0}{\i,0}
 \ifnum\i<2 \def\lcost{2}\def\rcost{1}\else\def\lcost{1}\def\rcost{2}\fi
 \node at (\i+.17,.31){$\lcost$};\node at (\i+.83,.31){$\rcost$};}
\foreach \i/\q in {0/4,1/3,2/2,3/3,4/4,5/5,6/6}{
 \node[vertex]at(\i,0){};\node[sea]at(\i,-.56){$\q$};}
\node[sel]at(0,0){};\node[agent]at(0,0){};
\node[left=5pt] at (0,0){$x$};\node[right=5pt]at(6,0){$y$};
\node[tag,anchor=east]at(-.2,-.56){budget};
\end{tikzpicture}}

In the construction of \thmref{mcl}, first add one to every
cost and both prescribed budgets. This increases the budget along
every walk by one and preserves every comparison, including in
reverse. Now every cost is at least two. Replace a weighted edge
with costs $a,b$ by a path with the following cost pairs, listed
from $x$ to $y$.
\[
 \underbrace{(2,1),\ldots,(2,1)}_{a-1\ \text{edges}},\qquad
 \underbrace{(1,2),\ldots,(1,2)}_{b-1\ \text{edges}} .
\]
Orient each path towards its prescribed head. Before the last
loss the budget is $Q-(a-2)$, which covers two exactly when
$Q\ge a$. At least one unit then remains, enough for every
gain. We arrive with $Q-(a-1)+(b-1)=Q-a+b$. The reverse
traversal exchanges $a,b$.

Between visits to original vertices, cancel immediate backtracks.
They restore every arrow and the budget. On a path this leaves
either no move or a full traversal. At every visit to an original
vertex each replacement path therefore points to one end, giving
the original availability tests. In particular the last step
checks the other incident edges at the destination.

\paragraph{One path suffices for both prescribed budgets.}
The two shifted budgets are both $3K+1$, with agent at $T_1$.
Attach a fresh path of $3K$ weighted edges, with costs $(1,2)$
from leaf to root. Join its root to $T_1$ by an ordinary edge.
At both endpoints of the instance put the agent at the leaf
with budget one and orient this path towards the leaf.
The initial climb gives $3K+1$ at $T_1$ and the final descent
undoes it. A walk that never reaches $T_1$ cannot change the
word. Otherwise, keep the walk from its first to its last visit
to $T_1$ and delete all excursions into the added path. Each
such excursion restores the same arrows and budget.

\paragraph{A sweep with at most five vertices per bag.}
All paths have polynomial length. The new path attaches by an
ordinary edge, so the weighted components are still paths on the
outer face. It remains to check the width. We give the sweep
explicitly in \figref{sweep} so that we can use the same order for token sliding.

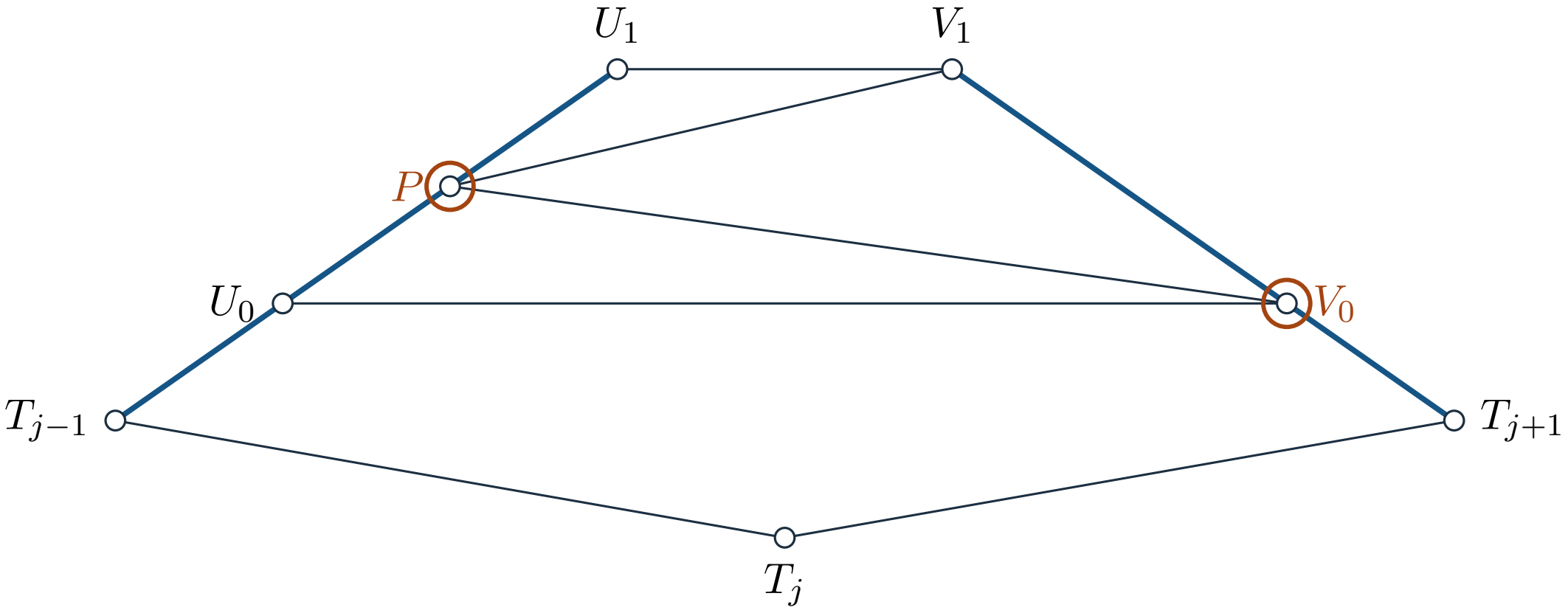
\illustration{sweep}{The order for one switch, with subdivision
vertices suppressed. Keep $T_j$ throughout. The red labels
indicate vertices retained while the opposite arm is processed.}{
\begin{tikzpicture}[x=1.5cm,y=1.05cm]
\foreach \v/\xx/\yy in {A/0/0,u/1/1,p/2/2,U/3/3,V/5/3,v/7/1,B/8/0,t/4/-1}
 \coordinate (\v)at(\xx,\yy);
\draw[weighted](A)--(u)--(p)--(U) (V)--(v)--(B);
\draw[ordinary](A)--(t)--(B) (u)--(v)--(p)--(V)--(U);
\foreach \v/\lab/\pos in {A/T_{j-1}/left,u/U_0/left,U/U_1/above,V/V_1/above,B/T_{j+1}/right,t/T_j/below}
 \node[vertex,label=\pos:{$\lab$}] at (\v){};
\node[vertex,label=left:{\textcolor{rust}{$P$}}] at (p){};
\node[vertex,label=right:{\textcolor{rust}{$V_0$}}] at (v){};
\node[agent]at(p){};\node[agent]at(v){};
\end{tikzpicture}}

Sweep the added path first, keeping $T_1$ and taking consecutive
pairs up to the root. In turn $j$ start with $\{T_{j-1},T_j\}$
and keep $T_j$. To \emph{replace} $p$ by $q$, take consecutive
pairs along the subdivision path from $p$ to $q$, retaining the
specified other vertices. Occasionally we keep an endpoint too.

For an empty turn replace $T_{j-1}$ by $G$ and then $G$ by
$T_{j+1}$. For a switch do the following.
\begin{enumerate}
\item Replace $T_{j-1}$ by $U_0$. Introduce $V_0$, covering
the zero match. Retain $V_0$ through step 4.
\item Replace $U_0$ by $P$, then $P$ by $U_1$, keeping $P$
during this second replacement.
\item Introduce $V_1$ to form $\{T_j,V_0,P,U_1,V_1\}$.
This covers the one match and both writing edges. Drop $P,U_1$.
\item Replace $V_1$ by $V_0$, retaining $V_0$ throughout.
\item Replace $V_0$ by $T_{j+1}$.
\end{enumerate}
End with $\{T_j,T_{j+1}\}$. These pairs cover the zigzag.
Every vertex occurs consecutively and each replacement uses
at most three vertices on its path and two outside it. This
gives width at most four.
\end{proof}

The small costs come at a price in bandwidth. Each turn has an
edge incident with a centre of cost at least $K$, so there are
$\Omega(mK)$ vertices. Every vertex is within $O(K)$ steps of
the zigzag and $m=O(K)$, giving diameter $O(K)$. In any ordering
the first and last vertices are at most the bandwidth times
the diameter apart. Hence the bandwidth grows as $\Omega(m)$.

\endgroup
\section{From mobile constraint logic to token sliding}\label{sec:simulation}

Return to the move in \figref{rules}. The agent starts at $x$ with
budget $4$, pays $3$, moves to $y$ and collects $5$. We want the
tokens to carry out the same calculation. The difficulty is the
order of payment. If the tokens could use the refund first, even
an agent with budget $2$ could get across.

We first construct an interlock that must give up its entire load
before it can reverse. We then show how the space for this load
identifies both the agent's location and its ability to pay.
Only the rules of MCL and~\eqref{eq:conservation} are needed from
the preceding sections.

\subsection{Moving space along a path}\label{sec:paths}

In this section $P$ denotes a path capacity. Give each vertex $z$
a private path of $2P$ vertices, starting
at $z$ itself. Call $z$ the \emph{port} and number positions
from $0$ at the port. Each of the $P$ disjoint consecutive pairs
holds at most one token. If the path holds $P-D_z$ tokens,
its \emph{deficit} $D_z$ counts the free places.
In the \emph{standard placement} the tokens occupy the $P-D_z$
odd positions farthest from the port. In particular, $z$ is empty.

\begin{lemma}[Rearranging a path]\label{lem:path}
Suppose an induced path has no occupied neighbour outside it.
Any two independent placements of the same size on it are
connected by slides along the path, keeping the exterior fixed.
\end{lemma}
\begin{proof}
Pack the tokens towards position $0$, in order from that end.
Token $i$ stops at $2(i-1)$. Its predecessor has stopped two
positions earlier and it moves away from its successor.
Both placements pack to the same set, so reverse the second packing.
\end{proof}

\begin{figure}[!htbp]
\centering
\begin{tikzpicture}[x=.75cm,y=1cm]
\foreach \j/\t/\pts in {0/{Before}/{0,7,9,11},-1/{After}/{0,2,4,11}}{
 \node[tag,anchor=east] at (-.52,\j){\t};
 \draw[ordinary] (0,\j)--(11,\j);
 \draw[weighted] (5,\j)--(6,\j);
 \foreach \i in {0,...,11}\node[vertex] at (\i,\j){};
 \foreach \i in \pts \node[token] at (\i,\j){};
}
\node[lab] at (5,.36){$x$}; \node[lab] at (6,.36){$y$};
\node[lab] at (2,.42){$D_x=2$}; \node[lab] at (9,.42){$D_y=0$};
\node[lab] at (2,-1.43){$D_x=0$}; \node[lab] at (9,-1.43){$D_y=2$};
\draw[arr] (6.65,-.5)--(4.35,-.5);
\node[lab,anchor=west] at (6.8,-.5){tokens};
\end{tikzpicture}
\caption{Transferring two free places from $x$ to $y$ for $P=3$.
The blue edge joins the two ports. Both paths start and finish in
standard placement.}\label{fig:private}
\end{figure}
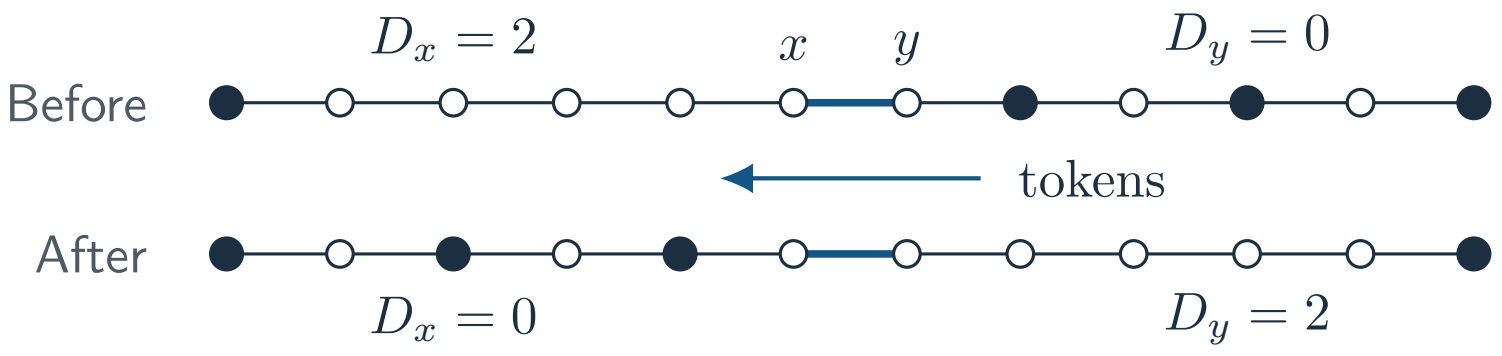

The two private paths joined by $xy$ form one induced path (\figref{private}).
If its exterior is clear, \lemref{path} changes deficits
$(d,0)$ to $(0,d)$ because the total token count stays $2P-d$.
This is all we need for an ordinary edge. For a weighted edge we
retain $xy$ but attach an interlock that controls access to it.

\subsection{Building the interlock}\label{sec:interlock}

Let $a$ and $b$ be the numbers of tokens we want the interlock
to release through $x$ and $y$, respectively. They can be any
positive integers. Count the ports on their private paths.
Only the other vertices of the interlock form its \emph{interior}.
A port is \emph{clear} if it has no occupied neighbour in the
interior and \emph{blocked} if it has at least two. Two neighbours
prevent even a slide from one of them onto the port.

\begin{figure}[!htbp]
\centering
\begin{tikzpicture}[x=.91cm,y=.89cm]
\foreach \dx/\pts/\t in {0/{2,5}/{Two tokens, port clear},8.2/{2,4,6}/{Three tokens, port blocked}}{
 \begin{scope}[shift={(\dx,0)}]
 \foreach \i in {1,4}\fill[edgeblue!8,rounded corners] (\i-.35,-.32) rectangle (\i+2.35,.32);
 \draw[weighted] (1,0)--(6,0);
 \foreach \i in {1,3,4,6}\draw[ordinary](3.5,-1.38)--(\i,0);
 \foreach \i in {1,...,6}{\node[vertex] at (\i,0){};
   \node[lab] at (\i,.6){$\i$};}
 \foreach \i in \pts \node[token] at (\i,0){};
 \node[vertex] at (3.5,-1.38){}; \node[lab] at (3.5,-1.75){$x$};
 \node[tag] at (3.5,-2.35){\t};
 \end{scope}}
\end{tikzpicture}
\caption{The two triples for $k=1$. On the right, the tokens at
$4$ and $6$ prevent any slide onto $x$.}\label{fig:bank}
\end{figure}
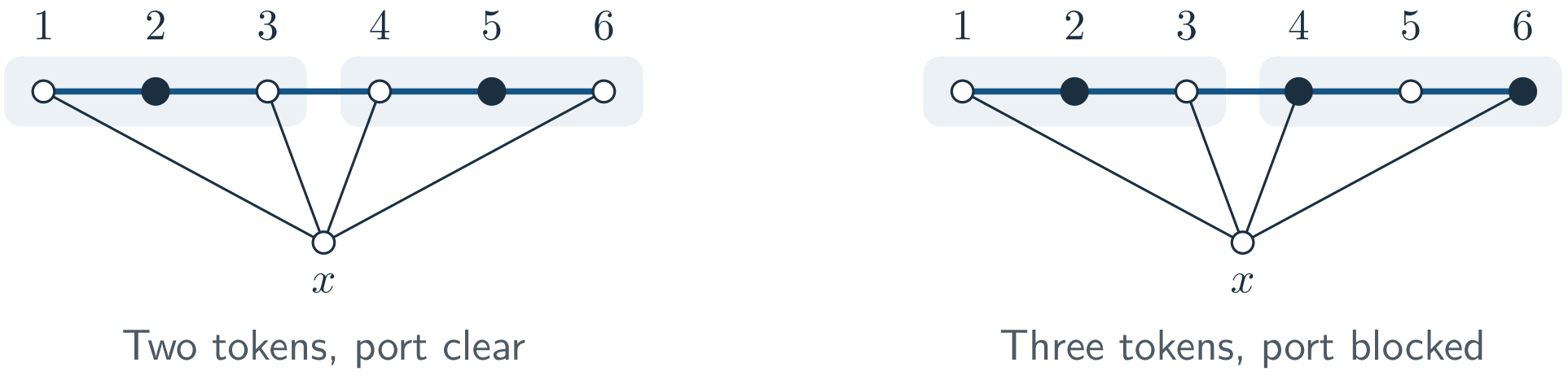

\paragraph{First, make an extra token block a port.}
Take a path of $6k$ vertices and partition it into $2k$
consecutive triples. Join the port to both ends of each triple.
The \emph{neutral} placement occupies the middle of every triple.
The path holds at most $3k$ tokens, with equality at the even
positions, now numbered from $1$. Thus it has room for $k$ more.
As soon as it holds more than $2k$, some triple has two tokens.
They occupy its ends and block the port (\figref{bank}).

\paragraph{Next, make the two ports block each other in turn.}
Give $x$ a path $X_1,\ldots,X_{6b}$ and $y$ a path
$Y_1,\ldots,Y_{6a}$, with the triple edges just described.
The capacities are deliberately exchanged. When the arrow points
to $x$, we want $a$ extra tokens on $Y$ to block $y$. When it
points to $y$, we want $b$ extra tokens on $X$ to block $x$.

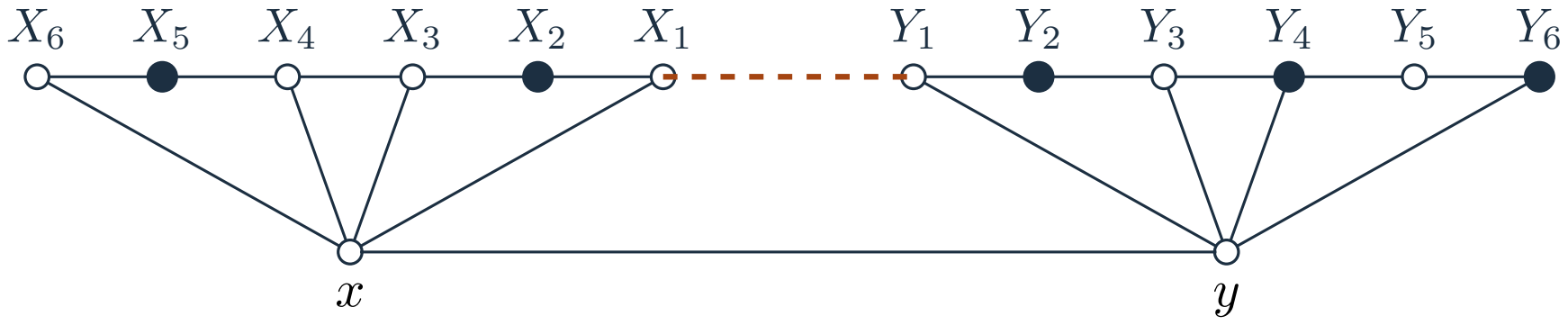
\begin{figure}[!htbp]
\centering
\begin{tikzpicture}[x=.92cm,y=.78cm]
\foreach \dx/\px/\p/\s/\t/\pts in {0/2.5/x/X/-1/{2,5},7/2.5/y/Y/1/{2,4,6}}{
 \begin{scope}[shift={(\dx,0)}]
 \foreach \i in {1,...,6}\coordinate (\s\i) at ({2.5+\t*(\i-3.5)},0);
 \draw[ordinary] (\s1)--(\s6);
 \foreach \i in {1,3,4,6}\draw[ordinary](\px,-1.65)--(\s\i);
 \foreach \i in {1,...,6}{\node[vertex] at (\s\i){};
   \node[lab,above=2pt] at (\s\i){$\s_{\i}$};}
 \foreach \i in \pts \node[token] at (\s\i){};
 \node[vertex,label=below:$\p$] at (\px,-1.65){};
 \end{scope}}
 \draw[ordinary] (2.58,-1.65)--(9.42,-1.65);
 \draw[rust,very thick,dashed](X1)--(Y1);
\end{tikzpicture}
\caption{A failed construction. Along the dashed edge and the
two horizontal paths the five tokens could be rearranged to
occupy $X_2,X_4,X_6,Y_2,Y_5$. The arrow would reverse for free.}
\label{fig:shortcutlock}
\end{figure}

We need a way to move tokens between the two paths. A direct
edge $X_1Y_1$ would allow a free reversal (\figref{shortcutlock}). With both ports empty, the
two paths would form a single induced path. For $a=b=1$,
\lemref{path} could change counts $(2,3)$ to $(3,2)$ without
releasing even one token.

\paragraph{How much space must a crossing free up?}
We want $X_1$ to be usable only when the other side is
\emph{below} its neutral count. Even a completely full $Y$
can absorb $a$ extra tokens. So we put $a+1$ tokens beside $Y$
and make $X_1$ adjacent to every place where we store them.
When $X_1$ is occupied, at most $3a$ tokens can remain on
that side, one fewer than the neutral count $(a+1)+2a$.

\begin{figure}[!htbp]
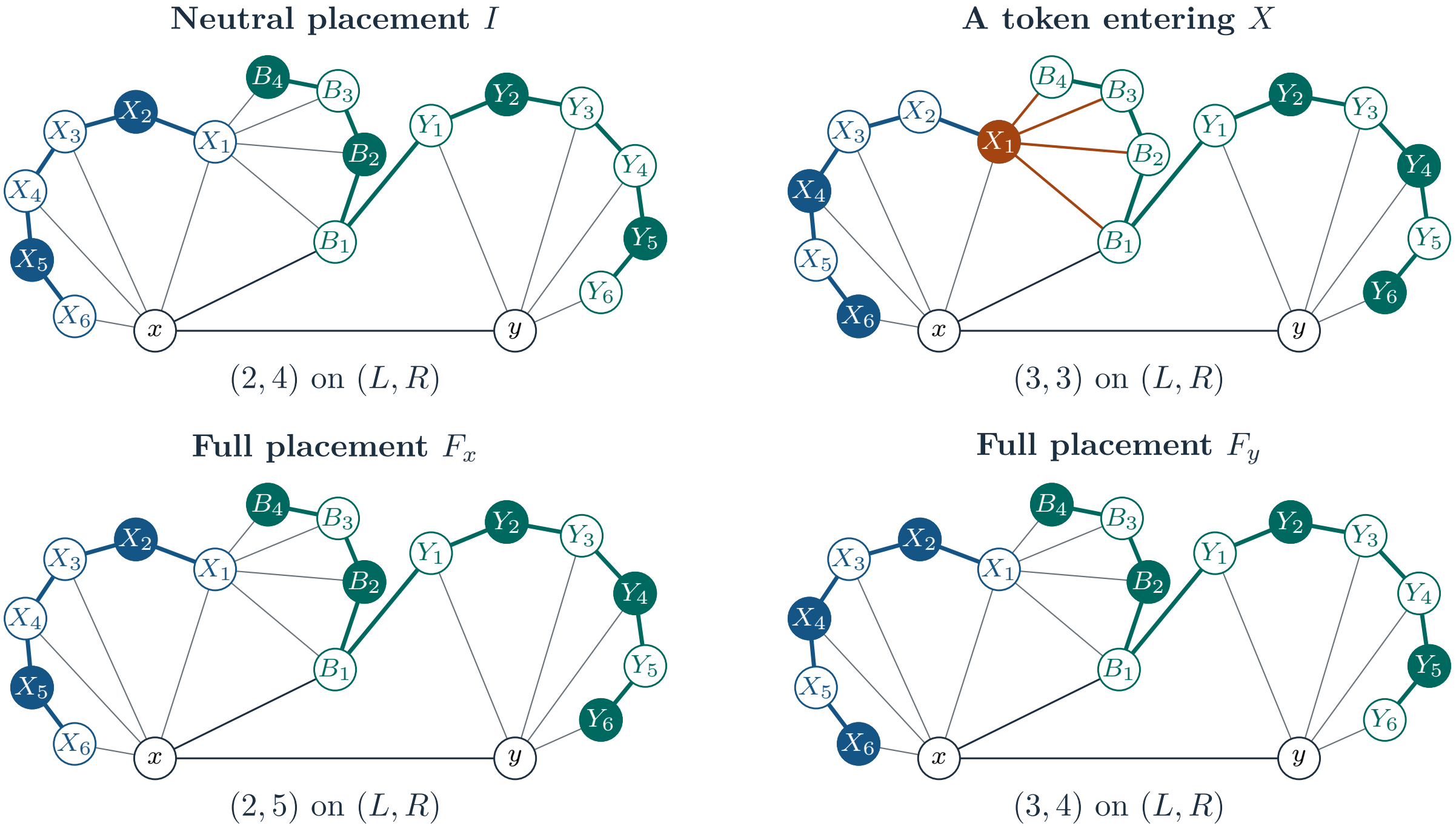

\centering
\lockpanel{1}{\neutraldots}{Neutral placement $I$}{$(2,4)$ on $(L,R)$}
\hfill
\lockpanel{2}{X/1,X/4,X/6,Y/2,Y/4,Y/6}{A token entering $X$}{$(3,3)$ on $(L,R)$}
\par\smallskip
\lockpanel{1}{\leftdots}{Full placement $F_x$}{$(2,5)$ on $(L,R)$}
\hfill
\lockpanel{1}{\rightdots}{Full placement $F_y$}{$(3,4)$ on $(L,R)$}
\caption{The complete interlock for $a=b=1$. Filled circles are
tokens. Follow the blue path $L=X$ and the green path
$R=B^{\leftarrow},Y$. At top right, the orange edges force all
four vertices of $B$ to be empty. At bottom left $Y_4,Y_6$
block $y$, and at bottom right $X_4,X_6$ block $x$.}
\label{fig:lockgraph}
\end{figure}

Use the path $B_1,\ldots,B_{2a+2}$ for this purpose.
Its even positions hold $a+1$ tokens and leave $B_1$ empty.
Join $B_1$ to $Y_1$ and to $x$, and join $X_1$ to every
vertex of $B$. Keep $xy$. These and the triple edges specify
the entire graph in \figref{lockgraph}. In particular, $y$ has
access to $Y_1$ through its first triple.

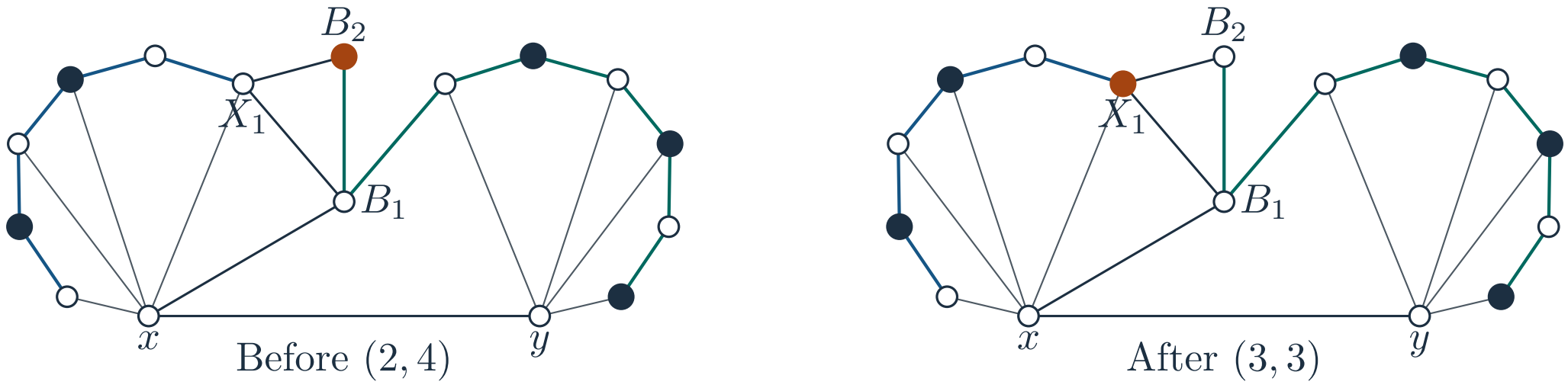
\illustration{tooshort}{Why two storage vertices would fail for
$a=b=1$. The orange token slides from $B_2$ to $X_1$. Neither
port is used. The numbers count tokens on $X$ and on $B\cup Y$.}{
\begin{tikzpicture}[x=.565cm,y=.62cm]
\foreach \dx/\pts/\t/\hot in {0/{X3,X5,Y2,Y4,Y6}/{Before $(2,4)$}/B2,13.5/{X3,X5,Y2,Y4,Y6}/{After $(3,3)$}/X1}{
\begin{scope}[shift={(\dx,0)}]
\foreach \v/\xx/\yy in {X1/-1.55/3.25,X2/-2.9/3.64,X3/-4.2/3.31,X4/-5/2.41,X5/-4.98/1.25,X6/-4.25/.27,
 B1/0/1.6,B2/0/3.63,Y1/1.55/3.25,Y2/2.9/3.64,Y3/4.2/3.31,Y4/5/2.41,Y5/4.98/1.25,Y6/4.25/.27,x/-3/0,y/3/0}
 \coordinate (\v) at (\xx,\yy);
\draw[ordinary](x)--(y) (x)--(B1) (X1)--(B1) (X1)--(B2);
\foreach \i in {1,3,4,6}\draw[quiet,thin](x)--(X\i) (y)--(Y\i);
\draw[edgeblue,thick](X6)--(X5)--(X4)--(X3)--(X2)--(X1);
\draw[teal,thick](B2)--(B1)--(Y1)--(Y2)--(Y3)--(Y4)--(Y5)--(Y6);
\foreach \v in {X1,X2,X3,X4,X5,X6,B1,B2,Y1,Y2,Y3,Y4,Y5,Y6,x,y}\node[vertex] at (\v){};
\foreach \v in \pts\node[token]at(\v){};
\node[token,fill=rust,draw=rust]at(\hot){};
\node[above,lab]at(B2){$B_2$};\node[right,lab]at(B1){$B_1$};
\node[below,lab]at(X1){$X_1$};
\node[below,lab]at(x){$x$};\node[below,lab]at(y){$y$};
\node[below,lab]at(0,-.12){\t};
\end{scope}}
\end{tikzpicture}}

To see why we store $a+1$ tokens, try storing just one when
$a=b=1$. Shorten $B$ to $B_1,B_2$. With $Y$ full, slide the
token at $X_2$ to $X_3$ to obtain the left panel of
\figref{tooshort}. The slide
$B_2\to X_1$ now gives $X$ its extra token. Rearrange
$X_1,X_3,X_5$ to $X_2,X_4,X_6$ from right to left, then
rearrange the three tokens on the other path to $B_2,Y_2,Y_5$.
The ports have exchanged roles without releasing a token.
With four storage vertices the token at $B_4$ would prevent
the crucial slide.

\paragraph{Counting tokens on the two paths.}
Read the interior as two induced paths
\[
 L=(X_{6b},\ldots,X_1),\qquad
 R=(B_{2a+2},\ldots,B_1,Y_1,\ldots,Y_{6a}).
\]
In the neutral placement $I$, fill the middle of every triple
on $X,Y$ and the even positions of $B$. To obtain $F_x$ replace
the tokens on $Y$ by all its even positions. For $F_y$ do
the same on $X$ instead. Both ports are clear in $I$ and
precisely $z$ is clear in $F_z$.
\[
\begin{array}{lccc}
\toprule
 &\text{Neutral count}&\text{Maximum count}&\text{Extra capacity}\\
\midrule
 L&2b&3b&b\\
 R&(a+1)+2a=3a+1&(a+1)+3a=4a+1&a\\
\bottomrule
\end{array}
\]
A path is \emph{overfull} if it exceeds its neutral count.
The \emph{load} $\lambda$ is the total interior count minus
$2b+3a+1$. It is $0$ in $I$, $a$ in $F_x$ and $b$ in $F_y$.
It can be negative during arbitrary slides.

To see the effect of the extra storage, compare the right
panel of \figref{tooshort} with the top right panel of
\figref{lockgraph}. In both, $X_1$ is occupied and $Y$ is full.
The three tokens on the green path meet its neutral count in
the shorter graph. In the actual graph they fall one short.
Even immediately before the slide into $X_1$, the green path
could have held at most four tokens, its neutral count.
The next lemma extends this observation to arbitrary $a,b$.

\subsection{Why a reversal must release the load}\label{sec:interface}

\begin{lemma}[The two paths]\label{lem:lock}
Start with the interior in $F_x$ or $F_y$ and allow arbitrary
legal slides. At positive load exactly one path is overfull.
Define the \emph{head} by the overfull path as follows.
\[
\begin{array}{cccc}
\toprule
\text{Overfull path}&\text{Blocked port}&\text{Head}&\text{Load bound}\\
\midrule
R&y&x&\lambda\le a\\
L&x&y&\lambda\le b\\
\bottomrule
\end{array}
\]
The head need not itself be clear. It cannot change in a slide
that keeps the load positive.
A slide exchanging a token with the exterior uses the head
whenever the load is positive on either side of the slide,
with the head read on the positive side.
\end{lemma}

\begin{proof}
An overfull $L$ blocks $x$ by the triple argument.
An overfull $R$ has at least $3a+2$ tokens, of which at most
$a+1$ are in $B$. At least $2a+1$ are in $Y$, blocking $y$.

\emph{No slide between $L$ and $R$ can have $R$ overfull at
either end.} Such a slide uses $X_1$. At the instant $X_1$ is
occupied, $B$ is empty, so $R$ holds at most $3a$ tokens.
At the other end of the slide it holds at most $3a+1$, its
neutral count. This is the reason for the extra place in $B$.

If both paths were overfull, neither port could be used, and no
token could cross between the paths. Every legal slide would
preserve both counts. By reversibility no slide could enter this
class of placements from outside it. Neither starting placement
belongs to the class.

At positive load at least one path is overfull, hence exactly one.
The other path contributes no positive excess, giving the stated
load bound. To switch the overfull path in one slide, one count
would have to fall and the other rise. This would be a crossing
with $R$ overfull at one end, which we just excluded.

Finally, a slide leaving the interior cannot use the blocked
port. Reverse the slide for the assertion about entering the
interior. This also covers the transitions between loads zero
and one.
\end{proof}

In the unit example, a switch from $(2,5)$ to $(3,4)$ would
have to pass through a total of six tokens or fewer. Reaching
six does not by itself clear the ports. At top right in
\figref{lockgraph} the load is zero but $x$ is blocked.
We next show how to reach the particular placement $I$ that
clears both ports.

\subsection{Loading and unloading one token at a time}\label{sec:loading}

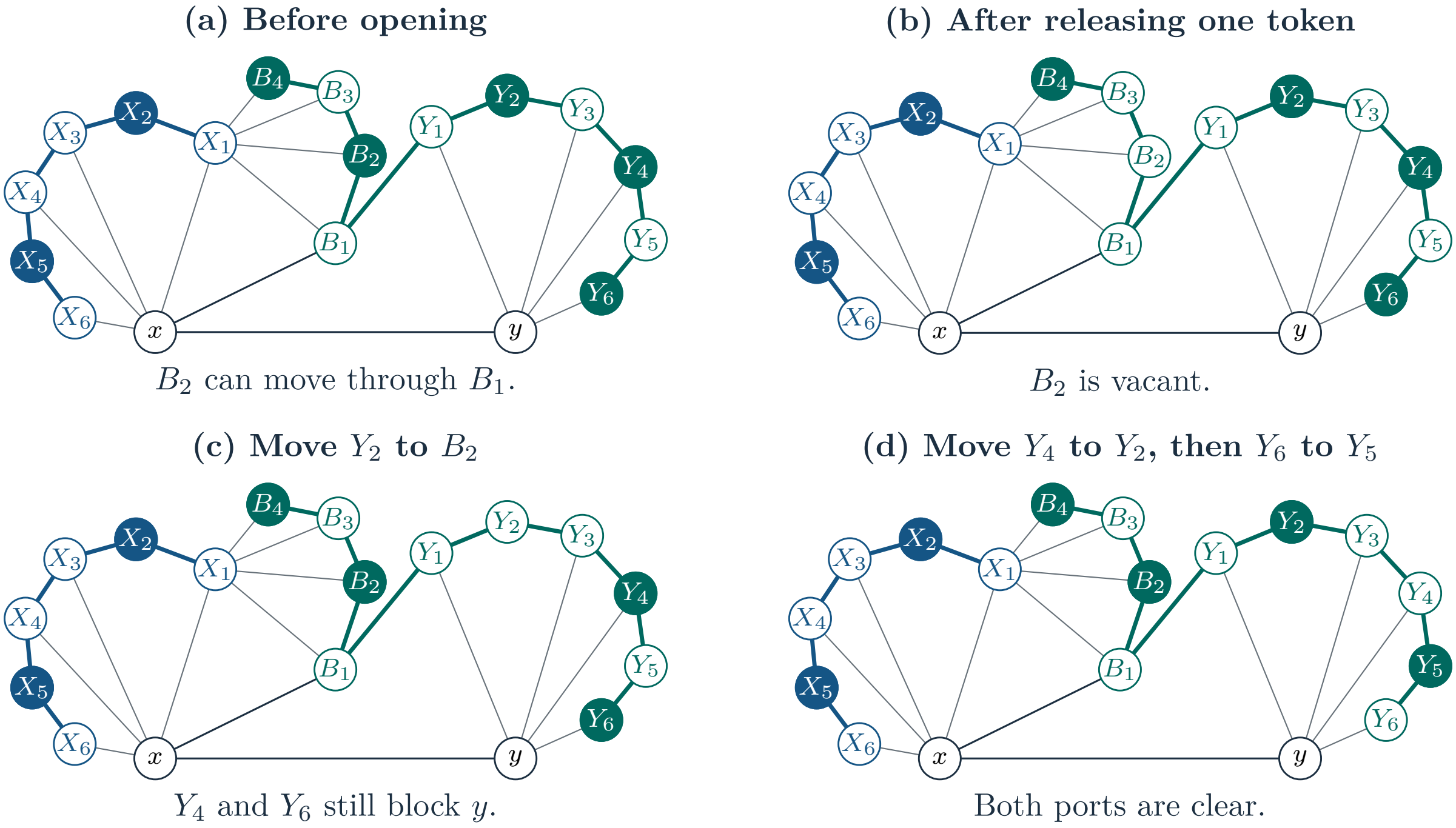
\illustration{release}{Opening the interlock at $x$. In (b) the
load has already reached zero, yet $y$ remains blocked. In (c)
only $Y_4,Y_6$ remain on $Y$. These two tokens must still move
before the agent can transfer space across $xy$.}{
\lockpanel{1}{\leftdots}{(a) Before opening}{$B_2$ can move through $B_1$.}
\hfill
\lockpanel{1}{X/2,X/5,B/4,Y/2,Y/4,Y/6}{(b) After releasing one token}{$B_2$ is vacant.}
\par\smallskip
\lockpanel{1}{X/2,X/5,B/2,B/4,Y/4,Y/6}{(c) Move $Y_2$ to $B_2$}{$Y_4$ and $Y_6$ still block $y$.}
\hfill
\lockpanel{1}{\neutraldots}{(d) Move $Y_4$ to $Y_2$, then $Y_6$ to $Y_5$}{Both ports are clear.}}

We will repeatedly use the following two operations with both
ports empty. While $X_1$ is empty, we can rearrange all of $R$.
While $B_2,\ldots,B_{2a+2}$ and $Y_1$ are empty, we can
rearrange the path $(B_1,X_1,\ldots,X_{6b})$.
In each case the listed vertices induce a path and every
outside neighbour is empty, so \lemref{path} applies.

\paragraph{Open the unit interlock at $x$.}
\figref{release} shows how to go from \figref{paths}(a) to (b).
Start in $F_x$ as in \figref{lockgraph}.
After $B_2\to B_1\to x$ and the slide sequence down the left
path, $B_2$ is vacant. Slide
\[
 Y_2\to Y_1\to B_1\to B_2,\qquad
 Y_4\to Y_3\to Y_2,\qquad Y_6\to Y_5 .
\]
The first route uses the vacancy just made on $B$. The other two
remove the obstruction at $y$. This gives $I$ and explains
the transition to \figref{paths}(b). Reversing these slides
loads one token through $x$.

\paragraph{Closing the interlock at the other port.}
After the remaining deficit crosses $xy$, we need an extra token
on $X$. It must enter through $X_1$, but the tokens at $B_2,B_4$
prevent that. The solution is to let $Y$ temporarily hold one
more token. The other token of $B$ can then enter $X$.

\begin{figure}[!htbp]
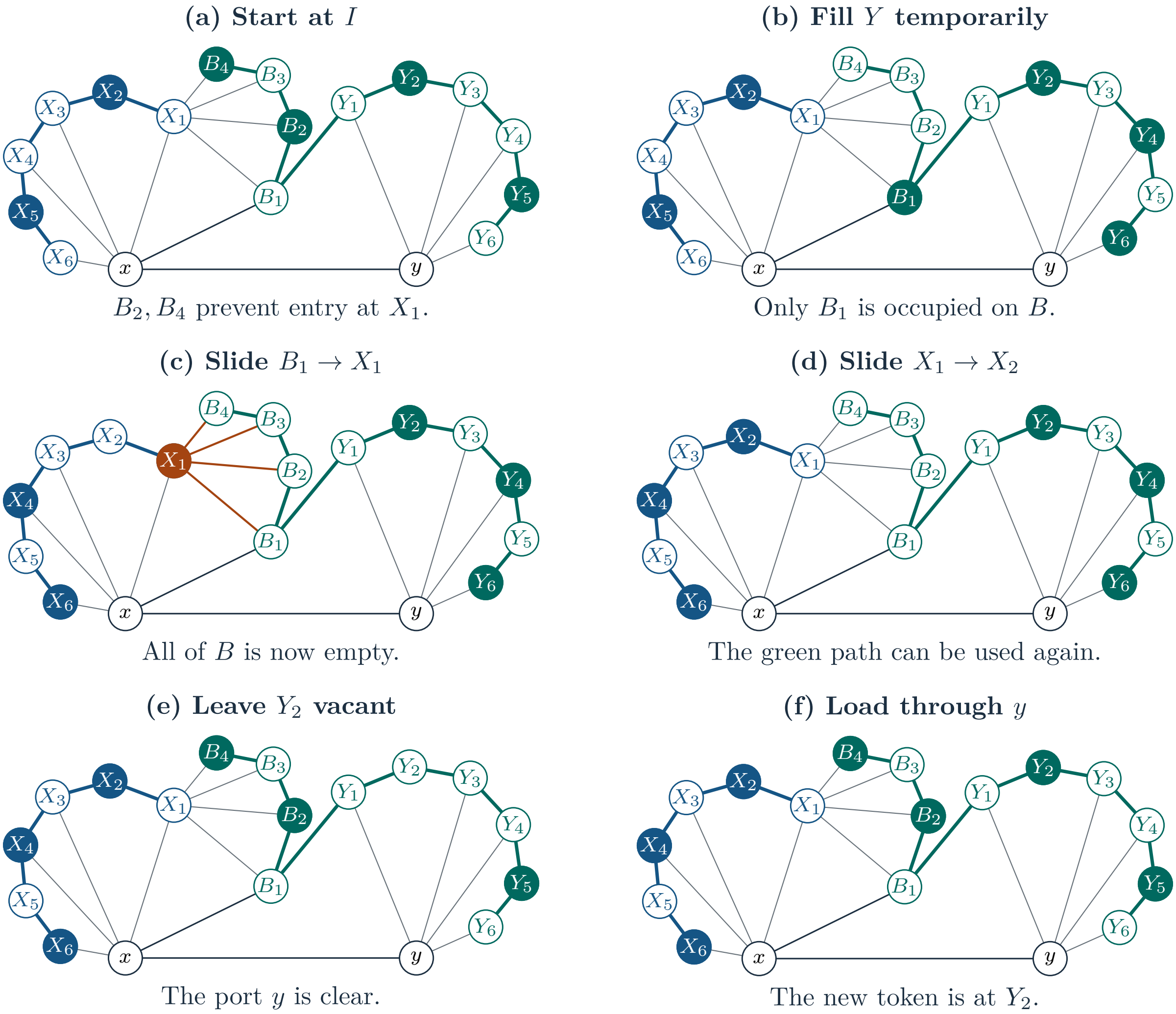

\centering
\lockpanel{1}{\neutraldots}{(a) Start at $I$}{$B_2,B_4$ prevent entry at $X_1$.}
\hfill
\lockpanel{1}{X/2,X/5,B/1,Y/2,Y/4,Y/6}{(b) Fill $Y$ temporarily}{Only $B_1$ is occupied on $B$.}
\par\smallskip
\lockpanel{2}{X/1,X/4,X/6,Y/2,Y/4,Y/6}{(c) Slide $B_1\to X_1$}{All of $B$ is now empty.}
\hfill
\lockpanel{1}{X/2,X/4,X/6,Y/2,Y/4,Y/6}{(d) Slide $X_1\to X_2$}{The green path can be used again.}
\par\smallskip
\lockpanel{1}{X/2,X/4,X/6,B/2,B/4,Y/5}{(e) Leave $Y_2$ vacant}{The port $y$ is clear.}
\hfill
\lockpanel{1}{\rightdots}{(f) Load through $y$}{The new token is at $Y_2$.}
\caption{Closing the unit interlock through $y$, in reading order.
Panels (a)--(e) all have six interior tokens. In (f) the seventh
arrives from the private path at $y$. Its route is $y\to Y_1\to Y_2$.
The port $x$ stays empty throughout.}\label{fig:bankwalk}
\end{figure}

We follow the panels of \figref{bankwalk}. To move a token
along a path, slide it through the intervening vertices in order.
\begin{list}{}{\setlength{\leftmargin}{4.1em}\setlength{\labelwidth}{3.6em}}
\item[(a)--(b)] Move $Y_5$ to $Y_6$ and $Y_2$ to $Y_4$.
Slide $B_2\to B_1\to Y_1\to Y_2$, then move $B_4$ to $B_1$.
\item[(b)--(d)] Move $X_5$ to $X_6$ and $X_2$ to $X_4$.
Now $X_2$ is empty and the only occupied neighbour of $X_1$
is $B_1$ itself. Slide $B_1\to X_1\to X_2$.
\item[(d)--(e)] Move $Y_2$ along the green path to $B_4$,
then $Y_4$ to $B_2$, then $Y_6$ to $Y_5$. No occupied
neighbour of $y$ remains inside.
\item[(e)--(f)] Bring the last token up the right private
path to $y$ and slide it through $Y_1$ to $Y_2$.
The vertices $B_1,Y_3$ are empty, so both slides are legal.
\end{list}

\paragraph{Arbitrary capacities.}
In the example only one token enters the interlock.
To store more, repeat a one-token round. At $x$ we need a
new place on $Y$ each time. At $y$ the new place is on $X$,
so we can use the same temporary space on $Y$ every time.

\begin{lemma}[Loading]\label{lem:loading}
Set $a_x=a$ and $a_y=b$. Starting at $I$, we can reach $F_z$
by taking $a_z$ tokens from the private path at $z$, provided
it has that many. The path starts and ends in standard placement.
The other port remains empty. All vertices outside the interior
and the supplying path stay fixed, and we assume none of these
fixed occupied vertices is adjacent to $z$.
\end{lemma}
\begin{proof}
Each round puts one extra token on the path of triples opposite
$z$ and restores the even positions of $B$. For a path of $6k$
vertices with $i$ extra tokens, use the neutral placement at $i=0$
and the last $2k+i$ even positions for $1\le i\le k$.
These choices always leave the first vertex empty and end with
all even positions occupied.

\paragraph{One round at $x$.}
Suppose $Y$ already has $i<a$ extra tokens and $X$ is neutral.
Rearrange $R$ to give $Y$ its placement with $i+1$ extras
and $B$ its even positions except $B_2$. The total on $R$
is unchanged. Now $B_1,B_2,B_3,Y_1,X_1$ are empty.
Bring one token through $x\to B_1\to B_2$.

\paragraph{One round at $y$.}
Suppose $X$ has $i<b$ extras and $Y$ is neutral.
Repeat the three rearrangements of \figref{bankwalk}.
\begin{enumerate}
\item On $R$, put $3a$ tokens on the even positions of $Y$
and the remaining token at $B_1$. This uses exactly $3a+1$ tokens.
\item On $(B_1,X_1,\ldots,X_{6b})$, put all $2b+i+1$ tokens on
$X$ in its next placement. This fits since $i<b$. In particular
$X_1$ is empty again.
\item Rearrange the $3a$ tokens remaining on $R$ to occupy the
$a+1$ even positions of $B$ and the $2a-1$ middle positions of
$Y$ other than $Y_2$. Bring one token through $y\to Y_1\to Y_2$.
\end{enumerate}

In either round the supplying port is clear just before the
new token arrives. Move the nearest private token up to it,
perform the two indicated slides and repack the private path
by \lemref{path}. Repeating the round $a_z$ times gives $F_z$.
In particular, the same $a$ temporary places on $Y$ can be
reused in every one of the $b$ rounds at $y$.
\end{proof}

Reversing the loading sequence unloads $F_z$ into $I$ whenever
the private path has at least $a_z$ free places. Both ports
are then clear for a transfer across $xy$.

\paragraph{Check an unequal pair of capacities.}
Take $a=1,b=3$ and load through $y$. At the start $X$ has
six tokens, $B$ two and $Y$ two. The counts after each complete
round are $(7,2,2)$, $(8,2,2)$ and $(9,2,2)$. Within round two
the complete sequence of counts is
\[
 (7,2,2)\longrightarrow (7,1,3)\longrightarrow (8,0,3)
 \longrightarrow (8,2,1)\longrightarrow (8,2,2).
\]
Only the last arrow brings a token in from outside.
This is why we need no bound on the ratio between $a$ and $b$.

\subsection{Encoding the budget and simulating a move}\label{sec:output}

If the input configurations give different values of $C$ in
\eqref{eq:conservation}, return a fixed no-instance, say two
isolated vertices with a token required to move between them.
Otherwise $C$ is common to both. Every reachable budget satisfies
$0\le Q\le C$.

Why not just give the agent $Q$ places and charge the cost $c$?
If the free places split between two distant regions of the graph,
both regions might be able to pay for a move. We want enough space
for only one region to act. Add the same offset $A$ to every
budget and cost. We need $A>Q$, so take
\begin{equation}\label{eq:scale}
 A=C+1,\qquad P=A+C=2A-1 .
\end{equation}
Then $A+Q$ fits on one private path and is less than $2A$.
Opening an interlock will require at least $A$ free places.

\paragraph{The graph and the two prescribed placements.}
Keep every edge of the input. Add a private path of $2P$ vertices
at each port, counting the port itself. On each weighted edge
$e=xy$ attach the interlock of \secref{interlock} with
\[
 a=A+c(e,x),\qquad b=A+c(e,y).
\]
Either end can be named $x$. For a configuration $(\sigma,v,Q)$
put each interlock in $F_{h_e}$, where $h_e$ is the head of $e$.
Use standard private paths with deficit $A+Q$ at $v$ and zero
elsewhere. All ports are empty, so the placement is independent.

The interior count on $e$ is its fixed neutral count plus
$A+c(e,h_e)$. The private paths together hold $|V|P-A-Q$
tokens. Hence the only varying term in the total is
$\sum_e c(e,h_e)-Q=\sum_e m_e-C$. The two prescribed
placements have equal size.

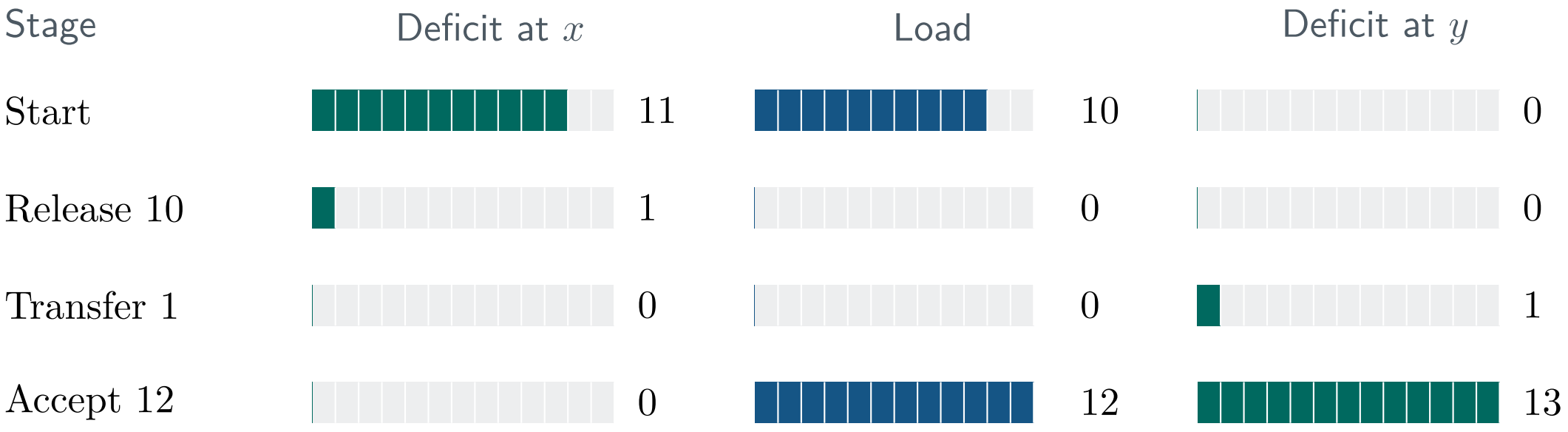
\begin{figure}[!htbp]
\centering
\begin{tikzpicture}[x=.8cm,y=.87cm,font=\small]
\foreach \xx/\txt in {0/{Stage},5.6/{Deficit at $x$},10.55/{Load},15.5/{Deficit at $y$}}{
 \ifdim\xx pt=0pt \node[tag,anchor=west] at (0,.86){\txt};
 \else \node[tag] at (\xx,.86){\txt};\fi}
\foreach \i/\t/\dx/\ll/\dy in {0/Start/11/10/0,1/Release $10$/1/0/0,
 2/Transfer $1$/0/0/1,3/Accept $12$/0/12/13}{
 \node[anchor=west] at (0,-\i){\t};
 \foreach \xx/\nn/\cc/\cap in {3.61/\dx/teal/13,8.56/\ll/edgeblue/12,13.51/\dy/teal/13}{
  \fill[quiet!10] (\xx,-\i-.21) rectangle ++({.26*\cap},.42);
  \fill[\cc] (\xx,-\i-.21) rectangle ++({.26*\nn},.42);
  \foreach \k in {1,...,\cap}\draw[white,thin](\xx+.26*\k,-\i-.21)--++(0,.42);
  \node[anchor=west] at (\xx+3.47,-\i){$\nn$};}}
\end{tikzpicture}
\caption{The green bars count free places on the private paths.
The blue bar counts extra tokens in the interlock. The last
deficit represents budget $13-7=6$.}\label{fig:transfer}
\end{figure}

\paragraph{A move with costs $3$ and $5$.}
At the start of \figref{rules} we have $C=4+(5-3)=6$, giving
$A=7$ and $P=13$. The agent has eleven free places at $x$.
In \figref{transfer} the interlock releases ten tokens, leaving just one place to
transfer. It then accepts twelve tokens through $y$.

\paragraph{Simulating any legal move.}
An available vertex has all its interlocks pointing in, so each
leaves its port clear. For an ordinary move, transfer all $A+Q$
free places across the edge as in \figref{private}.

For a weighted move let $x$ be the departure port and $y$ the
arrival port, in either order of the construction. All other
incident interlocks leave these ports clear by availability
before and after the move. Write $c_x=c(e,x)$ and $c_y=c(e,y)$.
\begin{enumerate}
\item Unload $A+c_x$ tokens through $x$ by reversing
\lemref{loading}. The path has room since $Q\ge c_x$.
Its deficit falls to $Q-c_x$.
\item At $I$ both ports are clear. Transfer the remaining
$Q-c_x$ places from $x$ to $y$ along the retained edge $xy$.
\item Load $A+c_y$ tokens through $y$ by \lemref{loading}.
There are enough tokens on its path since the resulting deficit
is $(Q-c_x)+(A+c_y)=A+Q'\le P$.
\end{enumerate}
Thus the final placement encodes the new configuration, including
its budget. Consider the payment at turn~13 in \figref{payment}.
The budget at the switch vertex $P$ is $132$, the price is $131$
and the refund is $3419$. Exactly one place remains after unloading
$A+131$ tokens. Loading $A+3419$ tokens at $U_1$ gives the deficit
$A+3420$, just as the MCL calculation predicts.

\paragraph{Outerplanarity and size.}
The cyclic order
\[
 x,\ X_{6b},\ldots,X_1,\ B_{2a+2},\ldots,B_1,\
 Y_1,\ldots,Y_{6a},\ y
\]
places $xy$ on the boundary (\figref{embedlock}). The fans from $x$, $X_1$ and $y$
occupy consecutive intervals, and $xB_1$ encloses the first two
without crossing either. Attach each interlock on the outer side
of its weighted edge, using either side of a bridge. This replaces
one outer boundary occurrence of $xy$ by the other boundary of
the interlock. Insert the private paths in the remaining outer
sectors at the ports. All vertices remain on the outer face.

An interlock has $6b+8a+4$ vertices including the ports.
The total size is $O((|V|+|\mathcal{E}|)P+\sum_{e\in\mathcal{E}} m_e)$, polynomial
for unary data. A cost larger than $C$ causes no difficulty.
The corresponding full placement is defined directly, and no
legal move would have to pay that cost.

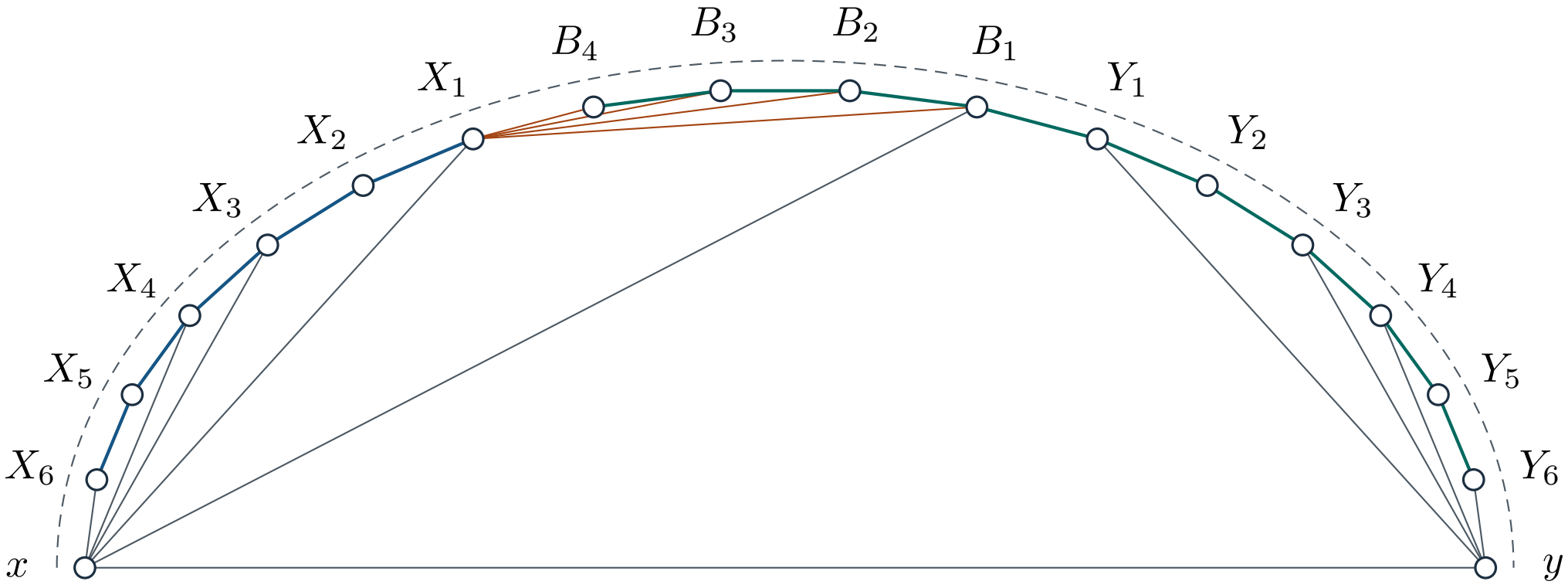
\illustration{embedlock}{The same unit graph in boundary order.
The dashed curve shows the route along the new outer boundary
from $x$ to $y$. The edge $xy$ is retained.}{
\begin{tikzpicture}[x=1cm,y=1cm,font=\small]
\foreach \v [count=\i from 0] in {x,X6,X5,X4,X3,X2,X1,B4,B3,B2,B1,Y1,Y2,Y3,Y4,Y5,Y6,y}{
 \pgfmathsetmacro{\ang}{180-180*\i/17}
 \coordinate (\v)at({6*cos(\ang)},{4.1*sin(\ang)});
 \coordinate (lab\v)at({6.58*cos(\ang)},{4.67*sin(\ang)});}
\draw[quiet,thin](x)--(y) (x)--(B1);
\foreach \i in {1,3,4,6}\draw[quiet,thin](x)--(X\i) (y)--(Y\i);
\foreach \i in {1,...,4}\draw[rust](X1)--(B\i);
\draw[edgeblue,thick](X6)--(X5)--(X4)--(X3)--(X2)--(X1);
\draw[teal,thick](B4)--(B3)--(B2)--(B1)--(Y1)--(Y2)--(Y3)--(Y4)--(Y5)--(Y6);
\draw[densely dashed,quiet] (-6.24,0) arc[start angle=180,end angle=0,x radius=6.24,y radius=4.34];
\foreach \s/\n in {X/6,B/4,Y/6}
 \foreach \i in {1,...,\n}{\node[vertex]at(\s\i){};
  \node[inner sep=0pt]at(lab\s\i){$\s_{\i}$};}
\foreach \v in {x,y}{\node[vertex]at(\v){};\node at(lab\v){$\v$};}
\end{tikzpicture}}

\subsection{Recovering the agent one slide at a time}\label{sec:soundness}

A sequence of slides may distribute the free places among many
private paths. It may even take an interlock below its neutral
count. We will follow the slides in order, remembering just one
arrow per weighted edge.

\paragraph{Which way does an arrow point?}
Start with the prescribed arrows. Whenever an interlock exchanges
a token with a port, point its arrow towards that port. Keep the
arrow unchanged on every other slide, including a slide across
$xy$ itself. By \lemref{lock} this rule agrees with the head
whenever the load is positive. Indeed the first slide from zero
to one uses that head, and at positive load the head cannot change.
At nonpositive load the arrow simply remembers the last exchange.

\paragraph{Where are the free places?}
A token taken out of an interlock frees one place there but fills
one on a private path. Count both kinds of space. For each
interlock count how many tokens it lacks relative to the full
placement at its remembered head, and assign those places to
that head. In formulas,
\[
 r_e=A+c(e,h_e)-\lambda_e,\qquad
 w(v)=D_v+\sum_{e:\,h_e=v}r_e .
\]
The bound in \lemref{lock} gives $r_e\ge0$ at positive load.
At nonpositive load we have the stronger inequality
\begin{equation}\label{eq:large}
 \lambda_e\le0\quad\Longrightarrow\quad r_e\ge A+c(e,h_e).
\end{equation}

Let $Q$ be the budget determined by the remembered arrows
through~\eqref{eq:conservation}. For every placement reached by
slides,
\begin{equation}\label{eq:space}
 \boxed{\displaystyle\sum_v w(v)=\sum_v D_v+\sum_e r_e=A+Q<2A.}
\end{equation}
To see this, the left side starts at $A+Q_{\rm start}$.
In $\sum_v D_v-\sum_e\lambda_e$ each token is subtracted
exactly once, so this difference is constant. Only
$\sum_e c(e,h_e)$ can change the left side. Its change equals
the change in $Q$ by~\eqref{eq:conservation}. Also $Q\le C<A$.
The induction below will show that each remembered orientation
really is reachable with this budget.

\begin{figure}[!htbp]
\centering
\begin{tikzpicture}[x=1cm,y=1cm]
\foreach \dx/\dy/\ry/\dz/\rz/\t in {0/11/2/0/0/{Before moving space},8/3/2/8/0/{After moving eight places}}{
 \begin{scope}[shift={(\dx,0)}]
 \node[tag] at (3,1.13){\t};
 \draw[teal!12,line width=21pt,line cap=round](2,0)--(4,0);
 \wed{0,0}{2,0} \draw[ordinary](2,0)--(4,0); \wed{6,0}{4,0}
 \foreach \xx/\v in {0/x,2/y,4/z,6/w}{
  \node[vertex] at (\xx,0){};
  \node[lab] at (\xx,.39){$\v$};}
 \node[lab] at (2,-.55){$\dy+\ry$};
 \node[lab] at (4,-.55){$\dz+\rz$};
 \node[lab] at (0,-.55){$0$};\node[lab] at (6,-.55){$0$};
 \end{scope}}
\end{tikzpicture}
\caption{Add an ordinary edge $yz$ and a weighted edge $w\to z$
with cost $2$ at $z$ and $1$ at $w$. Below each available vertex
we show its private deficit plus the places assigned by its
interlock. The shaded component keeps all thirteen places.}
\label{fig:component}
\end{figure}
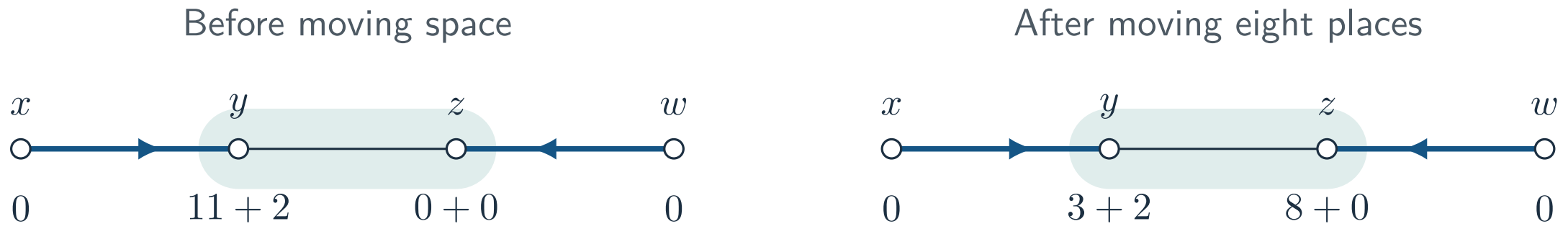

For instance, start just after the move in \figref{transfer}.
The added edge in \figref{component} contributes $2-2=0$ to
$C$, so $A=7$ still works. Undo the last two loading rounds at
$y$ on $xy$, leaving $y$ clear. Of the thirteen places at $y$, eleven are on its path
and two in the interlock. Transfer eight places along $yz$.
The larger share has moved from $y$ to $z$, but the agent
can still reach either vertex along the ordinary edge.

\paragraph{The component containing the agent.}
Keep only available vertices and ordinary edges between them.
Call the component containing the agent $K$ and let
$w(K)=\sum_{v\in K}w(v)$. The agent can walk freely in $K$.
We maintain a legal MCL walk with the remembered arrows and
budget $Q$, whose current component satisfies
\[
                         w(K)\ge A .
\]
Initially the agent's private path alone has $A+Q_{\rm start}$
places. The key consequence of~\eqref{eq:space} is simple. \emph{Any vertex with at least $A$ places must
belong to $K$.} Otherwise that vertex and $K$ together would
hold at least $2A$. In particular an unavailable vertex cannot hold $A$ places.

\begin{lemma}\label{lem:component}
After each slide we can extend the MCL walk so that the
invariant still holds.
\end{lemma}
\begin{proof}
Assume the invariant just before the slide. A slide internal to
a private path or interlock changes no count. For the other
slides distinguish three cases.

\paragraph{An exchange at the remembered head.}
The change in $D_{h_e}$ cancels the change in $r_e$ at the
same vertex. The arrows and all vertex totals stay fixed.

\paragraph{A slide from port to port.}
If both ports are available, the edge must be ordinary since
a weighted edge points away from one of its ends. The slide moves
one place inside a single component, preserving $w(K)$.

Otherwise some interlock points away from a port used by the
slide. Its load must be nonpositive. At positive load two interior
neighbours would prevent either occupation of that port or a
slide onto it. By~\eqref{eq:large} this interlock alone assigns
at least $A$ places to its head. That head therefore belongs to
$K$. The port-to-port slide leaves the interlock's count and
all arrows unchanged, so these $A$ places stay in $K$ even if
a private deficit moves across its boundary.

\paragraph{An exchange at the opposite port.}
Let $e$ point to $x$ and suppose it exchanges a token with $y$.
Write $c_x=c(e,x)$ and $c_y=c(e,y)$. Before the slide $y$ could
not have been blocked by $e$, so $\lambda_e\le0$. Hence
\[
 \underbrace{A+c_x}_{\text{price of opening }e}
 \ \le\ r_e\ \le\ w(x)\ \le\ A+Q .
\]
The same inequalities put $x$ in $K$ and give $Q\ge c_x$.
Thus the agent can walk to $x$ and pay for the reversal.

Every other interlock has positive load. A second nonpositive
one would contribute at least another $A$ places, contradicting
\eqref{eq:space}. In particular, each other weighted edge at
$y$ points inwards, since otherwise it would block the observed
exchange. Reversing $e$ therefore makes $y$ available.

Take this MCL step. Its budget is $Q'=Q-c_x+c_y$, as required
by the new arrows. A single slide changes the load by at most
one, so $\lambda'_e\le1$. At the new head we have
\[
                   r'_e=A+c_y-\lambda'_e\ge A+c_y-1\ge A ,
\]
using positivity of the costs. The new component containing
$y$ satisfies the invariant.
\end{proof}

\paragraph{Recovering the move in \figref{transfer}.}
As \figref{ownership} shows, after the transfer $x$ still owns
the ten places in the
interlock. The one remaining private place is at $y$. The
arrow changes on the first slide from $y$ into the interior.
The load becomes one, so $y$ now owns $12-1=11$ places in the
interlock and two on its path. The total has grown from eleven
to thirteen, exactly the change from budget $4$ to budget $6$
with offset $7$. Each subsequent exchange moves one of these
eleven places onto the private path at $y$.

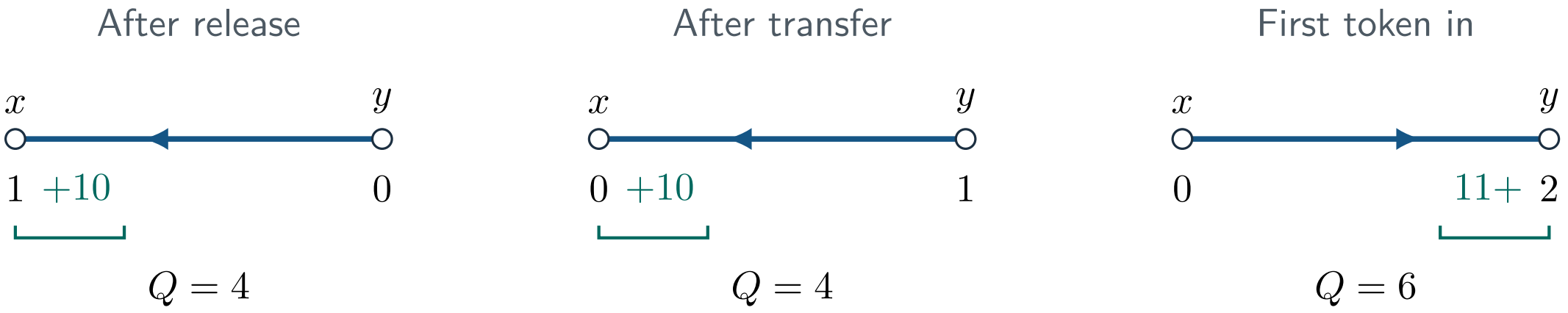
\illustration{ownership}{The first token accepted at $y$ changes
the remembered head. The labels under the ports count private
places. The brace assigns the missing interlock tokens to one
of the two ports.}{
\begin{tikzpicture}[font=\small,x=1cm,y=1cm]
\foreach \dx/\i/\txt/\l/\r/\q/\missing in {
 0/0/{After release}/1/0/4/10,5.25/0/{After transfer}/0/1/4/10,10.5/1/{First token in}/0/2/6/11}{
 \begin{scope}[shift={(\dx,0)}]
 \node[tag]at(1.65,1.05){\txt};
 \ifnum\i=0 \wed{3.3,0}{0,0}\else \wed{0,0}{3.3,0}\fi
 \node[vertex,label=above:$x$]at(0,0){};
 \node[vertex,label=above:$y$]at(3.3,0){};
 \node at(0,-.45){$\l$};\node at(3.3,-.45){$\r$};
 \ifnum\i=0
 \node[teal,anchor=west]at(.1,-.45){$+\missing$};
 \draw[teal,thick](0,-.78)--++(0,-.11)--++(.98,0)--++(0,.11);
 \else
 \node[teal,anchor=east]at(3.2,-.45){$\missing+$};
 \draw[teal,thick](2.32,-.78)--++(0,-.11)--++(.98,0)--++(0,.11);
 \fi
 \node at(1.65,-1.35){$Q=\q$};
 \end{scope}}
\end{tikzpicture}}
The middle panel is important. The free place on the private
paths has crossed to $y$, yet the arrow still points to $x$.
At that instant the majority is in the interlock and is still
assigned to $x$. The MCL agent moves only in the last panel.

The same argument applies whenever an interlock first
exchanges a token at the opposite port. The bound
$A+c_x\le w(x)\le A+Q$ tells us both where the agent can
go and what it can afford. Fewer than $A$ places remain
outside $x$, so $x$ belongs to the agent's component.
Cancelling $A$ gives $c_x\le Q$, exactly the required payment
condition.

\begin{proof}[Proof of \thmref{sim} and \thmref{main}]
The forward simulation is given in \secref{output}. Conversely,
apply \lemref{component} after each slide. In the target placement
every interlock is full, so its remembered head agrees with
the target arrow. The prescribed final port has deficit at least
$A$, hence lies in the agent's component. Walk to it along
ordinary edges. The budget is correct by~\eqref{eq:conservation}.

The outerplane construction and \thmref{mcl} now give hardness
in \thmref{main}. On an $N$-vertex graph there are at most $2^N$
independent sets. Guess a walk storing one set and a counter
up to this bound and apply Savitch's theorem~\cite{savitch}
for membership in \PSPACE.
\end{proof}
\FloatBarrier

\subsection{Token sliding at pathwidth five}\label{sec:five}

\begin{corollary}\label{cor:five}
\TS{} is \PSPACE-complete on outerplanar graphs of pathwidth at most five.
\end{corollary}

\begin{proof}
Apply the simulation to the original graph of \thmref{mcl}.
Follow the order of \corref{small}, replacing each subdivision
path by the corresponding interlock. At most two outside vertices
must stay in the bag, leaving four places for the interlock.
Keep $P$ while sweeping $PU_1$ for the later edge $PV_1$.
Keep $V_0$ throughout $V_1V_0$ since it already appeared with $U_0$.

Here $P$ in a bag denotes the writing vertex of a switch.
The two coloured paths in \figref{lockgraph} give the order
inside each interlock. Sweep $X$ down to $X_1$, keeping $x$.
Keep $X_1$ as well while sweeping $B$ down to $B_1$. Finish
by passing to the fan at $y$. The complete list of bags is
\[
\begin{array}{ll}
\toprule
\text{Bag}&\text{Indices}\\
\midrule
\{x,X_i,X_{i-1}\} & i=6b,\ldots,2\\
\{x,X_1,B_i,B_{i-1}\} & i=2a+2,\ldots,2\\
\{x,B_1,y\} &\\
\{B_1,y,Y_1\} &\\
\{y,Y_i,Y_{i+1}\} & i=1,\ldots,6a-1\\
\bottomrule
\end{array}
\]
For an empty turn apply the same sweep on each of its two
weighted edges in succession, keeping $T_j$.
The first two rows cover the fans at $x$ and $X_1$.
The next two bags cover $xB_1,xy,B_1Y_1$ and the last row
covers the fan at $y$. Every vertex occurs consecutively.
Each bag missing $x$ has size at most three, so we may keep
$x$ throughout, even when reading the list backwards.

Choose $x=P$ on $PU_1$ and $x=V_0$ on $V_1V_0$, reversing
the list for the latter edge. No comparison between the costs
is needed. For example, while sweeping $B$ on $PU_1$ the
bag $\{T_j,V_0,P,X_1,B_i,B_{i-1}\}$ uses all six places.

It remains to include the private paths. Every port occurs in a
bag of at most four original vertices with no interlock interior.
For $P$ and $U_1$, insert the bag $\{T_j,V_0,P,U_1\}$
immediately before introducing $V_1$. For $V_1$ use the bag
$\{T_j,V_0,V_1\}$ just after dropping $P,U_1$.
Use $\{T_j,G\}$ for the middle of an empty turn.
The bag $\{T_j,U_0,V_0\}$ covers $U_0,V_0$, and the initial and
final pairs cover all centres as we sweep the turns.
At the chosen bag for each port, keep its vertices while sweeping
consecutive pairs along the private path. This adds at most two
vertices and preserves the interval condition. Thus the width is
at most five.
The reductions give hardness and \thmref{main} gives membership.
\end{proof}

\section{Conclusion and open problems}\label{sec:questions}

A crossing checks a path using only lower bounds. Charging more
for earlier steps makes any false start detectable, and checking
the same marks on the return limits a round trip to one edit.
In the second reduction, the space needed to open an interlock
tells us both where the agent can walk and what it can afford.
Together these arguments give \PSPACE-completeness on outerplanar
graphs of pathwidth at most five.

Unless $\mathsf P=\PSPACE$, the treewidth threshold for \TS{}
is two. Does hardness persist at treewidth two with bounded
maximum degree? Can the outerplanar pathwidth bound be lowered
from five to four, three or even two?

The triangulated outerplanar case of Bartier, Bousquet and
Mouawad's question~\cite{galactic} remains open. Adding a chord can
forbid a required placement or give a token a new route. Can a
triangulated outerplanar graph enforce the same transfers of free space?

Subdivision reduces the costs to one and two at the expense of
bandwidth. Is MCL still \PSPACE-hard on outerplanar graphs of bounded
bandwidth with these costs and both prescribed budgets equal to one?

\FloatBarrier

\section*{AI Usage}
\addcontentsline{toc}{section}{AI Usage}
Astra~6.3 produced the original construction for the hardness proof.
We extracted \MCL{} (MCL) from that construction as a separate problem
and simplified the proofs and their presentation.

We used AI assistance to revise the constructions, check small
examples, prepare figures and formalize the original reductions
in Lean~4.
The formalization concerns the original presentation.
It does not cover the decreasing prices and score test of
\secref{scan}, the revised switch costs, or the two-path interlock
and slide-by-slide argument of \secref{simulation}.
The \href{https://github.com/sebastian-siebertz/mobile-constraint-logic}{proof repository}
describes the scope of the verification. It takes Wrochna's
hardness theorem for \HW{}~\cite[Theorem~3 of the preprint]{wrochna}
as an external hypothesis. Zenodo archives the original manuscript
and formalization at \mbox{\doi{10.5281/zenodo.25497914}}.

\phantomsection
\addcontentsline{toc}{section}{References}
\begingroup
\small
\setlength{\parskip}{0pt}
\interlinepenalty=10000
\bibliographystyle{abbrv}
\bibliography{refs}

@article{KMM,
  author  = {Kami{\'n}ski, Marcin and Medvedev, Paul and Milani{\v c}, Martin},
  title   = {Complexity of Independent Set Reconfigurability Problems},
  journal = {Theoretical Computer Science},
  volume  = {439},
  pages   = {9--15},
  year    = {2012},
  doi     = {10.1016/j.tcs.2012.03.004},
  note    = {\doi{10.1016/j.tcs.2012.03.004}}
}

@inproceedings{cactus,
  author    = {Hoang, Duc A. and Uehara, Ryuhei},
  title     = {Sliding Tokens on a Cactus},
  booktitle = {27th International Symposium on Algorithms and Computation (ISAAC 2016)},
  editor    = {Hong, Seok-Hee},
  series    = {Leibniz International Proceedings in Informatics (LIPIcs)},
  volume    = {64},
  pages     = {37:1--37:26},
  publisher = {Schloss Dagstuhl--Leibniz-Zentrum f{\"u}r Informatik},
  year      = {2016},
  doi       = {10.4230/LIPIcs.ISAAC.2016.37},
  note      = {\doi{10.4230/LIPIcs.ISAAC.2016.37}}
}

@misc{cactus-note,
  author = {Hoang, Duc A.},
  title  = {A Note Regarding ``{Sliding Tokens on a Cactus}''},
  year   = {2024},
  month  = jul,
  url    = {https://hoanganhduc.github.io/events/ISAAC2016/note.pdf},
  note   = {\href{https://hoanganhduc.github.io/events/ISAAC2016/note.pdf}{Online manuscript}}
}

@incollection{survey-heuvel,
  author    = {van den Heuvel, Jan},
  title     = {The Complexity of Change},
  booktitle = {Surveys in Combinatorics 2013},
  editor    = {Blackburn, Simon R. and Gerke, Stefanie and Wildon, Mark},
  series    = {London Mathematical Society Lecture Note Series},
  volume    = {409},
  pages     = {127--160},
  publisher = {Cambridge University Press},
  year      = {2013},
  doi       = {10.1017/CBO9781139506748.005},
  note = {\doi{10.1017/CBO9781139506748.005}}
}

@article{survey-nishimura,
  author  = {Nishimura, Naomi},
  title   = {Introduction to Reconfiguration},
  journal = {Algorithms},
  volume  = {11},
  number  = {4},
  pages   = {52},
  year    = {2018},
  doi     = {10.3390/a11040052},
  note = {\doi{10.3390/a11040052}}
}

@article{survey-param,
  author  = {Bousquet, Nicolas and Mouawad, Amer E. and Nishimura, Naomi and Siebertz, Sebastian},
  title   = {A Survey on the Parameterized Complexity of Reconfiguration Problems},
  journal = {Computer Science Review},
  volume  = {53},
  pages   = {100663},
  year    = {2024},
  doi     = {10.1016/j.cosrev.2024.100663},
  note = {\doi{10.1016/j.cosrev.2024.100663}}
}

@article{ito-reconf,
  author  = {Ito, Takehiro and Demaine, Erik D. and Harvey, Nicholas J. A. and Papadimitriou, Christos H. and Sideri, Martha and Uehara, Ryuhei and Uno, Yushi},
  title   = {On the Complexity of Reconfiguration Problems},
  journal = {Theoretical Computer Science},
  volume  = {412},
  number  = {12--14},
  pages   = {1054--1065},
  year    = {2011},
  doi     = {10.1016/j.tcs.2010.12.005},
  note = {\doi{10.1016/j.tcs.2010.12.005}}
}

@article{hearn-demaine,
  author  = {Hearn, Robert A. and Demaine, Erik D.},
  title   = {{PSPACE}-Completeness of Sliding-Block Puzzles and Other Problems through the Nondeterministic Constraint Logic Model of Computation},
  journal = {Theoretical Computer Science},
  volume  = {343},
  number  = {1--2},
  pages   = {72--96},
  year    = {2005},
  doi     = {10.1016/j.tcs.2005.05.008},
  note = {\doi{10.1016/j.tcs.2005.05.008}}
}

@article{wrochna,
  author  = {Wrochna, Marcin},
  title   = {Reconfiguration in Bounded Bandwidth and Tree-Depth},
  journal = {Journal of Computer and System Sciences},
  volume  = {93},
  pages   = {1--10},
  year    = {2018},
  doi     = {10.1016/j.jcss.2017.11.003},
  note    = {\doi{10.1016/j.jcss.2017.11.003}. Preprint: \href{https://arxiv.org/abs/1405.0847}{arXiv:1405.0847}}
}

@inproceedings{vanderzanden,
  author    = {van der Zanden, Tom C.},
  title     = {Parameterized Complexity of Graph Constraint Logic},
  booktitle = {10th International Symposium on Parameterized and Exact Computation (IPEC 2015)},
  editor    = {Husfeldt, Thore and Kanj, Iyad},
  series    = {Leibniz International Proceedings in Informatics (LIPIcs)},
  volume    = {43},
  pages     = {282--293},
  publisher = {Schloss Dagstuhl--Leibniz-Zentrum f{\"u}r Informatik},
  year      = {2015},
  doi       = {10.4230/LIPIcs.IPEC.2015.282},
  note = {\doi{10.4230/LIPIcs.IPEC.2015.282}}
}

@article{trees,
  author  = {Demaine, Erik D. and Demaine, Martin L. and Fox-Epstein, Eli and Hoang, Duc A. and Ito, Takehiro and Ono, Hirotaka and Otachi, Yota and Uehara, Ryuhei and Yamada, Takeshi},
  title   = {Linear-Time Algorithm for Sliding Tokens on Trees},
  journal = {Theoretical Computer Science},
  volume  = {600},
  pages   = {132--142},
  year    = {2015},
  doi     = {10.1016/j.tcs.2015.07.037},
  note = {\doi{10.1016/j.tcs.2015.07.037}}
}

@article{galactic,
  author  = {Bartier, Valentin and Bousquet, Nicolas and Mouawad, Amer E.},
  title   = {Galactic Token Sliding},
  journal = {Journal of Computer and System Sciences},
  volume  = {136},
  pages   = {220--248},
  year    = {2023},
  doi     = {10.1016/j.jcss.2023.03.008},
  note    = {\doi{10.1016/j.jcss.2023.03.008}. Preliminary version in \href{https://doi.org/10.4230/LIPIcs.ESA.2022.15}{{ESA} 2022}}
}

@phdthesis{bousquet-hdr,
  author = {Bousquet, Nicolas},
  title  = {A Journey on Configuration Graphs: {C}oloring and Independent Set Reconfiguration},
  school = {Universit{\'e} Claude Bernard Lyon 1},
  type   = {Habilitation \`a diriger des recherches},
  year   = {2024},
  url    = {https://perso.liris.cnrs.fr/nbousquet/Habilitation_defense.pdf},
  note   = {\href{https://perso.liris.cnrs.fr/nbousquet/Habilitation_defense.pdf}{Online manuscript}}
}

@inproceedings{blockgraphs,
  author    = {Francis, Mathew C. and Prabhakaran, Veena},
  title     = {Token Sliding Independent Set Reconfiguration on Block Graphs},
  booktitle = {45th IARCS Annual Conference on Foundations of Software Technology and Theoretical Computer Science (FSTTCS 2025)},
  series    = {Leibniz International Proceedings in Informatics (LIPIcs)},
  volume    = {360},
  pages     = {31:1--31:19},
  publisher = {Schloss Dagstuhl--Leibniz-Zentrum f{\"u}r Informatik},
  year      = {2025},
  doi       = {10.4230/LIPIcs.FSTTCS.2025.31},
  note = {\doi{10.4230/LIPIcs.FSTTCS.2025.31}}
}

@inproceedings{tape,
  author    = {Bousquet, Nicolas and Deschamps, Quentin and Mary, Arnaud and Mouawad, Amer E. and Pierron, Th{\'e}o},
  title     = {The Tape Reconfiguration Problem and Its Consequences for Dominating Set Reconfiguration},
  booktitle = {33rd Annual European Symposium on Algorithms (ESA 2025)},
  series    = {Leibniz International Proceedings in Informatics (LIPIcs)},
  volume    = {351},
  pages     = {29:1--29:15},
  publisher = {Schloss Dagstuhl--Leibniz-Zentrum f{\"u}r Informatik},
  year      = {2025},
  doi       = {10.4230/LIPIcs.ESA.2025.29},
  note = {\doi{10.4230/LIPIcs.ESA.2025.29}}
}

@misc{abbas-width4,
  author       = {Abbas, Hussein and Hamieh, Haydar and Mouawad, Amer E. and Slim, Ali},
  title        = {Independent Set Reconfiguration Is Hard at Treewidth Four},
  howpublished = {\href{https://arxiv.org/abs/2611.20205}{arXiv:2611.20205}},
  year         = {2026},
  url          = {https://arxiv.org/abs/2611.20205}
}

@inproceedings{gadgets,
  author    = {Demaine, Erik D. and Grosof, Isaac and Lynch, Jayson and Rudoy, Mikhail},
  title     = {Computational Complexity of Motion Planning of a Robot through Simple Gadgets},
  booktitle = {9th International Conference on Fun with Algorithms (FUN 2018)},
  editor    = {Ito, Hiro and Leonardi, Stefano and Pagli, Linda and Prencipe, Giuseppe},
  series    = {Leibniz International Proceedings in Informatics (LIPIcs)},
  volume    = {100},
  pages     = {18:1--18:21},
  publisher = {Schloss Dagstuhl--Leibniz-Zentrum f{\"u}r Informatik},
  year      = {2018},
  doi       = {10.4230/LIPIcs.FUN.2018.18},
  note = {\doi{10.4230/LIPIcs.FUN.2018.18}}
}

@inproceedings{gadgets-general,
  author    = {Demaine, Erik D. and Hendrickson, Dylan H. and Lynch, Jayson},
  title     = {Toward a General Complexity Theory of Motion Planning: {C}haracterizing Which Gadgets Make Games Hard},
  booktitle = {11th Innovations in Theoretical Computer Science Conference (ITCS 2020)},
  editor    = {Vidick, Thomas},
  series    = {Leibniz International Proceedings in Informatics (LIPIcs)},
  volume    = {151},
  pages     = {62:1--62:42},
  publisher = {Schloss Dagstuhl--Leibniz-Zentrum f{\"u}r Informatik},
  year      = {2020},
  doi       = {10.4230/LIPIcs.ITCS.2020.62},
  note = {\doi{10.4230/LIPIcs.ITCS.2020.62}}
}

@article{savitch,
  author  = {Savitch, Walter J.},
  title   = {Relationships between Nondeterministic and Deterministic Tape Complexities},
  journal = {Journal of Computer and System Sciences},
  volume  = {4},
  number  = {2},
  pages   = {177--192},
  year    = {1970},
  doi     = {10.1016/S0022-0000(70)80006-X},
  note = {\doi{10.1016/S0022-0000(70)80006-X}}
}

@phdthesis{hoang,
  author = {Hoang, Duc A.},
  title = {Independent Set Reconfiguration and Related Problems for Some Restricted Graphs},
  school = {Japan Advanced Institute of Science and Technology},
  year = {2018},
  note = {\href{https://hdl.handle.net/10119/15431}{JAIST Repository}}
}
\endgroup
\end{document}